\documentclass[aps,prx,amsmath,twocolumn,nofootinbib,longbibliography,10pt]{revtex4-2}

\usepackage{paper}

\usepackage{tikz}
\usetikzlibrary{calc,tikzmark}

\usepackage{algpseudocode}

\newlength{\glosswidth}
\newcommand{\gdesc}[1]{\parbox[t]{\glosswidth}{\raggedright#1\strut}}

\begin{document}

    \title{Maximum-Likelihood Quantum State Tomography via Riemannian Optimization}
	\author{Fabian M\"uller\orcidlink{0009-0007-8159-5710}}
	\email{fabian.muller@matfyz.cuni.cz}
	\affiliation{Faculty of Mathematics and Physics, Charles University, Ke Karlovu 3, 121 16 Praha 2, Czech Republic}
	\author{Sebastian Murk\orcidlink{0000-0001-7296-0420}}
	\email{sebastian.murk@matfyz.cuni.cz}
	\affiliation{Faculty of Mathematics and Physics, Charles University, Ke Karlovu 3, 121 16 Praha 2, Czech Republic}
	\author{Dominik \v{S}afr\'anek\orcidlink{0000-0002-6861-395X}}
	\email{dominik.safranek@matfyz.cuni.cz}
	\affiliation{Faculty of Mathematics and Physics, Charles University, Ke Karlovu 3, 121 16 Praha 2, Czech Republic}

	\begin{abstract}
        The computational complexity of reconstructing a quantum state from measurement data remains one of the main bottlenecks in quantum tomography. We devise second-order trust-region methods to maximize the log-likelihood using parallel transport and geodesic retraction, concepts from Riemannian optimization on smooth manifolds. We achieve full-rank state tomography on 11 qubits within minutes and on 13 qubits in a few hours, identifying 67 million parameters in the latter case. The runtime increases by a factor of about five with each additional qubit. For tomographically incomplete measurements, the likelihood maximizer need not be unique. We use Tikhonov regularization to select the maximizer closest to the desired prior and bound its distance from the true state. Finally, we determine the mean squared error of each component in the measured subspace.\\
        
		\vspace{0.2em}
		\noindent\textbf{Keywords:}
		quantum tomography, maximum-likelihood estimation, Riemannian optimization, log-likelihood, parallel transport, quantum information geometry
	\end{abstract}

	\maketitle
	\thispagestyle{fancy}

	\begin{table*}[t]
		\setlength{\glosswidth}{0.40\textwidth}
		\begin{ruledtabular}
			\begin{tabular}{@{}l@{\hspace{2\tabcolsep}}l@{}}
				\begin{tabular}[t]{@{}l@{\hspace{4mm}}l@{}}
					Symbol & Physical significance \\
					\hline\\[-2mm]
					\multicolumn{2}{l}{\textit{State and sphere}} \\[1.25mm]
					$C\in\mathbb{C}^{d\times k}$
					& \gdesc{Matrix factor of the state} \\
                    $d$, $k$
                    & \gdesc{Hilbert-space dimension, number of columns of $C$} \\
					$\S = CC^{\dagger}$
					& \gdesc{Density matrix; $\operatorname{Tr}\S = \norm{C}^2 = 1$} \\
					$\langle A,B\rangle$
					& \gdesc{Real Frobenius inner product $\Re\operatorname{Tr}[A^{\dagger}B]$} \\
					$\norm{A}$
					& \gdesc{Induced norm, $\norm{A}^2 = \langle A,A\rangle$} \\
					$\mathcal{S}$
					& \gdesc{Unit Frobenius sphere $\{C \mid \norm{C}=1\}$} \\
					$T_C\mathcal{S}$
					& \gdesc{Tangent space at $C$, $\{X \mid \langle C,X\rangle = 0\}$} \\
					$\mathscr{S}(\mathscr{H})$
					& \gdesc{Space of Hermitian operators on Hilbert-space $\mathscr{H}$}
					\\[3mm] 
					\multicolumn{2}{l}{\textit{Objective and derivatives}} \\[1.25mm]
					$\L$
					& \gdesc{Negative log-likelihood} \\
					$\nabla\L$
					& \gdesc{Euclidean gradient} \\
					$\nabla_{\mathrm{R}}\L(C)$
					& \gdesc{Riemannian gradient at $C$} \\
					$\mathcal{H}[\S](S)$
					& \gdesc{Hessian vector product at $\S$ along direction $S$}
				\end{tabular}
				&
				\begin{tabular}[t]{@{}l@{\hspace{4mm}}l@{}}
					Symbol & Physical significance \\
					\hline\\[-2mm]
					\multicolumn{2}{l}{\textit{Riemannian maps}} \\[1.25mm]
					$\Exp_C(\cdot)$
					& \gdesc{Exponential map at $C$} \\
					$\mathcal{T}_{k+1}$
					& \gdesc{Parallel transport $T_{C_k}\mathcal{S}\to T_{C_{k+1}}\mathcal{S}$ along the geodesic} \\[3mm]
					\multicolumn{2}{l}{\textit{L-BFGS}} \\[1.25mm]
					$m$
					& \gdesc{Number of retained curvature pairs} \\
					$S_i,\,Y_i$
					& \gdesc{Stored step and gradient difference, both in $T_{C_k}\mathcal{S}$} \\
					$\rho_i$
					& \gdesc{Curvature scalar $1/\langle Y_i,S_i\rangle$} \\
					$\gamma_k$
					& \gdesc{Initial inverse-Hessian scaling} \\
					$\mathcal{B}_k$
					& \gdesc{Approximate inverse Hessian, linear operator on $T_{C_k}\mathcal{S}$} \\
					$\tilde{S}_k$
					& \gdesc{Search direction} \\
					$\alpha_k$
					& \gdesc{Step length}\\[3mm]
					\multicolumn{2}{l}{\textit{Trust-region}} \\[1.25mm]
					$\mathcal{H}_k$
                    & \gdesc{Hessian or Hessian approximation used in the TR model} \\
				\end{tabular}
				
			\end{tabular}
		\end{ruledtabular}
        \addtolength{\abovecaptionskip}{-2mm}
		\caption{Notation used throughout the manuscript.}
		\label{tab:notation}
	\end{table*}

	\section{Introduction} \label{sec:intro}
    
	Quantum state tomography (QST) is the process of reconstructing an unknown quantum state from measurement data~\cite{Paris.Rehacek:Book:2004}. It is used to characterize entanglement~\cite{James.etal:PhysRevA:2001,Stricker.etal:PRXQuantum:2022}, benchmark quantum state sources~\cite{Sunada.etal:PRXQuantum:2026}, and track many-body dynamics in quantum simulators~\cite{Lanyon.etal:NatPhys:2017}. It also serves to assess the quantum outputs of learned protocols such as quantum autoencoders~\cite{Zhang.etal:SciAdv:2022} and to estimate security parameters in tomographic quantum key distribution~\cite{Durt.etal:PhysRevA:2008}.

	Its practical cost depends on the time and effort spent making measurements to collect the information and on the computational costs required to turn this data into a physical state estimate. In this paper, we address the latter by applying state-of-the-art optimization methods used in machine learning to the geometry of quantum state estimation and discrimination, while utilizing parallel transport, curvature, and other Riemannian concepts.

    This approach computes a point estimate of the state by maximizing the log-likelihood at a record-breaking speed, selecting the one closest to the desired prior if it is not uniquely determined. The resulting state estimate comes with statistically derived confidence regions, the mean squared error for each measured component, and bounds on its distance from the true state.

    A generic $n$-qubit state has $4^n-1$ independent real parameters. Compressed sensing techniques can reduce reconstruction costs by exploiting low rank~\cite{Gross.etal:PhysRevLett:2010}, while tensor- and neural-network methods use compact representations of suitable state families~\cite{Cramer.etal:NatCommun:2010,Torlai.etal:NatPhys:2018}. When the full density matrix is not required, selected properties can be estimated using classical shadows~\cite{Huang.Kueng.Preskill:NatPhys:2020}. Recent work has also reconstructed general mixed states using complex logistic regression based on Kirkwood--Dirac quasiprobabilities~\cite{Li.etal:2609.15662}.

    We focus on maximum likelihood estimation (MLE), which maximizes the likelihood of the observed measurement outcomes by minimizing the negative log-likelihood over positive semidefinite, unit-trace density operators~\cite{Hradil:PhysRevA:1997,Paris.Rehacek:Book:2004}. From the quantum information perspective, this task is equivalent to minimizing the quantum relative entropy between the measured and the predicted data~\cite{Murk.etal:2606.23777}. Although this objective is convex in the density operator, efficient reconstruction requires enforcing the physical constraints while limiting both the cost per iteration and the number of iterations needed for convergence. Existing solvers include diluted fixed-point iterations~\cite{Rehacek.etal:PhysRevA:2007}, projected~\cite{Bolduc.Knee.Gauger.Leach:npjQI:2017}, accelerated~\cite{Shang.Zhang.Ng:PhysRevA:2017}, and exponentiated~\cite{Li.Cevher:JOptimTheoryAppl:2019} gradient methods, and stochastic dual averaging~\cite{Tsai.Cheng.Li:AISTATS:2024}. More recently, a factorized likelihood formulation with an analytically determined trace-constraint multiplier has enabled efficient reconstruction using limited-memory Broyden--Fletcher--Goldfarb--Shanno (L-BFGS) optimization~\cite{Aditi.Becker:PhysRevA:2025}.

    State factorization and Riemannian optimization provide ways to incorporate physical constraints into the optimization variables~\cite{Banaszek.etal:PhysRevA:2000,James.etal:PhysRevA:2001,Kyrillidis.etal:npjQI:2018,Luchnikov.etal:SciPostPhys:2021,Gaikwad.etal:QuantumSciTechnol:2025,Qin.etal:2607.01608}, while speeding-up the convergence by incorporating non-flat quantum geometry. Riemannian methods have also yielded convergence guarantees for low-rank tomography~\cite{Hsu.etal:PhysRevLett:2024}. Building on general trust-region and quasi-Newton frameworks~\cite{Absil.Baker.Gallivan:FoundComputMath:2007,Journee.etal:SIAMJOptim:2010,Huang.Absil.Gallivan:SIAMJOptim:2018}, we exploit the curvature of the negative log-likelihood on the unit sphere of matrix factors to accelerate maximum-likelihood reconstruction. Our methods require neither a low-rank assumption nor a tensor- or neural-network ansatz.

	We benchmark the devised methods against the standard and currently fastest methods for binary Pauli, local Pauli, and tensor-product tetrahedral measurements, using exact probabilities and sampled frequencies. We compare the time required to reach a common infidelity threshold relative to the maximum-likelihood solution. For eleven qubits tested with sampled data, our method achieves a sixfold acceleration over the reference L-BFGS implementation and a 31-fold speed-up over the projected gradient method, while having improved convergence properties.

    A tomographically incomplete set of measurements can leave several states with the same maximum likelihood. Selecting an estimate then requires an additional criterion, such as maximizing entropy among these states~\cite{Teo.etal:PhysRevLett:2011,Teo.etal:PhysRevA:2012,Teo.Rehacek.Hradil:QuantumMeasQuantumMetrol:2013}, modifying the likelihood with a regularizer~\cite{BlumeKohout:PhysRevLett:2010}, or introducing regularization based on quantum relative entropy~\cite{Oberender.Hohage:2603.04922}. We use Tikhonov regularization, which is inexpensive to incorporate into the proposed algorithms, selecting the maximum-likelihood state closest to a specified prior in Hilbert--Schmidt distance.

    Interpreting a reconstruction also requires quantifying its uncertainty~\cite{Christandl.Renner:PhysRevLett:2012,Faist.Renner:PhysRevLett:2016,Wang.Scholz.Renner:PhysRevLett:2019,deGois.Kleinmann:PhysRevA:2024}. We distinguish sampling fluctuations from ambiguity caused by incomplete measurements and derive local estimates of statistical uncertainty in the quantities constrained by the measurements. We also examine the limitations of Gaussian confidence regions at the boundary of the physical state space~\cite{Scholten.BlumeKohout:NewJPhys:2018}. Separately, we bound the Hilbert--Schmidt distance between physical states with identical measurement probabilities, quantifying the ambiguity that remains even without sampling noise.

    The remainder of this article is organized as follows: Section~\ref{sec:MathPrel.QST} introduces the measurement model and likelihood objective. Sections~\ref{sec:DiffProp.NLL} and \ref{sec:Alg.QST} develop the geometric derivatives and reconstruction algorithms, and Sec.~\ref{sec:Bench.QST.Alg} presents their benchmarks. Section~\ref{sec:incomplete.meas.basis} treats incomplete measurements and regularization, while Sec.~\ref{sec:error.bounds} derives uncertainty estimates and error bounds. Finally, Sec.~\ref{sec:discussion.conclusions} outlines the physical implications of our results.

	\section[Mathematical Preliminaries for Quantum State Tomography]
    {Mathematical Preliminaries\newline for Quantum State Tomography}\label{sec:MathPrel.QST}
	
	\subsection{POVM measurements and informational completeness}
	The aim of QST is to reconstruct an unknown quantum state $\R$ from measurement data. In quantum mechanics, a single measurement yields a random outcome drawn from a probability distribution determined by the state and the measurement. A single outcome therefore provides limited information about $\R$. To reconstruct the state reliably, we measure many identically prepared copies and use the collected outcome statistics to estimate the underlying probability distribution.

	The most general quantum measurement is described by a positive operator-valued measure (POVM)~\cite{Nielsen.Chuang:Book:2010}, a set of operators $\{\tilde{\Pi}_j\}$ on a Hilbert space $\mathscr{H}$, $\dim\mathscr{H}=d$, with $\tilde{\Pi}_j \geq 0$ and $\sum_j \tilde{\Pi}_j = I$. An outcome $j$ occurs with probability 
    \[
        \tilde{p}_j = \Tr[\tilde{\Pi}_j \R]
    \]
    and thus a single POVM only reveals the component of $\R$ in $\operatorname{span}\{\tilde{\Pi}_j\}$. We therefore use a collection of POVMs $\{\tilde{\Pi}^i_j\}$, which is called \emph{informationally complete}~\cite{Prugovecki:IntJTheorPhys:1977, Busch:IntJTheorPhys:1991} if
	\[
		\operatorname{span}\{\tilde{\Pi}^i_j\}_{i,j} = \mathscr{S}(\mathscr{H}),
	\]
	i.e., its elements span the $d^2$-dimensional space of Hermitian operators on $\mathscr{H}$. Then the probabilities $\tilde{p}^i_j$ determine $\R$ uniquely~\cite{DAriano.Perinotti.Sacchi:JOptB:2004}. Prominent examples are complete sets of mutually unbiased bases~\cite{Wootters.Fields:AnnPhys:1989} and symmetric informationally complete POVMs (SIC-POVMs)~\cite{Renes.etal:JMathPhys:2004}. We summarize our notation in Tab.~\ref{tab:notation}.

	In an experiment, each POVM $i$ is measured on $N_i$ copies of the state. Counting the occurrences $n^i_j$ of each outcome yields the relative frequencies $\tilde{f}^i_j = n^i_j / N_i$, which approximate the probabilities $\tilde{p}^i_j = \Tr[\tilde{\Pi}^i_j \R]$. Due to the finite number of measurements, the frequencies are subject to statistical noise. Consequently, the data from different POVMs can be inconsistent with one another: there may be no physical state that reproduces all observed frequencies exactly. Instead of solving for $\R$ directly, we therefore need a measure that quantifies how well the data are described by a candidate state $\S$, and seek the state that best fits the data.

    In the following calculations, we combine all physical POVM elements $\tilde{\Pi}^i_j$ with $\sum_j \tilde{\Pi}^i_j = I$ for all $i$ into a single POVM. It contains the weighted POVM elements
    \[
        \Pi^i_j = w_i \tilde{\Pi}^i_j, \qquad w_i = \frac{N_i}{\sum_i N_i} = \frac{N_i}{N},
    \]
    and the corresponding weighted frequencies are $f^i_j = w_i \tilde{f}^i_j$. This POVM and frequencies satisfy $\sum_{i,j} \Pi^i_j = I$ and $\sum_{i,j} f^i_j = 1$.
    
	\subsection{Log-Likelihood}
	A simple estimator is obtained by minimizing the least-squares distance
    \[
        \S^\ast = \operatorname*{arg\,min}_{\S} \sum_{i,j} \big(f^i_j - \Tr[\Pi^i_j \S]\big)^2
    \]
    between the measured frequencies and the predicted probabilities. Without a positivity constraint on $\S$, minimizing this distance amounts to linear inversion of Born's rule~\cite{Qi.etal:SciRep:2013}. Linear inversion is computationally cheap, but it can return unphysical estimates with negative eigenvalues. Moreover, the least-squares distance is a purely geometric measure. Its interpretation as MLE implicitly assumes independent Gaussian noise of equal variance for all outcomes~\cite{Smolin.Gambetta.Smith:PhysRevLett:2012}. This assumption does not hold for multinomial counting statistics. A statistically motivated measure is the relative entropy (Kullback--Leibler divergence)~\cite{Kullback.Leibler:AnnMathStat:1951}. In binary hypothesis testing, the Chernoff--Stein lemma identifies this divergence as the optimal asymptotic type-II error exponent when the type-I error probability is bounded by a fixed threshold~\cite{Cover.Thomas:Book:2006}. We evaluate this divergence between the measured frequencies $f^i_j$ and the outcome probabilities $p^i_j = \Tr[\Pi^i_j \S]$ predicted by $\S$:
    \[
		D_\mathrm{KL}(\boldsymbol{f} \| \boldsymbol{p}) = \sum_{i,j} \Big[ f^i_j \ln f^i_j - f^i_j \ln p^i_j \Big].
        \label{eq:rel.entropy}
    \]    
	Here, $\Pi^i_j$ denotes the element associated with outcome $j$ of the $i$'th POVM, and we use the convention $0 \ln 0 = 0$. The first term does not depend on $\S$ and can be dropped. Minimizing $D_\mathrm{KL}$ is therefore equivalent to minimizing the negative log-likelihood
	\[
		\L[\boldsymbol{f}, \Pi](\S) = -\sum_{i,j} f^i_j \ln \Tr[\Pi^i_j \S].
		\label{eq:neg.log.likelihood}
	\]
	Up to an additive constant independent of $\S$, this is $1/N$ times the negative logarithm of the likelihood of the observed counts. Its minimizer $\S^\ast$ over all density matrices is the MLE~\cite{Hradil:PhysRevA:1997,Rehacek.etal:PhysRevA:2007}. We therefore solve the constrained optimization problem
    \[
    \begin{split}
        \S^\ast &= \operatorname*{arg\,min}_{\S} \L(\S) \\
        &\quad \text{subject to} \quad \S \geq 0
        \quad \text{and} \quad \Tr[\S] = 1.
    \end{split}
    \label{eq:MLE.problem}
    \]
    These conditions impose nontrivial constraints on the possible minimizers of the negative log-likelihood. They can either be enforced by the optimizer (for instance,
    through fixed-point iterations~\cite{Rehacek.etal:PhysRevA:2007}, projections onto the state space~\cite{Smolin.Gambetta.Smith:PhysRevLett:2012, Shang.Zhang.Ng:PhysRevA:2017}, exponentiated-gradient updates~\cite{Li.Cevher:JOptimTheoryAppl:2019, Youssry.Ferrie.Tomamichel:NewJPhys:2019}), or be embedded directly in the parameterization and geometry of the optimization problem. In what follows, we suppress the arguments in square brackets and write $\L(\S)$, with the dependence on the POVMs and frequencies understood implicitly.

	\section{Log-Likelihood Geometry} \label{sec:DiffProp.NLL}

    The Born probabilities $p^i_j$ are linear in $\S$. The convexity of $-\ln p$ therefore implies that the negative log-likelihood~\eqref{eq:neg.log.likelihood} is convex in $\S$. Since the set of density operators is also convex, any local minimizer we find for~\eqref{eq:MLE.problem} is guaranteed to be global~\cite{Shang.Zhang.Ng:PhysRevA:2017,Murk.etal:2606.23777}. Although the factorization $\S=CC^\dag$ makes the problem nonconvex in $C$, every local minimizer in $C$ still represents a maximum-likelihood state $C C^\dag$ when $k \geq d$~\cite{Aditi.Becker:PhysRevA:2025}.

	To find the MLE, i.e., solve the QST problem~\eqref{eq:MLE.problem}, we use second-order approximations of the negative log-likelihood that require its gradient and Hessian. In Euclidean geometry, the gradients and Hessians can be obtained directly by differentiating~\eqref{eq:neg.log.likelihood}, see Sec.~\ref{sec:Eucliden.Geometry}. However, since we consider a spherical geometry to handle the physical constraints on the state $\S$, the Riemannian gradient belongs to the tangent space at a specific point and is obtained by projecting the Euclidean gradient onto that tangent space. Consequently, we use Riemannian second-order optimization methods. For these methods, we derive the correct Riemannian gradient and Hessian of the negative log-likelihood for the Cholesky-sphere parameterization of the state, see Sec.~\ref{sec:Cholesky.Sphere.Geometry}. 

	\subsection{Euclidean Geometry} \label{sec:Eucliden.Geometry}
    The algorithms developed below use projected Euclidean optimization, optimization on the sphere of matrix factors, or a combination of the two.  In all cases, we use second-order approximations of the negative log-likelihood~\eqref{eq:neg.log.likelihood}. In the flat geometry defined by the Hilbert--Schmidt inner product $\langle A, B\rangle = \Tr[A^\dag B]$, we obtain the gradient~\cite{Murk.etal:2606.23777},
	\[
		\nabla\L(\S) = \sum_{i,j} -\frac{f^i_j}{\Tr[\Pi^i_j \S]} \Pi^i_j.
		\label{eq:E.Grad}
	\]
	By calculating the Fr\'echet derivative of the gradient, we find
	\[
		\mathcal{H}[\S](S) = \sum_{i,j} \frac{f^i_j}{(\Tr[\Pi^i_j \S])^2} \Tr[\Pi^i_j S] \Pi^i_j
		\label{eq:E.Exact.Hessian}
	\]
	for the Hessian evaluated in the direction $S$.

	\subsection{Cholesky-Sphere Geometry} \label{sec:Cholesky.Sphere.Geometry}
    The Cholesky parameterization $\S = C C^\dag$ enforces positive semidefiniteness of matrices. It represents a quantum state when $\Tr[C C^\dag] = 1$, i.e., when $C$ belongs to the unit sphere,
	\[
		\mathcal{S} = \{ C \in \mathbb{C}^{d\times k} \mid \norm{C}^2 = \langle C, C \rangle = 1\},
		\label{eq:unit.sphere}
	\]
	under the real Hilbert--Schmidt inner product
	\[ 
		\langle A, B\rangle = \Re{\Tr[A^\dag B]}.
		\label{eq:cholesky.sc.prod}
	\]
	The negative log-likelihood in the Cholesky parameterization is obtained from~\eqref{eq:neg.log.likelihood} by replacing $\S$ with $C C^\dag$,
	\[
		\L[\mathbf{f},\Pi](C) = -\sum_{i,j} f^i_j \ln(\Tr[C^\dag \Pi^i_j C]).
	\]
	Its gradient with respect to $C$ under the scalar product~\eqref{eq:cholesky.sc.prod} is 
	\[
		\nabla\L(C) = \sum_{i,j} -\frac{2 f^i_j}{\Tr[C^\dag \Pi^i_j C]} \Pi^i_j C.
	\]
	This parameterization has unitary gauge freedom, since the right multiplication of $C$ by a unitary matrix leaves the state $\S$ invariant. This can cause difficulties for classical Newton methods because the Hessian on the unit sphere is singular at stationary points. However, this singularity does not preclude gradient-based optimization, and the gradient is always orthogonal to the gauge directions.

	The unit-trace constraint~\eqref{eq:unit.sphere} for $C$ can be included in the MLE problem~\eqref{eq:MLE.problem} via a Lagrange multiplier as suggested by Aditi and Becker~\cite{Aditi.Becker:PhysRevA:2025}. In this construction, the Lagrange multiplier enforces the trace constraint only at the solution. In our geometric approach, the gradient correction~\eqref{eq:gen.riemann.grad} removes the radial component of the gradient, and updates on the unit sphere preserve the trace constraint such that every iterate represents a physically valid quantum state.

	The unit sphere is a Riemannian manifold on which vectors such as the Riemannian gradient of the negative log-likelihood given in~\eqref{eq:ll.riemann.grad} are elements of the tangent space $T_C\mathcal{S}$ at $C$. The Riemannian optimization computes search directions in the tangent space and updates $C$ on the sphere, preserving normalization. This requires an expression for the gradients of the negative log-likelihood in the tangent space of the unit sphere.

\begin{figure}[http]
        \centering
        \includegraphics[width=\linewidth]{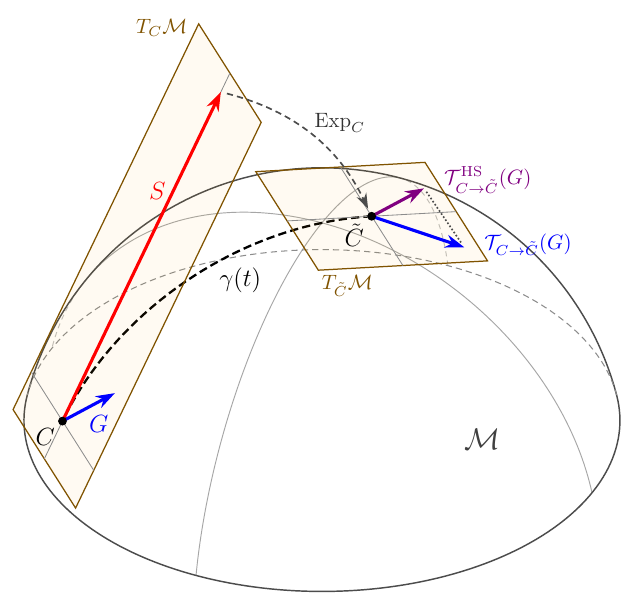}
		\caption{Riemannian geometry for a manifold $\mathcal{M}$. At $C$, we have two vectors $S$ and $G$ in the tangent space $T_{C}\mathcal{M}$. The vector $S$ is retracted to the manifold with the exponential map $\operatorname{Exp}_C(S) = \tilde{C}$, which is the geodesic $\gamma(t)$ with initial velocity $S$ evaluated at $t = 1$. At $\tilde{C}$, we have the parallel transported vector $\mathcal{T}_{C\rightarrow\tilde{C}}(G) \in T_{\tilde{C}}\mathcal{M}$ transported with respect to the geometry of the manifold $\mathcal{M}$. It lives in the tangent space $T_{\tilde{C}}\mathcal{M}$ at $\tilde{C}$, in contrast to the vector $\mathcal{T}_{C\rightarrow\tilde{C}}^\mathrm{HS}(G) \notin T_{\tilde{C}}\mathcal{M}$ transported with respect to the Euclidean geometry.}
        \label{fig:Manifold}
    \end{figure}

	For the unit sphere, the Riemannian gradient $\nabla_\mathrm{R} \L(C)$ at $C$ is a vector in the tangent space $T_C\mathcal{S}$, see Fig.~\ref{fig:Manifold}. It is obtained for the spherical geometry from the Euclidean gradient $\nabla\L(C)$ by removing the radial component parallel to $C$,
	\[
		\nabla_\mathrm{R} \L(C) = \nabla\L(C) - \langle C, \nabla\L(C)\rangle C.
        \label{eq:gen.riemann.grad}
	\]
	Thus, the Riemannian gradient of the negative log-likelihood, which lies in the tangent space $T_C\mathcal{S}$, is
	\[
		\nabla_\mathrm{R}\L(C) = \sum_{i,j} - \frac{2 f^i_j}{\Tr[C^\dag \Pi^i_j C]} \Pi^i_j C + 2 C.
        \label{eq:ll.riemann.grad}
	\]
	
	From the Riemannian gradient, we obtain the Hessian evaluated along $S \in T_C\mathcal{S}$ by calculating the Fr\'echet derivative of the Riemannian gradient~\eqref{eq:gen.riemann.grad} and projecting it into the tangent space $T_C\mathcal{S}$ at $C$, 
    \[
      \label{eq:S.Exact.Hessian}
      \begin{split}
        \mathcal{H}_\mathrm{R}[C](S)
        = D[\nabla\L(C)](S)
           &- \langle C, D[\nabla\L(C)](S)\rangle\, C \\
        &- \langle C, \nabla\L(C)\rangle\, S ,
      \end{split}
    \]  
    where $D[\bullet](S)$ denotes the Fr\'echet derivative along $S$.
    
    An optimization algorithm properly adjusted to the spherical geometry always computes the new step in the tangent space. To translate the step $S$ in the tangent space to the correct movement on the unit sphere, we use the exponential map as the retraction method from the tangent space to the sphere. The exponential map is the geodesic $\gamma(t)$ defined by its initial velocity $\partial_t \gamma(t) |_{t = 0} = S$ evaluated at $t = 1$,
    \[
        \Exp_C(S) = \gamma(1), \quad \mathrm{with} \quad \partial_t \gamma(t) |_{t = 0} = S.
        \label{eq:Exp.Def}
    \]
    For small steps $S$, i.e., $\norm{S} \ll 1$, we can use a second-order approximation of the exponential map. To compare tangent vectors at different points on the sphere, we use parallel transport. It carries a vector $V \in T_C\mathcal{S}$ along the geodesic from $C$ to $\tilde{C}$, defining its parallel counterpart in $T_{\tilde{C}}\mathcal{S}$. The relation between tangent spaces, the exponential map, and parallel transport is illustrated in Fig.~\ref{fig:Manifold}. The exact expressions for the exponential map and parallel transport (labeled by $\parallel$) are~\cite{Alimisis.etal:NeurIPS:2021}
	\begin{subequations}
		\label{eq:Exact.ExpMap.ParTrans}
		\begin{flalign}
			\smash{\raisebox{-1.45\baselineskip}{$\boldsymbol{\parallel}:$}}
			&&
			\Exp_C(S)
			&=
			\cos\bigl(\norm{S}\bigr) C
			+
			\sin\bigl(\norm{S}\bigr) \frac{S}{\norm{S}},
			&&
			\label{eq:Exact.ExpMap}
			\\[0.5em]
			&&
			\begin{split}
				\mathcal{T}_{C\rightarrow\tilde{C}}(V)
				&= V
				- \frac{\langle S,V\rangle}{\norm{S}}
				\sin\bigl(\norm{S}\bigr)C \\
				&\hphantom{{}=V}{}-
				\frac{\langle S,V\rangle}{\norm{S}^{2}}
				\bigl(1-\cos\bigl(\norm{S}\bigr)\bigr)S,
			\end{split}
			&&
			\label{eq:Exact.Par.Trans}
		\end{flalign}
	\end{subequations}
    respectively, where $\tilde{C} = \Exp_C(S)$ denotes the point on the unit sphere obtained by applying the exponential map at $C$ to the tangent step $S$.

	In the limit of small step sizes $\norm{S} \ll 1$, we can expand the exponential map and its corresponding parallel transport equation and obtain the approximate expressions
	\begin{subequations} 
        \label{eq:Approx.ExpMap.ParTrans} 
        \begin{flalign} 
            \smash{\raisebox{-1\baselineskip}{$\boldsymbol{\approx\parallel}:$}} 
            && 
            \Exp_C(S) &\approx \frac{C + S}{\norm{C + S}},
            &&
            \label{eq:Approx.ExpMap}
            \\[0.5em]
            && 
            \mathcal{T}_{C\rightarrow\tilde{C}}(V) 
            &= 
            V + \mathcal{O}\!\left(\norm{S}\norm{V}\right)
            \approx V.
            &&  
            \label{eq:Approx.Par.Trans}
        \end{flalign} 
    \end{subequations}
    The parallel transport approximation has a relative error of order $\norm{S}$. When $\norm{V} = \mathcal{O}(\norm{S})$, its absolute error is $\mathcal{O}(\norm{S}^2)$.

	\section{Algorithms for Quantum State Tomography} \label{sec:Alg.QST}

\begin{figure}
        \centering
        \includegraphics[width=\linewidth]{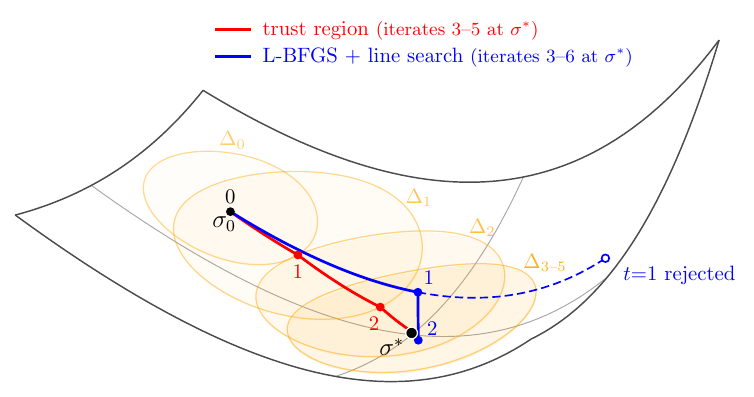}
        \caption{
        Schematic comparison of trust-region methods (red) and L-BFGS with line search (blue). Both start from $\S_0$ and approach the common minimum $\S^\ast$. The circles indicate the boundaries of the trust regions used in the subproblem~\eqref{eq:TR.subproblem}. The trajectories and iteration counts are illustrative.} 
        \label{fig:qN.LBFGS.vis}
    \end{figure}

	Equipped with the gradient and Hessian expressions derived above, we can now formulate new algorithms that exploit curvature information to solve the MLE optimization problem. For well-behaved cost functions, incorporating this curvature information can improve optimization performance. In QST, Aditi and Becker demonstrated this potential by showing that a quasi-Newton method can outperform purely gradient-based methods~\cite{Aditi.Becker:PhysRevA:2025}. Motivated by these results, we consider two classes of optimizers: quasi-Newton methods with line search and trust region methods. The first class builds on the Broyden--Fletcher--Goldfarb--Shanno (BFGS) method, which updates an approximation to the Hessian or its inverse using successive steps and gradient differences~\cite{Broyden:IMAJApplMath:1970a,Broyden:IMAJApplMath:1970b,Fletcher:ComputJ:1970,Goldfarb:MathComput:1970,Shanno:MathComput:1970}. Its limited-memory variant, referred to as L-BFGS, reduces storage requirements by retaining only a limited number of recent step and gradient-difference pairs~\cite{Nocedal:MathComput:1980,Liu.Nocedal:MathProgram:1989,Nocedal.Wright:Book:2006}. For optimization on the unit sphere~\eqref{eq:unit.sphere}, we use a Riemannian formulation of L-BFGS~\cite{Huang.Gallivan.Absil:SIAMJOptim:2015,Huang.Absil.Gallivan:SIAMJOptim:2018}. The second class consists of trust region methods based on quadratic models of the negative log-likelihood, which can be constructed using approximate Hessians. The qualitative behavior of line-search and trust-region methods is illustrated in Fig.~\ref{fig:qN.LBFGS.vis}.

	\subsection{Method Collection}
    The naming conventions are as follows: we denote trust region (TR) methods by
    \[
	    \mathrm{TR}^{(\approx)\parallel/\mathrm{P}}_{\mathrm{E/L/M}},
    	\label{eq:TR.notation}
    \]
    where the superscript $\approx\parallel$ denotes the approximated retraction and parallel transport~\eqref{eq:Approx.ExpMap.ParTrans}, and $\parallel$ the exact retraction and parallel transport~\eqref{eq:Exact.ExpMap.ParTrans}, respectively. The superscript P denotes the projective retraction in the case of the trust region using Euclidean geometry, see Sec.~\ref{sec:E.Geo.PTR}. The subscript indicates whether we use the exact Hessian (E), the mixed approach (M), or the approximate Hessian (L). Analogously, we denote the quasi-Newton method (Sec.~\ref{sec:S.Geo.QN}) based on line search by
    \[
        \mathrm{LS}^{(\approx)\parallel}_{\mathrm{L}}.
    \]
    Super- and subscripts are used in accordance with the trust region convention.

    In addition, we introduce hybrid algorithms that use $\mathrm{TR}_\mathrm{E}^\mathrm{P}$ as bootstrapping. These are combinations of the algorithms defined above, i.e.,
    \[
        \mathrm{TR}_\mathrm{E}^\mathrm{P} \oplus \mathrm{TR}^{\approx\parallel}_\mathrm{L}.
    \]
    That is, we start with a Euclidean trust region and then switch to $\mathrm{TR}^{\approx\parallel}_\mathrm{L}$. Furthermore, we consider $\mathrm{TR}_\mathrm{E}^\mathrm{P} \oplus \mathrm{TR}^{\parallel}_\mathrm{E}$, $\mathrm{TR}_\mathrm{E}^\mathrm{P} \oplus \mathrm{TR}^{\parallel}_\mathrm{M}$, and $\mathrm{TR}_\mathrm{E}^\mathrm{P} \oplus \mathrm{LS}^{\approx\parallel}_\mathrm{L}$. These hybrid methods combine algorithms with different properties, which make them appealing for different settings of the optimization problem. The trust region method in Euclidean geometry makes large steps, and for perfect frequencies, i.e., $f^i_j = p^i_j$, it typically converges fast depending on the measurement. However, for noisy data, the unconstrained minimizer can lie outside the physical state space. When this occurs, the Euclidean trust region method can become inefficient because projection can substantially alter its proposed steps. In this situation, geometry aware methods, such as the Cholesky-sphere trust region, are better suited. We start with the first stage and switch to the second stage if the first stage stopped at the boundary or at the iteration limit. The second stage starts from $C_0=\sqrt{(1-\varepsilon)\S+\varepsilon I/d}$ with $0<\varepsilon\ll1$, which ensures that $C_0$ has full rank. For the hybrid methods, the second-stage parameters differ from those of the standalone method (Tab.~\ref{tab:tr-parameters}). $\mathrm{TR}^\mathrm{P}_\mathrm{E}$ is used only as the first stage of the hybrids and is not benchmarked on its own. A comprehensive overview of the methods we consider is provided in Tab.~\ref{tab:algorithm-overview}.
    
    \begin{table*}[t]
        \newlength{\tabdescwidth}\setlength{\tabdescwidth}{26mm}
        \newcommand{\dcell}[1]{\parbox[t]{\tabdescwidth}{\raggedright #1\strut}}
        \centering
        \footnotesize
        \setlength{\tabcolsep}{4pt}
        \renewcommand{\arraystretch}{1.15}
        
        \begin{tabular}{c l l l l l l c}
            \toprule
            \# & Algorithm & Description & Geometry & Constraints & Globalization & Exp.\ map & Ref. \\
            \midrule
            \multicolumn{8}{l}{\emph{Riemannian methods (this work)}}\\
            1 & $\mathrm{TR}^{\parallel}_\mathrm{E}$ & \dcell{TR with exact Cholesky-Sphere} & Riemannian & intrinsic & trust region & exact & --- \\
            2 & $\mathrm{TR}_\mathrm{E}^\mathrm{P} \oplus \mathrm{TR}^{\parallel}_\mathrm{E}$ & --- & hybrid & intrinsic (2nd stage) & trust region & exact & --- \\
            3 & $\mathrm{TR}^{\parallel}_\mathrm{M}$ & \dcell{TR with exact model} & mixed & intrinsic & trust region & exact & --- \\
            4 & $\mathrm{TR}_\mathrm{E}^\mathrm{P} \oplus \mathrm{TR}^{\parallel}_\mathrm{M}$ & --- & hybrid & intrinsic (2nd stage) & trust region & exact & --- \\
            5 & $\mathrm{LS}^{\approx\parallel}_\mathrm{L}$ & \dcell{Quasi-Newton L-BFGS} & Riemannian & intrinsic & line search & approx. & --- \\
            6 & $\mathrm{TR}_\mathrm{E}^\mathrm{P} \oplus \mathrm{LS}^{\approx\parallel}_\mathrm{L}$ & --- & hybrid & intrinsic (2nd stage) & TR $\to$ line search & approx. & --- \\
            7 & $\mathrm{TR}^{\approx\parallel}_\mathrm{L}$ & \dcell{TR with L-BFGS model} & Riemannian & intrinsic & trust region & approx. & --- \\
            8 & $\mathrm{TR}_\mathrm{E}^\mathrm{P} \oplus \mathrm{TR}^{\approx\parallel}_\mathrm{L}$ & --- & hybrid & intrinsic (2nd stage) & trust region & approx. & --- \\
            \midrule
            \multicolumn{8}{l}{\emph{Reference methods from the literature}}\\
            9 & $\mathrm{LS}_\mathrm{L}$ & \dcell{L-BFGS, Cholesky + Lagrange multiplier} & Euclidean & Lagrange mult. & line search & --- & \cite{Aditi.Becker:PhysRevA:2025} \\
            10 & $\mathrm{PGD}$ & \dcell{projected gradient descent} & Euclidean & projection & line search & --- & \cite{Goncalves.GomesRuggiero.Lavor:OptimMethodsSoftw:2016,Bolduc.Knee.Gauger.Leach:npjQI:2017,Shang.Zhang.Ng:PhysRevA:2017,Armijo:PacificJMath:1966,Bertsekas:IEEETransAutomControl:1976,Nocedal.Wright:Book:2006} \\
            11 & $\mathrm{SDP}$ & \dcell{Least-squares distance} & convex & $\mathrm{SDP}$ constraints & ADMM (SCS) & --- & \cite{Cattaneo.etal:PhysRevRes:2023,Jafarizadeh.Mirzaee.Rezaee:IntJTheorPhys:2007,Skrzypczyk.Cavalcanti:Book:2023} \\
            12 & $\mathrm{LI}$ & \dcell{Linear inversion (least squares)} & Euclidean & projection & non-iterative & --- & \cite{Guta.etal:JPhysA:2020,Mu.etal:Automatica:2020,Qi.etal:SciRep:2013} \\
            \bottomrule
        \end{tabular}
        \caption{Overview of the algorithms compared in this work. The ``Geometry'' column distinguishes methods that operate intrinsically on the unit sphere of matrix factors from those working in the ambient (Euclidean) space or solving a convex program.}
        \label{tab:algorithm-overview}
    \end{table*}
    
	\subsection[Quasi-Newton L-BFGS (LSL)]
	{Quasi-Newton L-BFGS ($\mathrm{LS}^{\approx\parallel}_\mathrm{L}$)} \label{sec:S.Geo.QN}
    The L-BFGS method is a widely used quasi-Newton scheme~\cite{Nocedal:MathComput:1980,Liu.Nocedal:MathProgram:1989,Nocedal.Wright:Book:2006}. At iteration $k$, it does not evaluate or invert the exact Hessian, but instead builds an approximation $\mathcal{B}_k$ of the inverse Hessian from the $m$ most recent pairs of steps $S_j$ and gradient differences $Y_j$. 
    
    In the Riemannian setting, the steps and gradients collected during the optimization belong to tangent spaces at different iterates and can therefore not be combined directly. All stored pairs must first be mapped to the tangent space of the current iterate~\cite{Huang.Gallivan.Absil:SIAMJOptim:2015,Huang.Absil.Gallivan:SIAMJOptim:2018}. We denote by
    \[
      \mathcal{T}_{k+1}\colon\;
      T_{C_k}\mathcal{S}\;\longrightarrow\;T_{C_{k+1}}\mathcal{S}
      \label{eq:Def.Vec.Trans}
    \]
    the parallel transport along the geodesic from $C_k$ to $C_{k+1}=\Exp_{C_k}(S_k)$. The history at iteration $k$,
    \[
  		\begin{aligned} 
   	   		\mathbf{S}_k &= \bigl(S_{k-m},\ldots,S_{k-1}\bigr),\\
      		\mathbf{Y}_k &= \bigl(Y_{k-m},\ldots,Y_{k-1}\bigr),
    	\end{aligned}
	\]
	consists of elements of $T_{C_k}\mathcal{S}$ and is updated as
    \begin{align}
      \mathbf{S}_{k+1} &= \bigl(\mathcal{T}_{k+1}(S_{k-m+1}),\ldots,
          \mathcal{T}_{k+1}(S_{k-1}),\,\mathcal{T}_{k+1}(S_k)\bigr),\nonumber\\
      \mathbf{Y}_{k+1} &= \bigl(\mathcal{T}_{k+1}(Y_{k-m+1}),\ldots,
          \mathcal{T}_{k+1}(Y_{k-1}),\,Y_k\bigr),
          \label{eq:RLBFGS.History.Trans}
    \end{align}
    where the oldest pair is discarded and the new gradient difference
    \[
        \label{eq:RLBFGS.Y.Update}
        Y_k = \nabla_{\mathrm{R}}\L(C_{k+1})
            - \mathcal{T}_{k+1}\bigl(\nabla_{\mathrm{R}}\L(C_k)\bigr)
    \]
    is constructed directly in $T_{C_{k+1}}\mathcal{S}$; it is therefore the only entry that is not transported, whereas $S_k\in T_{C_k}\mathcal{S}$ is.
    
    Because the iterates are matrices, $\mathcal{B}_k$ is most naturally expressed as a linear operator acting on tangent vectors rather than as a matrix. With the real inner product~\eqref{eq:cholesky.sc.prod} on $T_{C_k}\mathcal{S}$, we define for every $Z\in T_{C_k}\mathcal{S}$
    \[
    	\begin{aligned}
      		\mathcal{V}_i[Z] &\defeq Z-\rho_i\,\langle S_i,Z\rangle\,Y_i,\\
      		\mathcal{V}_i^{*}[Z] &\defeq Z-\rho_i\,\langle Y_i,Z\rangle\,S_i,
    	\end{aligned}
	\]
    which are the Riemannian counterparts of $I-\rho_i y_i s_i^{\dagger}$ and its adjoint. Starting from an initial approximation $\mathcal{B}_k^{(0)}$, the stored curvature pairs are then incorporated recursively through
    \[
      \mathcal{B}_k^{(\ell+1)}[Z]
      = \mathcal{V}_{i_\ell}^{*}\Bigl[
          \mathcal{B}_k^{(\ell)}\bigl[\mathcal{V}_{i_\ell}[Z]\bigr]
        \Bigr]
        + \rho_{i_\ell}\,\langle S_{i_\ell},Z\rangle\,S_{i_\ell},
      \label{eq:inv.Hessian.L.BFGS}
    \]
    with $i_\ell=k-m+\ell$, where $\ell=0,\ldots,m-1$, and
    \[
      \mathcal{B}_k^{(0)}=\gamma_k\,\mathrm{id},
      \quad\!
      \gamma_k=\frac{\langle S_{k-1},Y_{k-1}\rangle}
                    {\langle Y_{k-1},Y_{k-1}\rangle},
      \quad\!
      \rho_i=\frac{1}{\langle Y_i,S_i\rangle}.
      \label{eq:B0}
    \]
    Since parallel transport is isometric, the scalars $\rho_i$ and $\gamma_k$ are invariant under $\mathcal{T}_{k+1}$ and need not be recomputed solely because of transport. A pair $(S_i,Y_i)$ is only accepted if the curvature condition $\langle Y_i,S_i\rangle>0$ holds, which keeps $\rho_i$ positive and guarantees that $\mathcal{B}_k$ remains positive definite.
    
    After all $m$ curvature pairs have been incorporated, the approximate inverse Hessian is $\mathcal{B}_k=\mathcal{B}_k^{(m)}$. In practice, $\mathcal{B}_k$ is never assembled explicitly: its action on the gradient is evaluated by the standard two-loop recursion, which requires only inner products and linear combinations of the stored tangent vectors and thus scales as $\mathcal{O}(m)$ tangent-space operations per iteration. The resulting quasi-Newton search direction is
    \[
      \tilde{S}_k=-\mathcal{B}_k\bigl[\nabla_{\mathrm{R}}\mathcal{L}(C_k)\bigr].
    \]
    A line search along the geodesic through $C_k$ in the direction $\tilde{S}_k$ then determines a step length $\alpha_k$ satisfying the (Riemannian) Wolfe conditions~\cite{Wolfe:SIAMRev:1969,Wolfe:SIAMRev:1971}, and the iterate is updated by
    \[
      C_{k+1}=\Exp_{C_k}(S_k),
      \qquad S_k=\alpha_k \tilde{S}_k.
    \]

	The described algorithm for calculating the step and updating the history of steps and gradient differences is summarized in Alg.~\ref{alg:rlbfgs-line-search} and Alg.~\ref{alg:rlbfgs-hist-update} \cite{Yuan.etal:ProcediaComputSci:2016,Huang.Gallivan.Absil:SIAMJOptim:2015,Huang.Absil.Gallivan:SIAMJOptim:2018}.

	A subtle detail is that the L-BFGS inverse Hessian approximation in the presented form transforms covariantly under unitary changes of gauge. This follows from the unitary covariance of the gradients and parallel transport, the unitary invariance of the Hilbert--Schmidt inner product~\eqref{eq:cholesky.sc.prod}, and the scaled identity as $\mathcal{B}_k^{(0)}$. Hence, the resulting density matrix updates are independent of the choice of unitary gauge in the Cholesky parameterization, making L-BFGS a good candidate algorithm. 

    \subsection{Trust Region}
    This class of methods locally minimizes a quadratic model of the cost function,
    \[
        Q_k(S) = \langle \nabla_\mathrm{R}\L(C_k), S\rangle + \tfrac{1}{2} \langle S, \mathcal{H}_k[S]\rangle,
        \label{eq:TR.Q}
    \]
    instead of performing a line search along a prescribed search direction. Here, $\mathcal{H}_k$ denotes the Riemannian Hessian or an approximation to it. The minimization of the quadratic model~\eqref{eq:TR.Q} within the trust region of radius $\Delta_k$, where the model is assumed to be valid, defines the so-called \textit{trust region subproblem},
     \[
        S_k = \operatorname*{arg\,min}_{\|S\| \leq \Delta_k} Q_k(S). 
        \label{eq:TR.subproblem}
    \]
    The resulting step $S_k$ is retracted to the manifold with the exponential map~\eqref{eq:Exp.Def}. To assess the quality of the trial step $S_k$, we calculate the ratio of the actual decrease in the cost function to the decrease predicted by the quadratic model,
	\[
        \rho_k = \frac{\L(C_k) - \L\big(\Exp_{C_k}(S_k)\big)} {-Q_k(S_k)}, 
        \label{eq:TR.trust.ratio}
    \]
    where $-Q_k(S_k)$ is the predicted decrease. If $\rho_k$ is much smaller than one, the quadratic model substantially overestimates the decrease. For $\rho_k \approx 1$, the predicted and actual decreases agree well, whereas for $\rho_k \gg 1$, the model is conservative and underestimates the decrease. Thus, in the first case, we should shrink the trust region radius $\Delta_k$, whereas for $\rho_k \geq 1$ and $\norm{S_k}$ close to $\Delta_k$, we can increase it. This behavior is controlled by the parameters $\kappa_j$ and $\gamma_j$. The pseudocode description of the trust region algorithm is given in Alg.~\ref{alg:trust-region}.

    \begin{algorithm}[t]{Riemannian L-BFGS Method} 
		\label{alg:rlbfgs-line-search} 
        
        \begin{algorithmic}[1] 
			\Require Initial point $C_0 \in \mathcal{S}$, memory size $m \geq 1$, stopping criterion
			\Ensure Approximate minimizer $C^\ast$ 
			\State Set $k \gets 0$ and $\gamma_0 \gets 1$
			\State Initialize empty histories $\mathbf{S}_0 \gets \emptyset$ and $\mathbf{Y}_0 \gets \emptyset$

			\While{the stopping criterion is not satisfied}
				\State Compute the Riemannian L-BFGS search direction 
					\( 
						\tilde{S}_k=-\mathcal{B}_k\bigl[\nabla_{\mathrm{R}}\mathcal{L}(C_k)\bigr],
					\)
				\Statex%
				\parbox[t]{\dimexpr\linewidth-\algorithmicindent-1em\relax}{%
					\setlength{\leftskip}{\algorithmicindent}%
					where $\mathcal{B}_k[\bullet]$ is obtained from the Riemannian L-BFGS two-loop recursion with initial scaling $\mathcal{B}_k^{(0)} = \gamma_k I$.\strut\par
				}
				\State%
				\parbox[t]{\dimexpr\linewidth-\algorithmicindent-1em\relax}{%
					\raggedright%
					Choose a step size $\alpha_k > 0$ satisfying the strong Wolfe conditions \cite{Wolfe:SIAMRev:1969,Wolfe:SIAMRev:1971,More.Thuente:ACMTransMathSoftw:1994,Nocedal.Wright:Book:2006}
				}
                \State Calculate the true step $S_k \gets \alpha_k \tilde{S}_k$ and update the iterate 
				\[ 
					C_{k+1} \gets \operatorname{Exp}_{C_k}(S_k). 
					\label{eq:RLBFGS.Exp}
				\]

                \State%
                \parbox[t]{\dimexpr\linewidth-\algorithmicindent-1em\relax}{%
					\raggedright%
					Update the histories $\mathbf{S}_k$, $\mathbf{Y}_k$, and scaling $\gamma_k$ to $\mathbf{S}_{k+1}$, $\mathbf{Y}_{k+1}$, and $\gamma_{k+1}$ using Alg.~\ref{alg:rlbfgs-hist-update}.
				}
                
				\State Set $k \gets k+1$
			\EndWhile

			\State \Return $C^\ast \gets C_k$ 
		\end{algorithmic} 
	\end{algorithm}
    
	All trust region methods considered here terminate when the trust region radius satisfies $\Delta_k \leq \Delta_{\min}$. This provides a practical stopping criterion when the permitted step size becomes extremely small.
    
    \begin{algorithm}[t]{Riemannian L-BFGS Update} 
		\label{alg:rlbfgs-hist-update} 
        
        \begin{algorithmic}[1] 
        	\Require The current step $S_k$ at $C_k$, the vector transport~\eqref{eq:Def.Vec.Trans}, the gradient $\nabla_\mathrm{R}\L(C_{k+1})$ at the new position, the gradient $\nabla_\mathrm{R}\L(C_{k})$ at the current position, the history of steps $\mathbf{S}_k$ and gradient differences $\mathbf{Y}_k$, the memory size $m$, and the current scaling $\gamma_k$.
			
            \State Transport all stored correction pairs to $T_{C_{k+1}}\mathcal{S}$~\eqref{eq:RLBFGS.History.Trans}.
            \State Define the new correction pair~\eqref{eq:RLBFGS.Y.Update}
            \( 
                S_k \gets \mathcal{T}_{k+1}(S_k), 
                \quad 
                Y_k \gets \nabla_\mathrm{R}\L(C_{k+1}) - \mathcal{T}_{k+1}(\nabla_\mathrm{R}\L(C_{k})). 
            \)

            \If{$\langle S_k,Y_k\rangle_{C_{k+1}} > 0$} 
                \State $\mathbf{S}_{k+1} \gets \mathbf{S}_k$ and $\mathbf{Y}_{k+1} \gets \mathbf{Y}_k$
                \State Append $S_k$ and $Y_k$ to $\mathbf{S}_{k+1}$ and $\mathbf{Y}_{k+1}$
                
                \If{$|\mathbf{S}_{k+1}| > m$} 
                    \State Discard the oldest $S_j$ and $Y_j$ 
                \EndIf 

                \State Update the inverse-Hessian scaling: 
                \( 
                    \gamma_{k+1} \gets \frac{ \langle S_k,Y_k\rangle_{C_{k+1}} }{ \langle Y_k,Y_k\rangle_{C_{k+1}} }. 
                \) 
            \Else
                \State $\mathbf{S}_{k+1} \gets \mathbf{S}_k$ and $\mathbf{Y}_{k+1} \gets \mathbf{Y}_k$
                \State Skip the update and set $\gamma_{k+1} \gets \gamma_k$ 
            \EndIf 

			\State \Return $\mathbf{S}_{k+1}$, $\mathbf{Y}_{k+1}$, $\gamma_{k+1}$
		\end{algorithmic} 
    \end{algorithm}

	In general, trust region models can be based on exact or approximate Hessians. Using the subscript notation introduced in~\eqref{eq:TR.notation}, we consider Euclidean and Cholesky-sphere methods using exact Hessians (subscript $\mathrm{E}$), a mixed method based on exact Hessian information (subscript $\mathrm{M}$), and a Cholesky-sphere method using an L-BFGS Hessian approximation (subscript $\mathrm{L}$).

	\subsubsection[Projective Euclidean Trust Region (TRPE)]
	{Projective Euclidean Trust Region ($\mathrm{TR}^\mathrm{P}_\mathrm{E}$)} \label{sec:E.Geo.PTR}
    The first method is based on the gradient~\eqref{eq:E.Grad} and Hessian~\eqref{eq:E.Exact.Hessian} in Euclidean geometry and a projective retraction to the density matrices. Thus, it is not aware of the state space geometry and has bad convergence properties in case of data corresponding to unphysical states. However, we use it for bootstrapping the other methods considered. This standard trust region method has a small adjustment to handle nonlinear constraints. It uses the quadratic model $Q^\mathrm{E}_k(S)$ set up with the Euclidean gradient~\eqref{eq:E.Grad} and the Hessian~\eqref{eq:E.Exact.Hessian}. The local minimization 
    \[
        \tilde{S} = \operatorname*{arg\,min}_{\norm{S}\leq\Delta_k} Q^\mathrm{E}_k(S)
    \]
    is performed using the Steihaug--Toint or truncated conjugate gradient method~\cite{Toint:SparseMatricesUses:1981,Steihaug:SIAMJNumerAnal:1983,Nocedal.Wright:Book:2006} based on linear conjugate gradients (CG)~\cite{Hestenes.Stiefel:JResNatlBurStand:1952,Fletcher.Reeves:ComputJ:1964}, see Alg.~\ref{alg:steihaug-toint}. To have a valid quantum state, we project $\S_k + \tilde{S}$ into the state space of density matrices by clipping the eigenvalues to the interval $[0,1]$ and normalizing its trace. The new step direction is then the direct difference between the projected state and the current iterate,
    \[
        S_k = P(\S_k + \tilde{S}) - \S_k.
    \]
    Here, $P(\bullet)$ denotes the projection into the density matrix space, which clips the eigenvalues and renormalizes the trace. This is especially important for noisy frequencies, since the corresponding unconstrained minimizer may lie outside the physical state space. When this occurs, an unconstrained trial step may leave the state space, and projection can substantially alter the step. Redefining $S_k$ as the actual projected displacement therefore ensures that the predicted decrease of the quadratic model corresponds to the step actually performed. 
    
	\subsubsection[Exact Mixed Trust Region (TRM)]
	{Exact Mixed Trust Region ($\mathrm{TR}^\parallel_\mathrm{M}$)}
    The second exact trust-region method composes the Euclidean quadratic model $Q^\mathrm{E}_k$, the second-order Taylor expansion of the negative log-likelihood, with the Cholesky-sphere parameterization. For a step $S$ in the tangent space $T_{C_k}\mathcal{S}$ at the current iterate $C_k$, the model is
    \[
        Q^\mathrm{M}_k(S)
        =
        Q^\mathrm{E}_k\left(\big(\Exp_{C_k}(S)\big) \big(\Exp_{C_k}(S)\big)^\dag - C_k C_k^\dag\right),
    \]
    so every trial state has exactly unit trace. Since $Q^\mathrm{M}_k$ is not quadratic in $S$, we solve the subproblem with a truncated Steihaug--Toint iteration using finite-difference Hessian--vector products at $S = 0$. These are linear and symmetric only to leading order, so linear CG is replaced by nonlinear CG of Polak--Ribi\`ere type~\cite{Polak.Ribiere:RevFrInformRechOper:1969,Polyak:USSRComputMathMathPhys:1969,Powell:NumericalAnalysis:1984,Powell:SIAMRev:1986,Gilbert.Nocedal:SIAMJOptim:1992}. This corresponds to the nonlinear variant of Alg.~\ref{alg:steihaug-toint}. The exact model $Q^\mathrm{M}_k$ enters through the trust-region ratio, evaluated at the computed step $S_k$, and the next iterate is $C_{k+1} = \Exp_{C_k}(S_k)$.
	
    \begin{algorithm}[!t]{Trust Region Method}\label{alg:trust-region}
        \begin{algorithmic}[1]
			\Require Initial point $C_0$, initial radius $\Delta_0 > 0$, maximum radius $\Delta_{\max}$, minimum radius $\Delta_{\min}$
            \Require Parameters $0 < \kappa_1 < \kappa_2 < 1$, $0 < \gamma_1 < 1 < \gamma_2$ and $0 < \kappa_3,\kappa_4 < 1$
    
            \Ensure Approximate minimizer $C^\ast$
    
            \State Set $k \gets 0$; initialize the history and scaling if an approximate Hessian is used
    
			\While{(stopping criterion is not satisfied) $\land$ ($\Delta_k > \Delta_{\min}$)}
                \State Build the quadratic model~\eqref{eq:TR.Q},
                \Statex%
                \(
				Q_k(S) = \langle S, \nabla_\mathrm{R}\L(C_k)\rangle + \tfrac{1}{2} \langle S, \mathcal{H}_k(S)\rangle,
                \)
                \Statex%
                \parbox[t]{\dimexpr\linewidth-\algorithmicindent-1em\relax}{%
                    \setlength{\leftskip}{\algorithmicindent}%
                    where $\mathcal{H}_k$ is either the exact Riemannian Hessian $\mathcal{H}_{\mathrm{R}}[C_k]$~\eqref{eq:S.Exact.Hessian} or the approximate Hessian~\eqref{eq:Approx.Hessian}.
                }

                \State Compute solution $S_k$ of the trust region subproblem~\eqref{eq:TR.subproblem},
                \Statex%
                \(
				S_k = \operatorname*{\arg\min}_{\|S\| \leq \Delta_k} Q_k(S).
                \)
    
                \State Compute the ratio $\rho_k$~\eqref{eq:TR.trust.ratio},
                \Statex%
                \(
                    \rho_k = \frac{\L(C_k)-\L(\Exp_{C_k}(S_k))}{-Q_k(S_k)}.
                \)
    
                \State%
				\parbox[t]{\dimexpr\linewidth-\algorithmicindent-1em\relax}{%
					\raggedright%
					Set $C_{k+1} \gets C_k$ and $\Delta_{k+1} \gets \Delta_k$; retain the history and scaling when applicable
				}%

                \If{$\rho_k < \kappa_1$}
                    \State Set $\Delta_{k+1} \gets \gamma_1\Delta_k$
                \ElsIf{$\kappa_2 \leq \rho_k \land
                        0.9\Delta_k \leq \norm{S_k}$}
                    \State Set $\Delta_{k+1}
                        \gets \min\{\gamma_2\Delta_k,\Delta_{\max}\}$
                \EndIf
    
                \If{$\rho_k \geq \kappa_3$}
                    \State Accept the step: $C_{k+1} \gets \Exp_{C_k}(S_k)$
                \EndIf
    
                \If{approximated Hessian $\land$ $\rho_k \geq \kappa_4$}
                    \State Update history for approximated Hessian
                        using Alg.~\ref{alg:rlbfgs-hist-update}.
                \EndIf
    
                \State Set $k \gets k+1$
            \EndWhile
    
            \State \Return $C^\ast \gets C_k$
        \end{algorithmic}
    \end{algorithm}

    \begin{algorithm}[t]{Truncated (Nonlinear) Conjugate Gradient (Steihaug--Toint)}\label{alg:steihaug-toint}
        \begin{algorithmic}[1]
            \Require The current point $C_k$, the gradient $G_k = \nabla_\mathrm{R}\L(C_k)$, the Hessian action $\eta \mapsto \mathcal{H}_k[\eta]$ on $T_{C_k}\mathcal{S}$, the trust-region radius $\Delta_k > 0$, the parameters $\kappa \in (0,1)$, $\theta > 0$, the maximal number of iterations $J$, and the variant $\in \{\text{linear}, \text{nonlinear}\}$.
    
            \State Set $\eta_0 \gets 0$, $r_0 \gets G_k$, $\delta_0 \gets -r_0$ and $\varepsilon \gets \min\bigl(\kappa, \|G_k\|^{\theta}\bigr)\,\|G_k\|$.
			\State If a warm start $V$ is accepted [Eq.~\eqref{eq:warm.start.angle}], set $\eta_0 \gets \alpha^\ast V$ with $\alpha^\ast$ from Eq.~\eqref{eq:warm.start.scale}, $r_0 \gets G_k + \mathcal{H}_k[\eta_0]$, and $\delta_0 \gets -r_0$; $\varepsilon$ is unchanged.
            \If{$\|r_0\| \le \varepsilon$}
                \State \Return $\eta_0$
            \EndIf
    
            \For{$j = 0, 1, \dots, J-1$}
                \State Compute the curvature $c_j \gets \langle \delta_j, \mathcal{H}_k[\delta_j]\rangle$.
    
                \If{$c_j \le 0$}
                    \State Compute $\tau > 0$ such that $\|\eta_j + \tau\delta_j\| = \Delta_k$.
                    \State \Return $\eta_j + \tau\delta_j$
                \EndIf
    
                \State Compute the step length $\alpha_j \gets \|r_j\|^2 / c_j$.
                \If{$\|\eta_j + \alpha_j\delta_j\| \ge \Delta_k$}
                    \State Compute $\tau > 0$ such that $\|\eta_j + \tau\delta_j\| = \Delta_k$.
                    \State \Return $\eta_j + \tau\delta_j$
                \EndIf
    
                \State Set $\eta_{j+1} \gets \eta_j + \alpha_j\delta_j$ and $r_{j+1} \gets r_j + \alpha_j\,\mathcal{H}_k[\delta_j]$.
                \If{$\|r_{j+1}\| \le \varepsilon$}
                    \State \Return $\eta_{j+1}$
                \EndIf
    
                \If{variant $=$ linear}
                    \State $\beta_{j+1} \gets \|r_{j+1}\|^2 / \|r_j\|^2$
                \Else
                    \State $\beta_{j+1} \gets \max\bigl(0,\, \langle r_{j+1},\, r_{j+1} - r_j\rangle / \|r_j\|^2\bigr)$
                \EndIf
    
                \If{$\beta_{j+1} > 10$}
                    \State Restart with $\delta_{j+1} \gets -r_{j+1}$.
                \Else
                    \State Set $\delta_{j+1} \gets -r_{j+1} + \beta_{j+1}\delta_j$.
                \EndIf
            \EndFor
    
            \State \Return $\eta_J$
        \end{algorithmic}
    \end{algorithm}

    This adaptation comes at a cost. The inner iteration uses only second-order information along each search direction $\delta_j$: the curvature $\langle \delta_j, \mathcal{H} \delta_j\rangle$, the step length $\alpha_j = \|r_j\|^2/\langle \delta_j, \mathcal{H} \delta_j\rangle$, and the residual recurrence $r_{j+1} = r_j + \alpha_j \mathcal{H}\delta_j$; only the update of the conjugate direction uses the Polak--Ribi\`ere+ formula. The search directions remain descent directions for the quadratic model used by the inner iteration, since $\langle r_j,\delta_j\rangle = -\|r_j\|^2$ by construction, but the restriction of the mixed model to the line $\eta_j + t\delta_j$ is generally nonquadratic and need not decrease monotonically up to the trust-region boundary. When the iteration is truncated, either because $\langle \delta_j, \mathcal{H}\delta_j\rangle \le 0$ or because $\|\eta_j + \alpha_j\delta_j\| \ge \Delta$, the step is moved to the boundary point $\eta_j + \tau_j\delta_j$, $\tau_j > 0$, $\|\eta_j + \tau_j\delta_j\| = \Delta$. In contrast to the quadratic case, the decrease $Q_k^\mathrm{M}(\eta_j + \tau_j\delta_j) \le Q_k^\mathrm{M}(\eta_j)$ is then no longer guaranteed. We therefore do not impose it in the inner iteration and leave the acceptance of the step to the ratio test of the outer trust-region method. Before the ratio test, the outer iteration checks the predicted decrease and sets $\rho_k=-\infty$ (rejecting the step) if $-Q^\mathrm{M}_k(S_k) \le 0$.

    \begin{table*}[http]
        \centering
        \setlength{\tabcolsep}{7pt}
    
        \begin{tabular}{@{}llcccc@{}}
            \toprule
            Label & Name & combined POVM elements & $\#$ of outcomes $N_\mathrm{o}$ & $\#$ of settings $N_{\mathrm{e}}$ & total $\#$ of POVM elements \\
            \midrule
            \multicolumn{6}{@{}l}{\emph{POVM families}}\\
    
            P2 & Binary Pauli
            & $\{(I\pm W)/(2N_{\mathrm{e}})\}$,
              \ $W\neq I^{\otimes n}$
            & $2$ & $4^n-1$ & $2 (4^n - 1)$ \\[2pt]
    
            \SIC & Tetrahedral
            & $\Pi_1\otimes\cdots\otimes\Pi_n,\
              \Pi_j\in\text{SIC-POVM}$
            & $4^n$ & $1$ & $4^n$ \\[2pt]
    
            PL & Local Pauli
            & $\{P^{\pm}_{i_1}\otimes\cdots\otimes
              P^{\pm}_{i_n}/N_{\mathrm{e}}\}$,
              \ $i_q\in\{x,y,z\}$
            & $2^n$ & $3^n$ & $6^n$ \\
    
            \midrule
            \multicolumn{6}{@{}l}{\emph{Simulation settings}}\\
    
            \multicolumn{6}{@{}l@{}}{%
                $n = 1 \dots 13$; quantum measurement
				transform~\cite{Shang.Zhang.Ng:PhysRevA:2017,Aditi.Becker:PhysRevA:2025} (see App.~\ref{app:qmt});
				random state, cyclically chosen POVM family.
            }\\
    
            \multicolumn{6}{@{}l@{}}{%
                Data: exact ($f^i_j=p^i_j$) and finite sampling, rounded
				$10^4 (4^n - 1) / N_{\mathrm{e}}$
                shots per POVM sampled from a multinomial distribution.
            }\\[2pt]
    
            \bottomrule
        \end{tabular}
        
		\caption{Measurements and simulation settings. All three families are informationally (over)complete. $W\defeq\sigma_{i_1}\otimes\cdots\otimes\sigma_{i_n}$ is an $n$-qubit Pauli string, and $P^{\pm}_{i}\defeq(I\pm\sigma_i)/2$ with $i\in\{x,y,z\}$. $N_\mathrm{o}$ is the number of outcomes of a single setting and $N_{\mathrm{e}}$ denotes the total number of settings. Thus, $N_\mathrm{e}$ normalizes the setting elements so that the combined POVM set sum to $I$.\\
        }%
        \label{tab:povms}
    \end{table*}
    
	The overall time spent solving the trust-region subproblem depends largely on how quickly the inner CG iterations converge. To accelerate this inner optimization, we warm-start CG whenever the previous subproblem terminates on the trust-region boundary, at nonpositive curvature, or because the maximum number of iterations is reached. In this case, we use the previous step $S_{k-1}$, parallel transported to $C_k$ (or, after a rejected step, the untransported previous step) and check its compatibility with the local quadratic model at $C_k$. Specifically, the initial guess $V = \mathcal{T}_{C_{k-1}\rightarrow C_k}(S_{k-1})$ is accepted only if $V$ is aligned with the Riemannian gradient $\nabla_\mathrm{R} \L(C_k)$, i.e., 
    \[
		\label{eq:warm.start.angle}
        |\langle V, \nabla_\mathrm{R} \L(C_k) \rangle| \geq
        c_\mathrm{min} \, \norm{V} \,
        \norm{\nabla_\mathrm{R} \L(C_k)},
	\]
	with $c_\mathrm{min} \in (0, 1)$. An accepted step $V$ is rescaled to the minimizer of the local model along this direction within a slightly shrunken trust region,
	\[
    	\label{eq:warm.start.scale}
    	\alpha^\ast \in \operatorname*{arg\,min}_{|\alpha|\norm{V} \le \zeta\Delta_k}
    	Q_k(\alpha V), \qquad \zeta \in (0, 1),
	\]
	so that the initial guess lies strictly inside the trust region. Otherwise, CG is started from the zero vector in $T_{C_k}\mathcal{S}$, i.e., at the current iterate $C_k$.
    
	\subsubsection[Cholesky-Sphere Trust Region (TRE)]
	{Cholesky-Sphere Trust Region ($\mathrm{TR}^\parallel_\mathrm{E}$)}
    This is another second-order trust region method set up on the Cholesky parameterization for positive semidefiniteness. The trace constraint is enforced using elements from the unit sphere $\mathcal{S}$. The trust region subproblem considers the Riemannian quadratic model with the Riemannian gradient~\eqref{eq:ll.riemann.grad} and Hessian~\eqref{eq:S.Exact.Hessian} and returns a step $S \in T_{C_k}\mathcal{S}$.

    As in the Euclidean trust region method, we use the Steihaug--Toint method with a linear CG to solve the trust region subproblem. As for the mixed trust region method, we use the warm start to boost the convergence of the inner CG optimization.

	\subsubsection[Cholesky-Sphere with L-BFGS (TRL)]
	{Cholesky-Sphere with L-BFGS ($\mathrm{TR}^{\approx\parallel}_\mathrm{L}$)}
    For the trust region method with the L-BFGS Hessian, we have the same history as for the quasi-Newton method. However, we will use the spectral trust-region method and adapt it to Riemannian optimization. The spectral L-BFGS trust-region method uses the matrix form of the L-BFGS Hessian~\cite{Adhikari.etal:WaveletsSparsityXVII:2017,Byrd.Nocedal.Schnabel:MathProgram:1994}
    \[
        \label{eq:Approx.Hessian}
        \mathcal{H}_k = \mathcal{H}_0 - W_k M_k W_k^\dagger,
    \]
    where we have defined the matrices
    \[
        W_k \defeq
        [\mathcal{H}_0 \mathbf{S}_k \ \ \mathbf{Y}_k],
        \quad
        M_k \defeq
        \left[
        \begin{matrix}
            \mathbf{S}_k^\dag \mathcal{H}_0
            \mathbf{S}_k & L_k \\
            L_k^T & -D_k
        \end{matrix}
        \right]^{-1}.
    \]
	The matrix $L_k$ corresponds to the strictly lower triangular and $D_k$ to the diagonal part of $\mathbf{S}_k^\dag\mathbf{Y}_k$. Furthermore, we consider the common choice $\mathcal{H}_0 = \zeta_k I$ with $\zeta_k = 1 / \gamma_k > 0$ a scalar Hessian initialization factor, computed from the newest accepted pair~\cite{Gilbert.Lemarechal:MathProgram:1989,Liu.Nocedal:MathProgram:1989}. For the first iterate, the step size is scaled to the size of the initial trust region, i.e., $\zeta_0=\norm{\nabla_\mathrm{R}\L(C_0)}/\Delta_0$. In the Riemannian setting, the adjoints in these expressions are defined using the inner product on the tangent space. Thus, the adjoint $W_k^\dag$ acts on a vector $\boldsymbol{g}$ by
    \[
        (W_k^\dag \boldsymbol{g})_i
        = \langle (W_k)_i, \boldsymbol{g}\rangle,
    \]
    and similar for a matrix. However, $W M$ is still the standard matrix product. This formulation of the L-BFGS Hessian allows us to directly solve the minimization problem~\eqref{eq:TR.subproblem}. Inserting the approximated Hessian~\eqref{eq:Approx.Hessian}, the subproblem reduces to a set of equations, which can be efficiently solved by a spectral representation of the central matrix~\cite{Adhikari.etal:WaveletsSparsityXVII:2017}. To obtain the spectral representation, we eigendecompose the Gram matrix $W_k^\dag W_k$, of size at most $2m\times2m$, and truncate its spectrum, retaining only eigenvalues $\lambda > \epsilon \lambda_\mathrm{max}$. Since $W_k^\dag W_k$ is positive semidefinite, this cutoff is unambiguous. We solve the small linear system for $M_k$ and eigendecompose the central matrix in the reduced basis. This matrix has size $r\times r$, where $r$ is the number of retained Gram eigenvalues. If $\mathcal{H}_k\succ0$ and the Newton step lies inside the trust region, it is taken directly; otherwise, we solve the secular equation of the spectral form by Newton's method, with the Cauchy step as a fallback. A new pair is accepted only if the new pair has a positive curvature contribution $\langle S_k, Y_k \rangle > 0$.

    In the hybrid method $\mathrm{TR}^\mathrm{P}_\mathrm{E} \oplus \mathrm{TR}^{\approx\parallel}_\mathrm{L}$, we do not scale the gradient to the initial trust-region size, since the preceding Euclidean stage is expected to bring the iterate close to the solution. We initialize the Hessian approximation with the identity, which yields a gradient descent step.

	\section{Benchmarks of the QST Algorithms} \label{sec:Bench.QST.Alg}
    
    \begin{figure*}
	  \centering
	   \includegraphics[width=\textwidth]{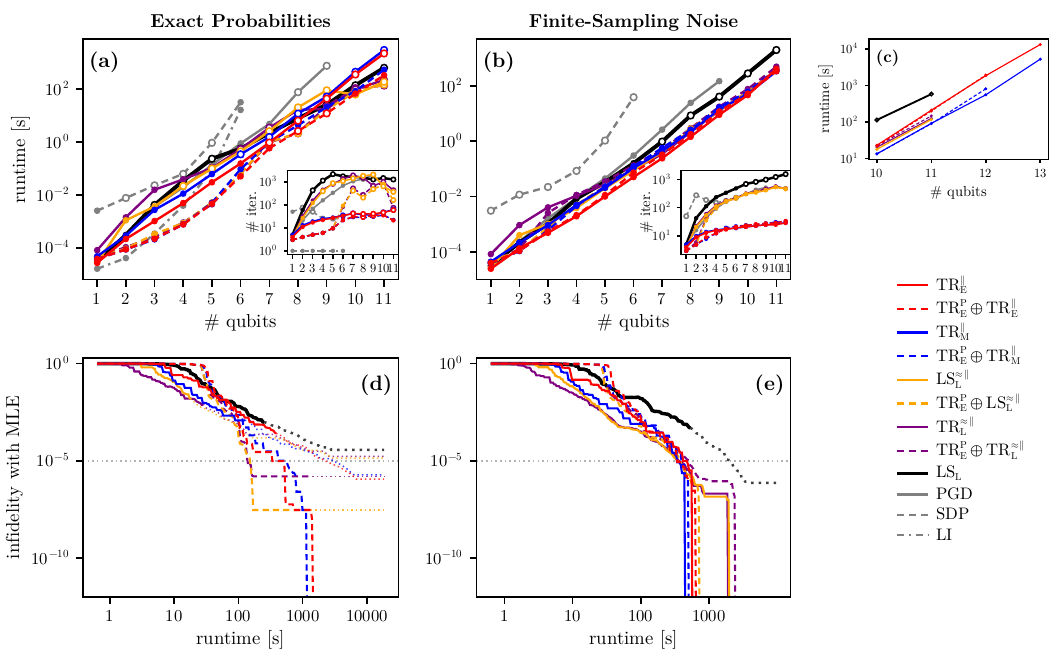}
	   \caption{Runtime scaling and convergence of the reconstruction algorithms, evaluated over 60 (for $n \leq 9$), 15 (for $12 \geq n \geq 10$) and 3 (for $n = 13$) sample states. Runtimes in (a) and (b) are determined from the stored traces as the time at which the infidelity with the MLE first falls below $10^{-5}$. (a), (b)~Weighted median runtime as a function of the number of qubits for (a)~exact probabilities and (b)~shot-noise frequencies. The median is weighted such that each POVM family contributes equally. Insets show the median number of iterations. Filled markers indicate that all runs reached the target infidelity; hollow markers indicate that some did not (the plotted median is a lower bound on the median runtime). (c) shows the median runtime for a reduced set of methods for the P2 POVM family only up to 13 qubits. (d), (e)~Infidelity traces for eleven qubits with (d)~exact probabilities and (e)~shot-noise frequencies. Transitions to dotted lines indicate where some runs stopped at an infidelity with the MLE above $10^{-5}$. Median runtime to reach the target infidelity on sampled data (b), with power-law fits $T(d) = A\,d^{x}$ on the data for $n=5$--$11$ qubits with prefactors and standard deviations are given in Table~\ref{tab:runtime_fits}. This means that for $11$ qubits, both \TRPE{} and \TRPM{} are approximately 6 times faster than \LSL{} and 31 times faster than $\mathrm{PGD}$, while exhibiting better convergence properties. For shot-noise frequencies, the MLE is obtained with $\mathrm{TR}^\parallel_\mathrm{E}$ using the gradient stopping criterion $\norm{\nabla_\mathrm{R} \L(C)}_\infty \leq 10^{-14}$. The parameters used for the algorithms are collected in Tab.~\ref{tab:tr-parameters} in App.~\ref{app:alg.parameter}. All simulations were performed on an AMD Ryzen~7 9700X with 64\,GB of memory.}
		\label{fig:Runtime.Scaling}
	\end{figure*}
    
	We benchmark the algorithms listed in Tab.~\ref{tab:algorithm-overview} using the POVM families listed in Tab.~\ref{tab:povms}. For large numbers of qubits, storing all POVM elements explicitly as matrices exceeds the available memory. Hence, we implement all POVMs using the quantum measurement transformation (QMT)~\cite{Shang.Zhang.Ng:PhysRevA:2017,Aditi.Becker:PhysRevA:2025}, see App.~\ref{app:qmt} for an illustrative example. We use a randomly sampled set of 60 (for $n \leq 9$), 15 (for $12 \geq n \geq 10$) and 3 (for $n = 13$) quantum states covering the entire purity range as test states for both exact and sampled probabilities. The states are post-selected to populate ten purity bins for $n \leq 9$ and five for $n \geq 10$; see App.~\ref{app:qstate.sampling} for details.
    
    For an $n$-qubit run, the benchmark works as follows: We select a state from the set of $n$-qubit test states and assign a POVM family by cycling deterministically through the three families. For this measurement, we calculate the probabilities and create a corresponding shot-noise simulation for a total number of shots
    \[
        N_\mathrm{tot} = (4^n - 1) \cdot 10^4,
    \]
	equally distributed across the different POVM sets and rounded to the nearest integer (0.5 rounded to next even integer), i.e., for binary Pauli measurements this corresponds to $10^4$ shots per setting. We run each iterative MLE algorithm with a gradient-based external stopping criterion (the solvers have interal stopping criteria: the minimum trust-region radius, consecutive rejected steps, the maximum number of iterations $k_\mathrm{max}$, and a failed line search for the L-BFGS methods),
    \[
        \norm{\nabla_\mathrm{R}\L(C)}_\infty \leq 10^{-14},
    \]
	on these data and store the trace of log-likelihood and infidelity values to the MLE. Here, $\norm{\cdot}_\infty$ is the largest modulus of the entries of the gradient matrix at the stored factor $C$. In addition to this criterion, we stop for sampled frequencies when the algorithm reaches the MLE log-likelihood value. The MLE for frequencies with shot noise is predetermined by running $\mathrm{TR}^{\parallel}_E$ with the same stopping criterion. The initial point of all iterative algorithms is the maximally mixed state since it is unbiased in the sense that it assigns equal weight to all states in any orthonormal basis. The robustness of the algorithms for different starting points is demonstrated in App.~\ref{app:robustness}.
    
    \begin{table}[t]
        \centering
        \setlength{\tabcolsep}{8pt}
        \begin{tabular}{@{}lccc@{}}
            \toprule
            Method & $A$ [$\mu$s] & $x$ & range\\
            \midrule
            \TRPE{}  & $1.3\!\pm\!0.4$ & $2.53\!\pm\!0.05$ &  $5$ -- $11$\\
            \TRPM{}  & $6.5\!\pm\!1.3$ & $2.32\!\pm\!0.04$ &  $5$ -- $11$ \\
            \LSL{}   & $2.8\!\pm\!0.7$ & $2.66\!\pm\!0.04$ &  $5$ -- $11$ \\
            $\mathrm{PGD}$      & $1.4\!\pm\!0.4$ & $2.97\!\pm\!0.06$ &  $5$ -- $9$ \\
            \bottomrule
        \end{tabular}
        \caption{Fitted parameters of the power law $T(d) = A\,d^{x}$ for the median runtime required to reach the target infidelity on sampled data. $d=2^n$ is the Hilbert space dimension of $n$ qubits.}
        \label{tab:runtime_fits}    
    \end{table}
    
	\begin{figure*}[p]
	    \centering
		\includegraphics[]{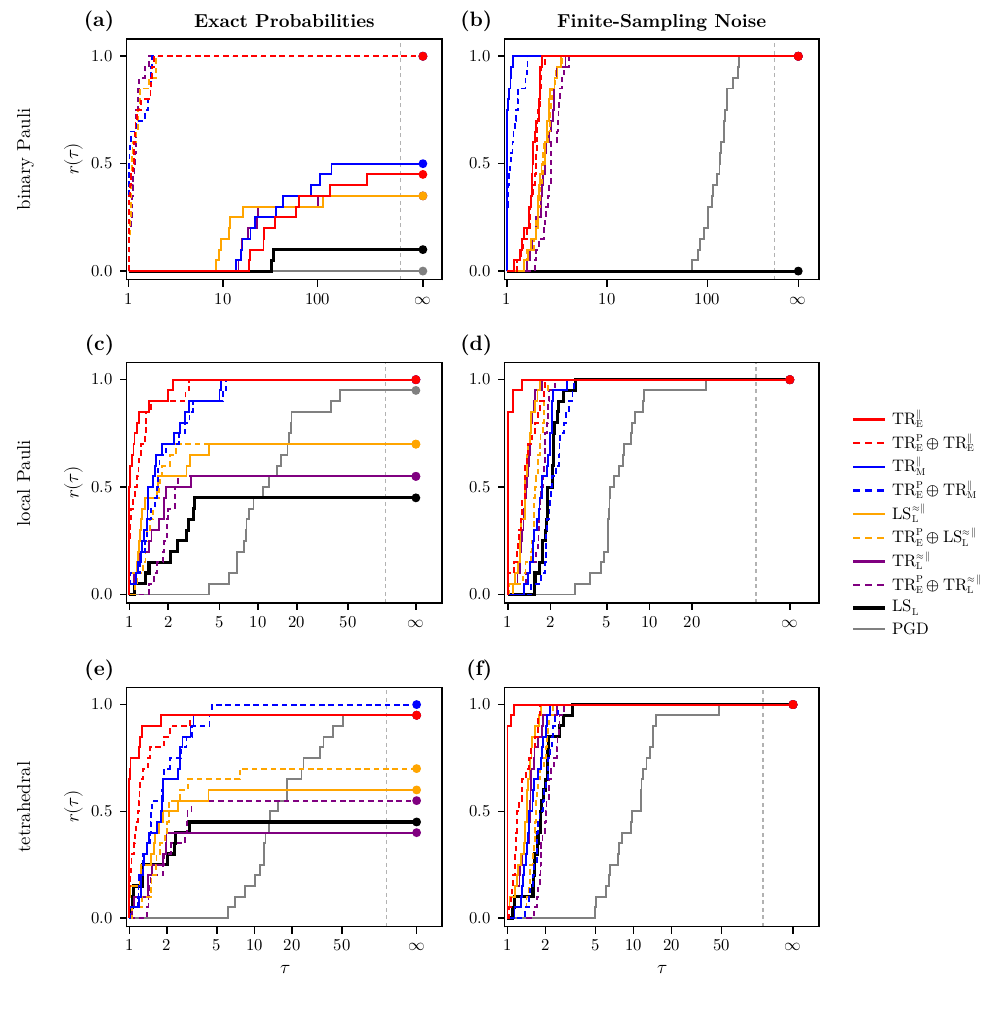}
		\caption{Performance profiles for each POVM family at $n = 9$ qubits, based on the time to reach an infidelity of $10^{-5}$ with the MLE. The left column [(a), (c), (e)] shows results for exact probabilities and the right column [(b), (d), (f)] for shot-noise frequencies. The data are the same as in Fig.~\ref{fig:Runtime.Scaling}. Each family has 20 sample runs combined in its profile and the purity distribution of the states for each POVM family is shown in Fig.~\ref{fig:Purity.Dist.POVM.Bench}. The proposed methods outperform the best established method $\mathrm{PGD}$ and are also at least a factor of two better than the best existing method $\mathrm{LS}_{\mathrm{L}}$ (black), even when implemented with the same, highly optimized gradient code. With shot-noise frequencies, the two fastest proposed methods are about 100 times faster than PGD for P2 measurements, and $\mathrm{LS}_{\mathrm{L}}$ (black) does not reach the target. For PL and \SIC{} measurements, the fastest method, $\mathrm{TR}^\parallel_\mathrm{E}$, is about 5 and 8 times faster than $\mathrm{PGD}$ and about 2 times faster than $\mathrm{LS}_{\mathrm{L}}$ implemented with the same, highly optimized gradient code. The other proposed methods are slightly faster than $\mathrm{LS}_{\mathrm{L}}$. Several methods failed to converge below $10^{-5}$ infidelity in some cases, which is signified by not reaching the upper bound (one) in the graph. This failure was never observed for the hybrid method $\mathrm{TR}_\mathrm{E}^\mathrm{P} \oplus \mathrm{TR}^{\parallel}_\mathrm{M}$ (dashed blue).}
		\label{fig:Perf.Prof.12Q}
	\end{figure*}
    
	During each run, we record the state estimate at every iteration. Afterward, we use these traces to determine when each algorithm first reaches the target infidelity $1-F$ with the MLE $\S^\ast$, where $F(\S,\S^\ast) \defeq \Tr{\sqrt{\sqrt{\S}\S^\ast\sqrt{\S}}}^2$ is the Uhlmann fidelity. This allows a fair comparison of runtimes to reach the same infidelity, independently of the algorithms' internal stopping criteria.
    
    Figures~\hyperref[fig:Runtime.Scaling]{\ref*{fig:Runtime.Scaling}(a)} and~\hyperref[fig:Runtime.Scaling]{\ref*{fig:Runtime.Scaling}(b)} show how the weighted median runtime scales with the number of qubits for exact probabilities and for shot-noise frequencies, respectively. To compute the weighted median and quartiles, we sort all runtimes and assign each run a weight of $1/(3 N_f)$, where $N_f$ is the number of runs for the POVM family $f$ to which it belongs. The median is the first runtime at which the cumulative weight exceeds $1/2$. Since the weights of each family sum to $1/3$, all three families contribute equally to these statistics, regardless of how many runs each contains.
    
	For exact probabilities [Fig.~\hyperref[fig:Runtime.Scaling]{\ref*{fig:Runtime.Scaling}(a)}], the hybrid methods \HTRPE{} and \HTRPM{} perform best. Across all tested qubit numbers, \HTRPM{} is the only method that reaches the target infidelity of $10^{-5}$ with respect to the true state in every run. \HTRPE{} misses one run each for $n=8$ and $n=9$. For smaller systems, other methods also converge in every run: $\mathrm{PGD}$ for $n\le7$ and \TRPE{} for $n\le6$. For P2 measurements, the first projected Euclidean trust-region step from the maximally mixed state already reaches the target, so all hybrids converge after a single iteration (median for $n=9$--$11$). For shot-noise frequencies [Fig.~\hyperref[fig:Runtime.Scaling]{\ref*{fig:Runtime.Scaling}(b)}], all proposed methods perform well and reach the target infidelity with respect to the precomputed MLE. For PL and \SIC{} measurements with $n=9$--$11$, the fastest proposed method is between about $1.2$ and $2$ times faster than \LSL{}. For P2 measurements, \LSL{} does not reach the target infidelity in any run for $n\ge9$.  The trust-region methods with exact second-order models need only a few tens of outer iterations, whereas the L-BFGS-based methods, including the proposed $\mathrm{LS}^{\approx\parallel}_\mathrm{L}$, $\mathrm{TR}^{\approx\parallel}_\mathrm{L}$ and their hybrids, require hundreds or more.

    Fitting the median runtime in Fig.~\hyperref[fig:Runtime.Scaling]{\ref*{fig:Runtime.Scaling}(b)} for sampled frequencies with the power law $T(d) = A\,d^{x}$ yields a law for the typical runtime, reaching as low as $x=2.32$ for the exponent. The fitted parameters are given in Tab.~\ref{tab:runtime_fits}.

	Figures~\hyperref[fig:Runtime.Scaling]{\ref*{fig:Runtime.Scaling}(d)} and~\hyperref[fig:Runtime.Scaling]{\ref*{fig:Runtime.Scaling}(e)} show the weighted median as a function of time (the recorded infidelity trace) for eleven qubits, for exact probabilities and for shot-noise frequencies, respectively. Runs that have already stopped are kept at their final value in the statistics, which causes the traces to flatten at late times. For exact probabilities [Fig.~\hyperref[fig:Runtime.Scaling]{\ref*{fig:Runtime.Scaling}(d)}], only \HTRPE{} and \HTRPM{} reach the target infidelity of $10^{-5}$ with respect to the true state in all runs, which is shown by their filled markers in Fig.~\hyperref[fig:Runtime.Scaling]{\ref*{fig:Runtime.Scaling}(a)} at $n=11$ qubits. Every other method misses the target in at least one run. For shot-noise frequencies [Fig.~\hyperref[fig:Runtime.Scaling]{\ref*{fig:Runtime.Scaling}(e)}], all proposed algorithms converge to the MLE up to numerical precision.

    \begin{figure*}
        \centering
        \includegraphics[width=\textwidth]{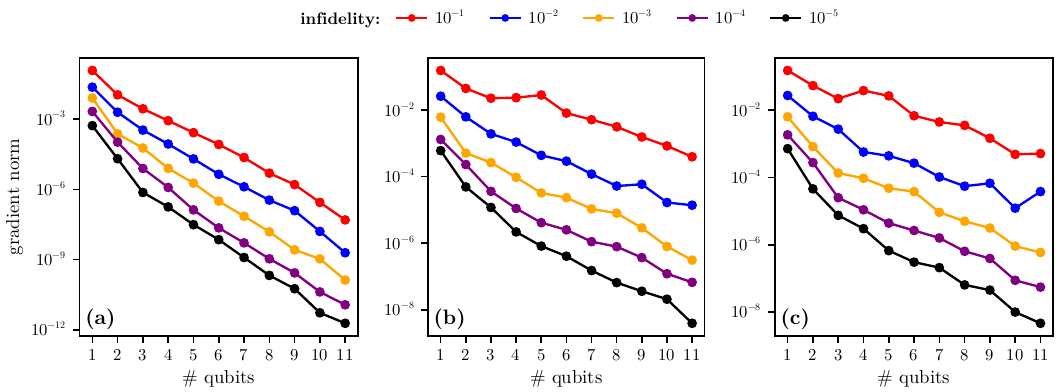}
        \caption{Mean maximum norm $\norm{\bullet}_\infty$ (largest entry modulus, evaluated at the stored factor) of the Riemannian gradient $\nabla_\mathrm{R}\L$ for sampled frequencies, as a function of the number of qubits, required for the \TRPE{} to reach a target infidelity relative to the MLE of $10^{-1}$, $10^{-2}$, $10^{-3}$, $10^{-4}$, and $10^{-5}$. Panels show results for (a) the P2 POVM family, (b) the PL POVM family, and (c) the \SIC{} POVM. The data are the same as in Fig.~\ref{fig:Runtime.Scaling}. The PL and \SIC{} POVMs behave similarly to each other and reach the same infidelity as the P2 family at larger gradient norms.}%
        \label{fig:Grad.Norms}
    \end{figure*}
    
    For a more detailed comparison of the performance of the proposed algorithms, we show in Fig.~\ref{fig:Perf.Prof.12Q} the performance profiles of Dolan and Mor\'e~\cite{Dolan.More:MathProgram:2002} for the 9-qubit data of Fig.~\ref{fig:Runtime.Scaling}, for each POVM family separately. For each of $N_f$ independent reconstructions of randomly chosen target states for each POVM family, we normalize the runtime of each algorithm to reach the target infidelity with the MLE by the runtime of the fastest algorithm in that same run,
    \[
        \tau \defeq \frac{\text{runtime of the algorithm}}
                {\text{runtime of the fastest algorithm}} \geq 1 ,
    \]
    and plot the fraction of runs in which this ratio does not exceed a given value,\footnote{%
    As an example, consider $N = 3$ runs and two algorithms $A$ and $B$ with runtimes $(1.0, 3.0, 2.0)\,\mathrm{s}$ and $(2.0, 1.5, 2.2)\,\mathrm{s}$, respectively. The fastest runtimes are $(1.0, 1.5, 2.0)\,\mathrm{s}$, so that $\tau_A = (1, 2, 1)$ and $\tau_B = (2, 1, 1.1)$. This yields $r_A(1) = 2/3$ with $r_A(\tau) = 1$ for $\tau \geq 2$, and $r_B(1) = 1/3$, $r_B(1.1) = 2/3$, again with $r_B(\tau) = 1$ for $\tau \geq 2$. Algorithm $A$ wins more often, whereas $B$ is never far behind the winner.}
    \[
        r(\tau) \defeq \frac{\#\{\text{runs with } \tau_i \leq \tau\}}{N_f} .
    \]
    Hence, $r(1)$ is the fraction of runs in which the algorithm is the fastest and $r(\tau)$ the fraction in which it is at most a factor $\tau$ slower; an algorithm that always wins has $r(\tau) = 1$ for all $\tau \geq 1$. Thus, efficient algorithms are characterized by a steep increase of $r(\tau)$ near $\tau = 1$.

	The performance profiles in Fig.~\ref{fig:Perf.Prof.12Q} support these observations and further show that convergence depends strongly on the POVM family. For P2 measurements with exact probabilities, every algorithm except the hybrid methods has runs that do not reach the target infidelity. With shot-noise frequencies, all proposed algorithms reach the target infidelity with respect to the MLE, with the \TRPM{}-based algorithms performing best, whereas \LSL{} fails in every run. For PL and \SIC{} measurements, the \TRPE{}- and \TRPM{}-based algorithms perform best, with a slight advantage for those based on \TRPE{}. With exact probabilities, the hybrid variants perform similarly to their base algorithms. With shot-noise frequencies, however, \TREE{} is drawn toward a minimum outside the physical state space, so it no longer accelerates convergence and the base methods outperform their hybrid variants. In particular, \TRPE{} is almost always the fastest method for PL and \SIC{} measurements. Overall, with shot-noise frequencies, the speedup is largest for P2 measurements. There, the two fastest proposed methods are about 100 times faster than $\mathrm{PGD}$, and \LSL{} does not reach the target. For PL and \SIC{} measurements, the fastest proposed method, \TRPE{}, is about 2 times faster than \LSL{} and about 5 and 8 times faster than $\mathrm{PGD}$.

	From the simulation data of Fig.~\ref{fig:Runtime.Scaling}, we empirically derive a stopping criterion for each POVM family considered. In Fig.~\ref{fig:Grad.Norms}, we show the average maximum norm $\norm{\bullet}_\infty$ of the Riemannian gradient $\nabla_\mathrm{R}\L$ for sampled frequencies, as a function of the number of qubits, required for \TRPE{} to reach a specific infidelity with the MLE. The PL and \SIC{} POVM families behave similarly and achieve the same infidelity as the P2 POVM family with approximately three orders of magnitude larger gradient norms.

    \section{Informationally Incomplete Measurements}\label{sec:incomplete.meas.basis}
    
	\subsection{Tikhonov Regularized Log-Likelihood}
	This works for informationally complete (IC) POVMs. In high dimensions, however, the number of bases explodes, and often only a subset of an IC set can be measured. The likelihood then constrains only the components of the density operator within the span of the measured POVM elements. As a result, the MLE need not be unique: there can be a convex plateau of statistically indistinguishable states~\cite{Strandberg:PhysRevAppl:2022,Teo.etal:PhysRevLett:2011,Teo.Rehacek.Hradil:QuantumMeasQuantumMetrol:2013}. This degeneracy hampers optimizers, and it leaves open which estimate to choose. Tikhonov regularization solves both problems: it stabilizes the optimization and lets a prior select a unique MLE.

	To select a specific state from the plateau based on a prior, we add a Tikhonov regularization to the log-likelihood functional. Relative entropy provides a natural regularizer~\cite{Oberender.Hohage:2603.04922}. Here, we use $D(\S_0\|\S)$ with prior state $\S_0$:
	\[
        \ell_D(\S) = \L(\S) - \lambda \Tr[\S_0 \ln \S],
    \]
    where $\lambda > 0$ sets the regularization strength. In the IC case, the true MLE is recovered for $\lambda \to 0$. The regularization, however, enters the gradient as
    \[
    	\nabla \ell_D(\S) = \nabla \L(\S) - \lambda\, \mathcal{K}_{\S}^{-1}(\S_0),
    \]
    where $\mathcal{K}_{\S}^{-1}(X) = \int_0^\infty (\S + tI)^{-1} X (\S + tI)^{-1}\,\mathrm{d}t$ is the inverse of the Kubo--Mori superoperator $\mathcal{K}_{\S}(X) = \int_0^1 \S^{s} X \S^{1-s}\,\mathrm{d}s$. Evaluating $\mathcal{K}_{\S}^{-1}$ is computationally expensive~\cite{Higham:Book:2008}, which makes this regularization impractical for high-dimensional systems.

    \begin{figure*}
		\centering
		\includegraphics[]{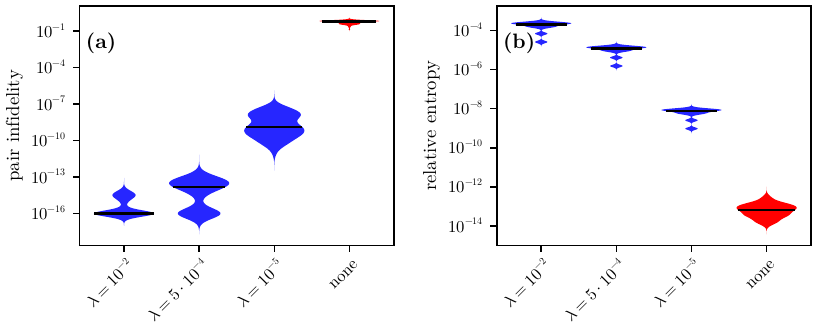}
		\caption{Pair infidelities between reconstructions from different initial states with the same prior and relative entropy [Eq.~\eqref{eq:rel.entropy}] as functions of the regularization strength $\lambda$ for $n = 10$ qubits and the first quarter (acting trivially on the first qubit) of the P2 POVM family. Violin plots show the distributions of (a)~the pair infidelities and (b)~the final relative entropy; black lines mark the medians. The pair infidelities show that without the Tikhonov term, the reconstructed states are far from each other, when starting from a different prior. For growing strength of the regularization parameter $\lambda$, the pairs become identical, therefore losing their dependence on the initial prior. At the same time, strong Tiknonov regularization introduces bias. Relative entropy between the found biased maximizer and the true maximizer disappears when progressively reducing the regularization parameter. We generate 10 different target states and for each target state one prior state and five different starting points of the QST algorithms. The gradient stopping criterion was $\norm{\nabla_\mathrm{R}\ell(C)}_\infty \leq 10^{-14}$. At $\lambda=10^{-5}$, the median pair reconstruction infidelity is approximately $10^{-9}$ and the median relative entropy is approximately $10^{-8}$.}
		\label{fig:Tikhonov}
	\end{figure*}
    
	The specific choice of regularizer is not essential, as any choice penalizes deviations from the prior; we therefore use the Euclidean (Hilbert--Schmidt) distance for simplicity. This yields the cost function
    \[
    	\ell(\S) = \L(\S) + \lambda \norm{\S - \S_0}^2.
    	\label{eq:LL.Tikhonov}
    \]
    In the limit $\lambda \to 0$, it selects from all MLE states the one closest to the prior $\S_0$ in Euclidean distance. The resulting gradient is
    \[
    	\nabla\ell(\S) = \nabla\L(\S) + 2 \lambda (\S - \S_0),
        \label{eq:E.grad.LL.Tikhonov}
    \]
    and for the Cholesky-sphere parameterization with respect to the real Hilbert--Schmidt inner product
    \[
        \begin{aligned}
    	   \nabla_\mathrm{R}\ell(C)
    	   &=
    	   \nabla_\mathrm{R}\L(C) + 4 \lambda (C C^\dag - \S_0) C \\
    	   &\qquad - 4 \lambda \langle C, (C C^\dag - \S_0) C\rangle\, C.
        \end{aligned}
    	\label{eq:grad.LL.Tikhonov}
	\]
    The Riemannian Hessian follows from projecting the Fr\'echet derivative of the Euclidean gradient onto the tangent space and adding the curvature correction of the sphere. For a tangent vector $S$ with $\langle C, S \rangle = 0$, we obtain
    \[
        \begin{aligned}
            \mathcal{H}^{\lambda}_\mathrm{R}[C](S) = D[\nabla\ell(C)](S) & - \langle C, D[\nabla\ell(C)](S)\rangle\, C \\
            & - \langle C, \nabla\ell(C)\rangle\, S,
        \end{aligned}
    	\label{eq:hess.LL.Tikhonov}
	\]
    with $\nabla\ell(C) = \nabla\L(C) + 4\lambda (C C^\dag - \S_0) C$ directly obtained from~\eqref{eq:E.grad.LL.Tikhonov}. These are simple additions to the gradient suitable for large system sizes. 

    Considering the optimization algorithms introduced earlier, we keep the regularization parameter $\lambda$ fixed during each optimization run. The L-BFGS variants approximate the Hessian using a history of gradient evaluations. Changing $\lambda$ during the optimization would modify the objective function and introduce inconsistent curvature information, potentially impairing convergence. We therefore perform a sequence of optimizations with successively chosen regularization parameters, using the converged solution from the previous run as the initial point for the next. By gradually reducing $\lambda$, this continuation strategy allows us to approach the MLE that is closest to the prescribed prior state $\S_0$.

    \subsection{QST Simulation}
	For the simulation, we include Tikhonov regularization in \TRPE{} by replacing the gradient and Hessian of the unregularized negative log-likelihood with the gradient~\eqref{eq:grad.LL.Tikhonov} and Hessian~\eqref{eq:hess.LL.Tikhonov} of the regularized negative log-likelihood~\eqref{eq:LL.Tikhonov}. In the simulation, we use the sequence
    \[
        \pmb{\lambda} = (10^{-2}, 5\cdot10^{-4}, 10^{-5})
        \label{eq:Reg.Param.Seq}
    \]
    of regularization parameters to approximate $\lambda \rightarrow 0$. For a working Tikhonov regularization, we require that, independently of the initial state of the optimization, the algorithm with Tikhonov regularization yield a unique minimizer while maintaining its convergence properties.

	To test these properties, we use Tikhonov-regularized \TRPE{} with the parameter sequence~\eqref{eq:Reg.Param.Seq}, a non-IC POVM, and randomly chosen target states $\R_i$, each with the maximally mixed state as prior $\S^\mathrm{p}_i=I/d$, i.e., pairs $(\R_i, \S^\mathrm{p}_i)$. The data are the exact Born probabilities of the target states, without shot noise. For each of these pairs, we record the obtained minimizer $\S^\ast_{ij}$ from a random initial state $\S^{(0)}_{ij}$ of the algorithm,
	\[
		(\R_i, \S^\mathrm{p}_i), \S^{(0)}_{ij} \xRightarrow{\mathrm{TR}^\parallel_\mathrm{E}} \S^\ast_{ij}.
	\]
	We then calculate all pair infidelities over the minimizers obtained from the random initial optimizer states
	\[
		1 - F^{i}_{jk} = 1 - F(\S^\ast_{ij}, \S^\ast_{ik})
		\label{eq:Tikhonov.Pair.Infidelities}
	\]
	for each target-prior state pair. In addition, we record the relative entropy as a measure of convergence.

    For the simulation, we used ten randomly sampled 10-qubit target states, with the maximally mixed state as the prior. For each target state, we randomly sampled five initial states. Figure~\ref{fig:Tikhonov} shows the resulting pair infidelities~\eqref{eq:Tikhonov.Pair.Infidelities} and relative entropies, plotted as violin distributions with median lines after each optimization in the regularization sequence. For reference, the corresponding unregularized values, obtained with the same solver at $\lambda = 0$, are also shown. In the left panel, the unregularized pair infidelities are several orders of magnitude larger than the regularized ones, indicating greater variation among estimates obtained from different initial states. In contrast, the regularized pair infidelities remain small for all three values of the regularization parameter $\lambda$. The right panel shows the relative entropy between the measured frequencies and the reconstructed probabilities, defined in~\eqref{eq:rel.entropy}. As $\lambda$ decreases, the relative entropy decreases, and the regularized estimate converges to the true MLE in the limit of vanishing regularization, as expected from theory.

	\section{Error Bounds} \label{sec:error.bounds}
    
	Quantum states are density operators, which are elements of the real vector space $\mathscr{S}(\mathscr{H})$ of self-adjoint operators on the Hilbert space $\mathscr{H}$, equipped with the Hilbert--Schmidt inner product~\eqref{eq:cholesky.sc.prod}.
    In QST, the measured POVM elements $\Pi^i_j$ span the measured subspace
    \[
        \mathcal{M} = \operatorname{span}\{\Pi^i_j\}_{i,j} \subseteq \mathscr{S}(\mathscr{H}),
    \]
    within which the components of the true state can be estimated. The unobserved directions form the orthogonal complement
    \[
        \mathcal{M}_\perp = \{ X \in \mathscr{S}(\mathscr{H}) \mid \tr(X \Pi^i_j) = 0 \ \text{for all } i, j \},
    \]
    which is not fixed by the measurement data. These directions are therefore free parameters, constrained only by the positivity of the state. Consequently, each state decomposes into $\R = \R_\parallel \oplus \R_\perp$, where $\R_\parallel \in \mathcal{M}$ can be estimated with the QST reconstruction algorithms and $\R_\perp \in \mathcal{M}_\perp$ is estimated using a prior assumption, subject to the physicality constraints of $\R$. Thus, two fundamentally different types of error arise. The first originates from noise in the measurements and determines the error of $\R_\parallel$ within the measured subspace $\mathcal{M}$. The second concerns the unobserved directions $\R_\perp$ in $\mathcal{M}_\perp$.

    \subsection{Error in the observed degrees of freedom}
	We now consider the observed degrees of freedom and ask how the MLE $\S^\ast$ (or, in Cholesky parameterization, $C^\ast$) responds to a perturbation $d\tilde{\boldsymbol{f}}$ of the measured frequencies. The MLE $\S^\ast$ may be rank deficient, $\rank\S^\ast=r\le d$. We write the MLE with rank $r$ in the Cholesky parametrization $\S^\ast(C^\ast) = C^\ast C^{\ast\dag}$, with $C^\ast\in\mathbb{C}^{d\times r}$ of full column rank. 
    
	The MLE maximizes the log-likelihood functional. Thus, the tangential part of the gradient, the Riemannian gradient, vanishes at the MLE. This stationarity condition, $\mathcal{F}(\tilde{\boldsymbol{f}},C^\ast)\equiv\nabla_\mathrm{R}\L(C^\ast)=0$, restricted to a fixed rank of $C^\ast$ and the orthogonal complement of the kernel of the Riemannian Hessian $\mathcal{H}_\mathrm{R}[C^\ast]$, defines an implicit function $C^\ast=C^\ast(\tilde{\boldsymbol{f}})$ that expresses the MLE in terms of all measured frequencies. In terms of the operator $R = \sum_i f_i\,\Pi_i/\operatorname{Tr}[\Pi_i\S^\ast]$, this condition reads $RC^\ast=C^\ast$, which is the factorized form of the fixed-point equation $R\S^\ast=\S^\ast$ underlying the $R\S R$ iteration~\cite{Hradil:PhysRevA:1997,Paris.Rehacek:Book:2004,Rehacek.etal:PhysRevA:2007}. The linearized implicit function, $dC^\ast = \mathcal{H}_\mathrm{R}^+ G d\tilde{\boldsymbol{f}}$, obtained from the implicit function theorem, yields the linear map between a deviation $d\tilde{\boldsymbol{f}}$ of the measured frequencies and the response of the MLE $dC^\ast$ in the Cholesky parameterization.

    The response of the MLE $\S^\ast$ follows directly from the Jacobian $\mathcal{J}$ of $\S^\ast(C^\ast)$, and a projection $P_{\!\mathcal{M}}$ onto the measured subspace $\mathcal{M}$ removes the unmeasured directions in the self-adjoint operator space $\mathscr{S}(\mathscr{H})$. This results in a superoperator form of the covariance matrix of the MLE. A detailed derivation is provided in App.~\ref{app:Obs.Error}.

    The resulting covariance matrix for the MLE $\S^\ast$ follows from the estimated covariance matrix of the measured frequencies
    \[
		\Sigma_{\tilde{\boldsymbol{f}}} = \bigoplus_{i} \frac{1}{N_i} \Bigl(\operatorname{diag}\tilde{\boldsymbol{f}}^i-\tilde{\boldsymbol{f}}^i\tilde{\boldsymbol{f}}^{iT}\Bigr),
	\]
	where $\tilde{\boldsymbol{f}}^i$ is the vector of all measured frequencies in the  $i$th setting that is independent of all other settings in the considered POVM family. To leading order, the response of the MLE in the measured subspace to deviations of the frequencies is linear, $d\S^\ast = P_{\!\mathcal{M}}\mathcal{J}\mathcal{H}_\mathrm{R}^+ G d\tilde{\boldsymbol{f}}$. Using the linear response and the covariance matrix of the measured frequencies yields the standard form of the covariance matrix for the MLE $\S^\ast$, $\Sigma_\S \in \mathbb{R}^{2d^2\times 2d^2}$, and the mean squared error (MSE) of the MLE $\S^\ast$, as real-valued matrix equations for vectorized states~\cite{vanderVaart:Book:1998}:
    \begin{align}
		& \Sigma_\S = P_{\!\mathcal{M}} \, \mathcal{J} \, \mathcal{H}_\mathrm{R}^{+} \, G \, \Sigma_{\tilde{\boldsymbol{f}}} \, G^T \,\mathcal{H}_\mathrm{R}^{+} \, \mathcal{J}^T \, P_{\!\mathcal{M}}, \label{eq:Cov.Mat} \\
		& \mathrm{MSE} \equiv \mathbb{E}\bigl\|P_{\!\mathcal{M}}(\S^\ast-\R)\bigr\|_\mathrm{HS}^2 \overset{\ast}{=} \Tr[\Sigma_\S], \label{eq:HS.MSE.ObsErr} \\
        & \overset{\ast}{=}
        \begin{cases} 
            =, & \text{$\S^\ast$ inside state space}\footnotemark[\numexpr\value{footnote}+1\relax] \\
            \approx, & \text{$\S^\ast$ on the boundary}
        \end{cases} \nonumber
	\end{align}%
    In the interior, the equality holds to leading order in the frequency fluctuations. At the boundary, we use the trace of the linearized covariance as an estimate of the MSE in the measured subspace.
    \setcounter{footnote}{1}
    \footnotetext{For ``$=$'', the MLE $\S^\ast$ lies in the interior of the state space. If its full confidence region also lies in the interior, this suggests that noisy data will typically yield a physical state with full rank.}%
	Here, $G$ maps a variation $d\tilde{\boldsymbol{f}}$ of the frequencies to the negative of the first-order change in the Riemannian gradient $\nabla_\mathrm{R}\L(\tilde{\boldsymbol{f}}, C^\ast)$ at fixed $C^\ast$.\footnote{The Riemannian gradient $\mathcal{F}(\tilde{\boldsymbol{f}},C^\ast)\equiv\nabla_\mathrm{R}\L(C^\ast)$ vanishes at the MLE, however $G = -\partial_{\tilde{\boldsymbol{f}}} \mathcal{F}$ is the derivative of the defining function with respect to the measured frequencies $\tilde{\boldsymbol{f}}$ and is in general non-zero.}\ The change is in the tangent space at the MLE $-G d\tilde{\boldsymbol{f}} \in T_{C^\ast}\mathcal{S}$ and measures how far the perturbation pushes the Riemannian gradient away from zero at the MLE. The pseudo-inverse of the Riemannian Hessian, $\mathcal{H}_\mathrm{R}^+$, then gives the displacement $dC^\ast$ that cancels this residual. Together, $\mathcal{H}_\mathrm{R}^+ \, G d\tilde{\boldsymbol{f}}$ describes how the estimator must move so that it stays stationary when the frequencies are perturbed. This matches a single Newton step taken from the unperturbed MLE: the perturbed gradient is corrected by the inverse Hessian. The Jacobian $\mathcal{J}$ maps the MLE response $dC^\ast$ into the density matrix space and the projection $P_{\!\mathcal{M}}$ restricts it to the measured subspace $\mathcal{M}$. The sandwich form of the covariance matrix~\eqref{eq:Cov.Mat} follows directly from propagating the frequency covariance linearly through this response.
    
	When $\boldsymbol{p}^i=\boldsymbol{f}^i$, i.e., the predicted frequencies generated from the state estimate match the measured frequencies exactly, and $r=d$, i.e., the state estimate is full rank, the covariance matrix collapses to
    \[
        \Sigma_\S = P_{\!\mathcal{M}}\,\mathcal{J}\, (\mathcal{H}_\mathrm{R}^{+}/N)\, \mathcal{J}^\dag\,P_{\!\mathcal{M}}.
        \label{eq:covariance.matrix}
	\]
	Here, $\mathcal{H}_\mathrm{R}$ is exactly the (per-shot) classical Fisher information matrix $\mathcal{I}$ of the measurement. Hence $\mathcal{H}_\mathrm{R}^{+}/N = (N \mathcal{I})^+$ is the inverse of the total Fisher information of N shots. The Moore--Penrose pseudo-inverse inverts $\mathcal{I}$ on its range and discards its kernel, which is the form of the Cram\'er--Rao bound for singular Fisher information. After mapping with $\mathcal{J}$ and projecting with $P_{\!\mathcal{M}}$, the kernel directions drop out. $\Sigma_\S$ is therefore the inverse Fisher information mapped to the density matrix, and it does not depend on the chosen parameterization.
    
\begin{figure*} 
        \centering
        \includegraphics[]{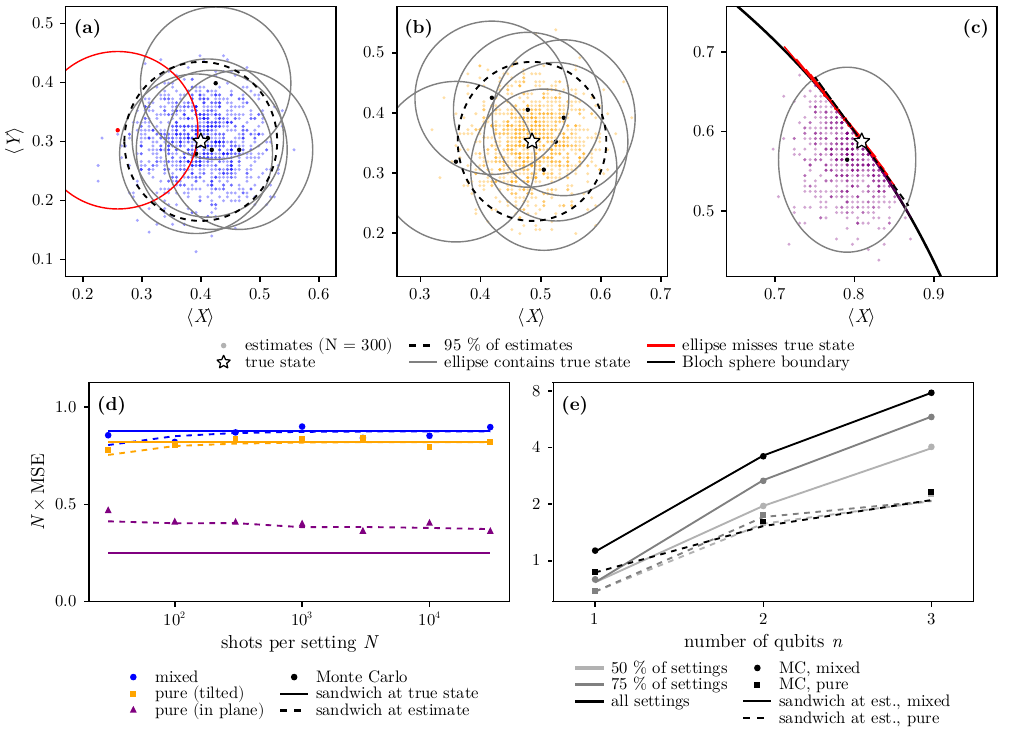}
		\caption{Confidence ellipsoids and mean squared error (MSE) $\mathbb{E}\bigl[\|P_{\!\mathcal{M}}(\hat\S-\R)\|_\mathrm{HS}^2\bigr]$ of the MLE in the measured subspace $\mathcal{M}$. (a)--(c)~A single qubit in which only $X$ and $Y$ are measured, each with its binary Pauli POVM, so $\mathcal{M}$ is the $x$--$y$ plane of the Bloch ball. The true state $\R$ (star) is (a)~mixed, (b)~pure but tilted out of the plane, so that its projection lies inside the disk, and (c)~pure and in the plane, on the boundary of the disk. Dots: projections of MLEs from $N=300$ shots per setting. Black dashed: nominal $95\%$ confidence region predicted by the sandwich covariance at $\R$. Solid: nominal $95\%$ confidence ellipses around single MLEs, computed at the estimate; grey if they contain $\R$, red otherwise. (d)~$N$ times the MSE versus the number of shots per setting $N$ for the three states in (a)--(c). Markers show Monte Carlo averages; lines show the sandwich prediction at the true state (solid) and averaged over the MLEs (dashed). (e)~$N$ times the MSE at $N=10^4$ versus the number of qubits $n$, for random mixed (circles, solid) and pure (squares, dashed) states and random subsets of $50\%$, $75\%$ and $100\%$ of the Pauli settings (light to dark). Lines show the sandwich prediction averaged over the MLEs. Each point is averaged over three random states. For $n=1$ both incomplete subsets reduce to the $x$--$y$ plane.}
        \label{fig:confidence_ellipse}
    \end{figure*}

	This is the standard Fisher-information error bar of maximum-likelihood QST~\cite{Banaszek.etal:PhysRevA:1999,James.etal:PhysRevA:2001,Paris.Rehacek:Book:2004,Usami.etal:PhysRevA:2003,Hradil.Mogilevtsev.Rehacek:PhysRevLett:2006,deBurgh.etal:PhysRevA:2008,Rehacek.Mogilevtsev.Hradil:NewJPhys:2008,Sugiyama.Turner.Murao:PhysRevA:2011,Rehacek.Teo.Hradil:PhysRevA:2015,Teo:Book:2015}. When the true state projects onto the boundary of the measured state space, the Gaussian approximation to the fluctuations of the MLE can fail and these error bars need not attain their nominal coverage~\cite{BlumeKohout:arXiv:2012,Christandl.Renner:PhysRevLett:2012,Scholten.BlumeKohout:NewJPhys:2018,Faist.Renner:PhysRevLett:2016}. The trace of the sandwich covariance~\eqref{eq:Cov.Mat}, averaged over the fitted states, can still approximate the MSE in the measured subspace (see Fig.~\ref{fig:confidence_ellipse}).
    
    We used the real-valued vectorization defined by
    \begin{align}
        \Vec{V}
        &=\begin{pmatrix}
            \operatorname{vec}\operatorname{Re}V\\
            \operatorname{vec}\operatorname{Im}V
        \end{pmatrix}
        \in\mathbb{R}^{2dr}, \\
        \langle V,W\rangle
        &=\operatorname{Re}\Tr[V^\dag W]
        =\Vec{V}^T\,\Vec{W}.
    \end{align}
    The Jacobian of $\S^\ast(C^\ast)$ has the superoperator form $\mathcal{J} V = V C^{\ast\dag} + C^\ast V^\dag$, which translates to the real-valued vectorized form
    \[
        \mathcal{J} = R(C^\ast) + L_d(C^\ast)\,T,
    \]
    where $L_d(C^\ast)\Vec{V^\dag}$ is the vectorization of the left multiplication $C^\ast V^\dag$, $R(C^\ast) \Vec{V}$ is the vectorization of the right multiplication $V {C^\ast}^\dag$, and $T$ is the matrix form of the adjoint operator, $\Vec{V^\dag} = T \Vec{V}$ (see App.~\ref{app:Vec.Obs.Error} for the explicit form of the matrices). 

    The vectorized Riemannian Hessian $\mathcal{H}_\mathrm{R}$~\eqref{eq:S.Exact.Hessian} can be expressed using the Euclidean gradient $\nabla\L$ and Hessian $\mathcal{H}$ in the Cholesky parameterization in an orthonormal tangent-space basis as
    \[
		\tilde{\mathcal{H}}_\mathrm{R} = U_T^T\bigl(\mathcal{H} + 2 I_{2dr}\bigr)U_T,
    \]
	where $U_T$ is a $2dr\times(2dr-1)$ matrix whose columns form an orthonormal basis of the tangent space $T_{C^\ast}\mathcal{S}$ at the MLE $C^\ast$. These columns are eigenvectors with eigenvalue $1$ of the vectorized tangent-space projection operator $I-\Vec{C}\Vec{C}^T$. The pseudo-inverse in the full vectorized coordinates, used in the covariance formula, is $\mathcal{H}_\mathrm{R}^+=U_T \tilde{\mathcal{H}}_\mathrm{R}^+U_T^T$. The explicit forms of the Euclidean gradient and Hessian, using $M^i_j=L_r(\Pi^i_j)$, are
  	\begin{align}
    	\nabla\L &= -2\sum_{i,j}\frac{f^i_j}{p^i_j}\,M^i_j \Vec{C}, \label{eq:Vec.E.grad}\\
    	\mathcal{H} &= 4\sum_{i,j}\frac{f^i_j}{(p^i_j)^2}\,M^i_j\Vec{C}\,\Vec{C}^TM^i_j -2\sum_{i,j}\frac{f^i_j}{p^i_j}\,M^i_j ,
  	\end{align}
	with $p^i_j=\Tr[\Pi^i_j\S^\ast] = \Vec{C}^TM^i_j\Vec{C}$.

	The vectorized translation operator $G \in \mathbb{R}^{2dr \times \sum_i m_i}$, where $m_i$ is the number of outcomes of POVM $i$, follows directly from the derivative of the Riemannian gradient~\eqref{eq:ll.riemann.grad}, that is equivalent up to a constant with~\eqref{eq:Vec.E.grad}, with respect to the measured frequencies $\tilde{\boldsymbol{f}}$. The column corresponding to outcome $(i,j)$ is the vector $2(w_i/p^i_j)\,M^i_j\Vec{C}$, so the matrix reads
    \[
        G = \left(2\frac{w_1}{p^1_1}M^1_1\Vec{C}, \dots, 2\frac{w_i}{p^i_j}M^i_j\Vec{C}, \dots \right),
    \]
    where $w_i=N_i/N$ arises from differentiating the weighted frequencies with respect to the measured frequencies $\tilde{f}^i_j$.

    The free directions are removed by the orthogonal projector onto the measured subspace $\mathcal{M}$, spanned by the POVM elements of all measurement settings. To construct it, we collect the vectorized POVM elements $\Pi^i_j$ as the columns of the matrix $\Phi$. These columns span the vectorized space $\mathcal{M}$, but they need not be orthonormal or linearly independent. We therefore take a thin singular value decomposition (SVD), $\Phi=U\operatorname{diag}(s_\ell)\,V^T$, and keep the left singular vectors with $s_\ell>\tau s_{\max}$. They form the columns of $Q_\mathcal{M}$, an orthonormal basis of $\mathcal{M}$. The projector is then the real-valued matrix
    \[
        P_{\!\mathcal{M}} = Q_\mathcal{M}Q_\mathcal{M}^T .
    \]
	Since $P_{\!\mathcal{M}}$ depends only on the measurement settings, it is computed once and is the same for every estimate. The gauge directions are already annihilated by $\mathcal{J}$, and the remaining free directions are pushed forward into $\mathcal{M}_\perp$, so $P_{\!\mathcal{M}}$ removes them without an eigendecomposition of $\mathcal{H}_\mathrm{R}$ or a threshold on its spectrum.

	The covariance matrix $\Sigma_\S$ also determines the shape of the confidence region. Let $\Sigma_\S$ be the covariance matrix~\eqref{eq:Cov.Mat} with $m = \rank\Sigma_\S$. Its eigenvectors correspond to Hermitian operators $E_k$ in the orthogonal complement of the null space $\mathcal{N}$ with eigenvalues $\lambda_k$. Since $\Sigma_\S$ vanishes on the trace direction and on $\mathcal{M}_\perp$, the confidence ellipsoid must be written with the pseudo-inverse on the range of $\Sigma_\S$:
	\[
		\mathcal{E}(c)=\Bigl\{\S^\ast + \delta : \
  	     \Vec{\delta}^T \Sigma_\S^{+}\,\Vec{\delta}\le c^2,\
  	     \Vec{\delta}\in\operatorname{ran}\Sigma_\S\Bigr\}.
  	    \label{eq:ellipsoid}
	\]
	Its principal axes are the $E_k$, with semiaxes $c\sqrt{\lambda_k}$. In the large-$N$ limit the quadratic form is $\chi^2_m$-distributed, so a confidence level $1-\alpha$ requires $c^2=\chi^2_m(1-\alpha)$. For example, when $m=2$, a $95\%$ confidence ellipse has $c\approx2.4477$. Appendix~\ref{app:Vec.Obs.Error} outlines the numerical construction.

    In extreme statistics where a frequency is exactly zero, the estimated variance in this direction collapses. To avoid this collapse, we can place independent symmetric Dirichlet priors with parameter $\alpha>0$ on the outcome probabilities of each POVM, leading to the posterior covariance matrix of these probabilities, i.e.,
    \begin{align}
		\tilde{\Sigma}_{\bar{\boldsymbol{p}}} &= \bigoplus_i \frac{\operatorname{diag}\bar{\mathbf{p}}^i - \bar{\mathbf{p}}^i\bar{\mathbf{p}}^{iT}}{N_i+m_i\alpha+1}, \\
        \bar{p}^i_j &= \frac{n^i_j+\alpha}{N_i+m_i\alpha},
    \end{align}
    where $\bar{\boldsymbol{p}}^i$ is the posterior mean probability vector for POVM $i$. 

	In Fig.~\hyperref[fig:confidence_ellipse]{\ref*{fig:confidence_ellipse}(a--c)}, we show confidence ellipsoids for a single qubit in which only $X$ and $Y$ are measured, computed from Monte Carlo sampled frequencies. The true state is mixed in (a), pure and tilted out of the measured plane in (b), and pure and in the measured plane in (c). For the states in (a) and (b),  the projection onto the measured subspace lies inside the disk, all MLEs have full rank, and the ellipsoids reach the nominal coverage of $95\%$. In (c) the true state lies on the boundary of the projected state space, meaning that about half of the MLEs are pure. At a pure MLE the covariance is singular: its kernel is the direction normal to the boundary, and the ellipsoid collapses to a segment tangent to the boundary. These degenerate ellipsoids contain the true state only when it lies on that segment. The overall coverage therefore drops to about $50\%$, while the coverage within the span of the ellipsoids stays at $95\%$. The confidence ellipsoid thus captures the fluctuations tangent to the boundary, but not those normal to it. The same happens for random pure states of two and three qubits (not shown): almost every MLE is rank deficient, and the coverage of the ellipsoids drops to nearly zero, whereas the coverage within their span stays between $91\%$ and $99\%$. For pure states the confidence ellipsoid is therefore not a valid confidence region in general.

    \begin{figure*}
        \centering
        \includegraphics[]{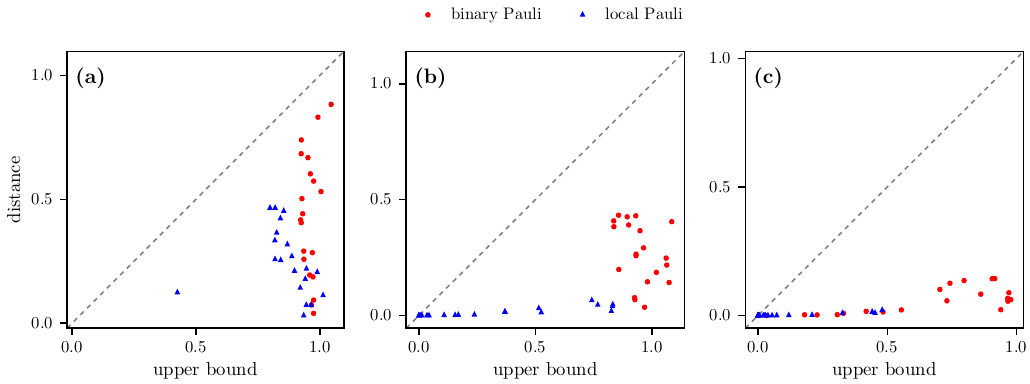}
        \caption{True squared Hilbert--Schmidt distance plotted against unobserved error bound~\eqref{eq:Unobserved.Error.Bound} for 20 sampled 4-qubit states equally distributed in purity. In (a) we consider $5\%$, in (b) $15\%$, and in (c) $30\%$ of the settings in the corresponding POVM family, therefore probing progressively larger portions of the Hilbert-space. For instance, for (a), we choose a random subset of rounded $5 N_\mathrm{e} / 100$ settings from the corresponding family. We consider the two families: binary Pauli (red circles) and local Pauli (blue triangles). On the dashed gray line, the true squared distance and the bound coincide; any state above this line would violate the bound. All tested cases satisfy the bound. As more settings are measured, the squared distance between the estimate and the true state generally decreases. The bound nevertheless tends to become looser relative to this distance because the measured probabilities may still be compatible with a pure state that differs substantially from the estimate in the unobserved directions.}
        \label{fig:Error.Bound.OCS}
    \end{figure*}
    
	The MSE of the MLE [Eq.~\eqref{eq:HS.MSE.ObsErr}] is nevertheless predicted well, as shown in Fig.~\hyperref[fig:confidence_ellipse]{\ref*{fig:confidence_ellipse}(d)} for the states of (a--c), scaled by the number of shots $N$. The prediction averaged over the MLEs agrees with the Monte Carlo MSE for all three states, including the pure state in (c). For reference, we also show the prediction evaluated at the true state, which is in general not accessible. It is accurate for (a) and (b) but underestimates the MSE in (c) by about $40\%$, because the covariance at the pure true state contains only the fluctuations tangent to the boundary.

	In Fig.~\hyperref[fig:confidence_ellipse]{\ref*{fig:confidence_ellipse}(e)}, we show how the MSE scales with the number of qubits $n$, for random subsets of the Pauli settings. For each $n$ we draw three random mixed and three random pure states and, for each state, generate $200$ independent data sets with $N=10^4$ shots per setting. From these we compute the Monte Carlo MSE and the mean predicted MSE over the MLEs, both scaled by $N$. For mixed states the two agree within the statistical uncertainty of a few percent. For pure states with $n=2$ and $3$, the prediction slightly underestimates the Monte Carlo MSE, by up to about $10\%$. The predicted MSE therefore remains a good estimate of the error. 

    \subsection{Bounds on the unobserved degrees of freedom}
	We continue by bounding the Hilbert--Schmidt distance $\norm{\R - \S^\ast}_\mathrm{HS}$ in the unobserved degrees of freedom between the true state $\R$ and the estimate $\S^\ast$. Thus, we define the orthogonal projection superoperators $\mathcal{P}_\parallel$ and $\mathcal{P}_\perp \defeq 1 - \mathcal{P}_\parallel$ that project a state into the measured subspace and the orthogonal complement, respectively. With these orthogonal projectors, we can decompose the state into parts belonging to the observed and unobserved subspaces, 
    \[
        \Ket{\R_\parallel} = \mathcal{P}_\parallel \Ket{\R}
        \qquad\text{and}\qquad 
        \Ket{\R_\perp} = \mathcal{P}_\perp \Ket{\R}.
    \]
     Here, $\Ket{\R} = \operatorname{Vec}(\R)$ is the vectorized form of the density matrix $\R$. As $\Ket{\R_\parallel}$ and $\Ket{\R_\perp}$ belong to distinct subspaces, they obey the orthogonality relation,
    \[
        \BraKet{\R_\parallel}{\R_\perp} = 0,
    \]
    with the Hilbert--Schmidt inner product $\BraKet{A}{B} = \Tr[A^\dag B]$.

    We assume that the estimated state $\S$ has the same measurement statistics as $\R$. Hence, we have $\Ket{\S_\parallel} = \Ket{\R_\parallel}$ in the measured subspace. Under this assumption, the distance of the true state $\R$ and the estimated state $\S$ is
    \[
        \norm{\R - \S}^2_\mathrm{HS} = \BraKet{\R}{\R} - \BraKet{\S_\parallel}{\S_\parallel} + \BraKet{\S_\perp}{\S_\perp} - 2 \BraKet{\R_\perp}{\S_\perp}.
    \]
    To upper bound this distance, we need to bound the two unknown quantities: the purity of the true state $\Tr{\R^2} = \BraKet{\R}{\R}$ and the overlap $\BraKet{\R_\perp}{\S_\perp}$ of the components of the states in $\mathcal{M}_\perp$. 
    
	We can upper bound the purity by a semidefinite program ($\mathrm{SDP}$). On two copies of the Hilbert space, $\mathscr{H}\otimes\mathscr{H}$, the purity is linear in $X = \R\otimes\R$: $\Tr{\R^2} = \Tr{\mathbb{S} X}$, where $\mathbb{S}$ is the swap operator. Every state $\R$ compatible with the data therefore gives a feasible $X = \R\otimes\R$ of the program below. Dropping the non-convex product constraint and optimizing over general $X$ yields the $\mathrm{SDP}$
	\[
    	P_\R = \max_X \Tr[\mathbb{S} X],
	\]
	subject to
	\begin{subequations}
    	\begin{align}
        	X &\succeq 0,\\
        	\Tr{\omega} &= 1,\\
        	\Tr_1[X] = \Tr_2[X] &\eqdef \omega,\\
        	\Tr{\omega\Pi^i_j} &= p^i_j \qquad \forall\, i, j,\\
        	\Tr{X(\Pi^i_j \otimes \Pi^i_k)} &= p^i_j\,p^i_k \qquad \forall\, i, j, k,
    	\end{align}
	\end{subequations}
	so that $\Tr{\R^2} \le P_\R$ for every state consistent with the measured probabilities. The trivial bound $P_\R \le 1$ always holds; it may be used instead when the $\mathrm{SDP}$ bound is close to one anyway.
    
	The second unknown term can also be bounded using $\mathrm{SDP}$, as it behaves like a special observable~\cite{Keith.etal:PhysRevA:2018}. We rewrite the problem into the standard $\mathrm{SDP}$ form by introducing the Hermitian variable $X$, which corresponds to $\Ket{X} = \Ket{\S_\parallel} + \Ket{\R_\perp}$. Using the new variable $X$, the problem reads
    \[
        W = \min_{X} \BraKet{X}{\S_\perp},
    \]
    subject to
    \begin{subequations}
        \begin{align}
            X &\succeq 0, \\
            \Tr{X} &= 1, \\
            \mathcal{P}_\parallel \Ket{X} &= \Ket{\S_\parallel}.
        \end{align}
    \end{subequations}

    Combining the upper bound on the purity and the lower bound on the overlap, we get the final upper bound on the squared distance
    \[
        \norm{\R - \S}^2_\mathrm{HS} \leq P_\R - \BraKet{\S_\parallel}{\S_\parallel} + \BraKet{\S_\perp}{\S_\perp} - 2 \, W.
        \label{eq:Unobserved.Error.Bound}
    \]
    In Fig.~\ref{fig:Error.Bound.OCS}, we show a test of this bound in a 4-qubit setting. We sample 20 random states (equal distribution in purity) and choose a subset of the full binary or local Pauli POVM family. For each test state, we find the MLE and calculate the error bound~\eqref{eq:Unobserved.Error.Bound}. The figure shows that all tested states satisfy the bound. For local Pauli measurements with $15\%$ or $30\%$ of the settings, the MLE is close to the true state, while the bound can be substantially larger than the actual squared distance, as shown in Fig.~\hyperref[fig:Error.Bound.OCS]{\ref*{fig:Error.Bound.OCS}(b,c)}.

	\section{Discussion and Conclusions} \label{sec:discussion.conclusions}

    We introduced second-order methods for maximum-likelihood quantum-state reconstruction and benchmarked them on systems of up to eleven qubits, using three measurement families and 60 states per dimension spanning a broad range of purities. We also demonstrated 13-qubit tomography for one measurement family, identifying 67 million parameters in the process. Because the benchmark does not impose a prescribed low rank, it provides a direct comparison of solvers that enforce the full physicality constraints of the reconstructed state.
    
    The runtime scaling of the methods is exponential in the number of qubits, which is unavoidable given the exponentially growing number of identifiable parameters. The fitted runtime of the best-performing methods range from $d^{2.32}$ to $d^{2.52}$, corresponding to a factor of about $5.0$ to $5.7$ in runtime per additional qubit. These exponents are close to the recently reported exponent of $d^{9/4}$ for square matrix multiplication~\cite{OpenAI2026MatrixMultiplicationLowerBound,OpenAI2026MatrixMultiplicationUpperBound,AmanovVanDenBergZuiddam2026,Shpilka2026MatrixMultiplication}, which provides a useful benchmark for methods dominated by dense matrix products. Furthermore, the trust-region methods require little memory, storing only two versions of the density matrix at a time. Even L-BFGS, which was specifically designed to limit memory use, requires more storage because it also retains a short history of differences between successive iterates and gradients. This memory saving is a major advantage at large qubit counts, where storage requirements grow exponentially.
    
    We further found that convergence speed depends strongly on the measurement family because different POVM elements induce different log-likelihood geometries. Local tetrahedral and local Pauli measurements showed similar performance across the benchmarks, with the exact-gradient trust-region method fastest for both. For highly nonlocal binary Pauli measurements, the trust-region method using the exact mixed model was fastest, and L-BFGS failed to converge in high dimensions.

    In the 11-qubit benchmarks with sampled frequencies, the fastest proposed method achieved a median speedup of $31$ over an optimized implementation of $\mathrm{PGD}$. It also ran about six times as fast as optimized L-BFGS in runs where L-BFGS converged. The hybrid method using the exact mixed model converged in every 11-qubit run shown in  Fig.~\ref{fig:Perf.Prof.12Q}. Other methods often failed to converge. Overall, the Riemannian second-order methods reached the target accuracy faster and more reliably. Methods using exact second-order models performed best across the POVM families tested. With exact probabilities, the hybrid methods were fastest.

    The benchmarks also reveal a difference in how the Euclidean and Riemannian methods enforce physicality. Euclidean projection is particularly effective with exact probabilities, for which the MLE coincides with the true state. With sampled frequencies, a trial step can produce an unphysical state. The projection restores physicality by setting negative eigenvalues to zero and rescaling the state to unit trace. Since this operation need not decrease the negative log-likelihood, it can substantially alter an otherwise favorable trial step. The Riemannian method optimizes a local quadratic model of the negative log-likelihood directly in the Cholesky parameterization. This helps explain why Euclidean projection is less effective in the benchmarks with sampled frequencies.

    Well-chosen overcomplete measurement sets can improve reconstruction accuracy for a fixed number of shots~\cite{deBurgh.etal:PhysRevA:2008}, but processing the resulting data can increase runtime and memory use. For local Pauli tomography, the dominant cost in our implementation comes from processing the full table of outcome counts. The $3^n$ settings each have $2^n$ possible outcomes, giving $6^n=d^{\log_2 6}\approx d^{2.585}$ entries, compared with $\mathcal{O}(d^2)$ for the other measurement schemes considered here. The resulting increased requirements led us to omit local Pauli tomography from simulations at $n=12$ and $n=13$. Similar post-processing costs can arise in full-state reconstruction from Haar-random or global Clifford measurements. For example, directly accumulating dense classical-shadow snapshots requires processing $d^2$ matrix entries per shot~\cite{Huang.Kueng.Preskill:NatPhys:2020,Lowe.Nayak:ACMTOCT:2025}, an overhead that may limit the practicality of this approach at comparable system sizes.
    
    Our second contribution addresses reconstruction from tomographically incomplete measurements. In this setting, the measurement statistics generally leave more than one state consistent with the data, and Tikhonov regularization allows us to incorporate prior information. In the limit of vanishing regularization, the method selects the MLE closest to the specified prior state in Hilbert--Schmidt distance. Our 10-qubit reconstructions using a subset of binary Pauli measurements show that, for a fixed prior,  different initial states yield nearly identical regularized estimates. Tikhonov regularization thus provides a reproducible estimate even when the MLE is nonunique. In the vanishing-regularization limit, the data determine the set of MLEs, and the prior determines which one is selected.

    Our third contribution provides a complementary analysis of reconstruction uncertainty. We linearize around the fitted state and propagate the covariance of the measured frequencies to quantify the statistical uncertainty in the measured subspace of the reconstructed state. We also derive bounds on how far apart states with identical measurement statistics can be. Together, these analyses distinguish uncertainty due to finite sampling from ambiguity due to incomplete measurements. Collecting more samples can reduce statistical uncertainty. Resolving directions that are unidentifiable under the chosen measurement family requires additional measurement settings. The covariance estimates predict the MSE well in the regimes tested. For pure states, the corresponding confidence ellipsoids can have coverage well below the nominal level. The $\mathrm{SDP}$ bounds on errors in unmeasured directions can also be substantially larger than the actual errors in those directions.

    Together, these results make full-state tomography practical at larger system sizes, quantify statistical uncertainty through mean squared error estimates for each measured component, and put rigorous bounds on the ambiguity left by incomplete measurements.

    \section*{Acknowledgments}
	This research was supported by the Czech Science Foundation through the Junior Star grant 25-17250M (FM, SM and D\v{S}) and by Charles University in Prague through PRIMUS/25/SCI/027 (D\v{S}).

    \section*{Data availability}
    The source code used to generate the benchmark results in Figs.~\ref{fig:Runtime.Scaling}, \ref{fig:Perf.Prof.12Q}, and~\ref{fig:Grad.Norms}, the Tikhonov regularization results in Fig.~\ref{fig:Tikhonov}, and the purity distribution in Fig.~\ref{fig:Purity.Dist.POVM.Bench} is available at \href{https://github.com/fmueller42/MLQSTviaRO/}{https://github.com/fmueller42/MLQSTviaRO/}.
	\vfill

	\bibliographystyle{bibstyle}
	\bibliography{fqst_references}

@article{Oberender.Hohage:2603.04922,
	author = {F. Oberender and T. Hohage},
	title = {Quantum Relative Entropy Regularization for Quantum State Tomography},
	journal = {},
	volume = {},
	pages = {},
	year = {2026},
	doi = {10.48550/arXiv.2603.04922},
	archivePrefix = {arXiv},
	eprint = {2603.04922},
	primaryClass = {math.NA}
}

@article{Murk.etal:2606.23777,
    author = {S. Murk and I. Tan and F. M{\"u}ller and D. {\v{S}}afr{\'a}nek},
    title = {Connecting Quantum Tomography and Quantum Retrodiction},
    journal = {},
    volume = {},
    pages = {},
    year = {2026},
    doi = {10.48550/arXiv.2606.23777},
    archivePrefix = {arXiv},
    eprint = {2606.23777},
    primaryClass = {quant-ph}
}

@article{Qin.etal:2607.01608,
    author = {Z. Qin and J. M. Lukens and B. T. Kirby and Z. Zhu},
    title = {Structured Factorization Approaches for Quantum State Tomography},
    journal = {},
    volume = {},
    pages = {},
    year = {2026},
    doi = {10.48550/arXiv.2607.01608},
    archivePrefix = {arXiv},
    eprint = {2607.01608},
    primaryClass = {quant-ph}
}

@article{Li.etal:2609.15662,
    author = {X. Li and Y. Wang and L. Liu and Y. Hong and Q. Gao and S. Cheng},
    title = {Efficient quantum state tomography with two complementary projective measurements},
    journal = {},
    volume = {},
    pages = {},
    year = {2026},
    doi = {10.48550/arXiv.2609.15662},
    archivePrefix = {arXiv},
    eprint = {2609.15662},
    primaryClass = {quant-ph}
}

@article{Kullback.Leibler:AnnMathStat:1951,
	author = {S. Kullback and R. A. Leibler},
	title = {On Information and Sufficiency},
	journal = {Ann. Math. Stat.},
	volume = {22},
	number = {1},
	pages = {79},
	@comment = {pages={79--86}},
	year = {1951},
	doi = {10.1214/aoms/1177729694}
}

@article{Hestenes.Stiefel:JResNatlBurStand:1952,
	author = {M. R. Hestenes and E. Stiefel},
	title = {Methods of Conjugate Gradients for Solving Linear Systems},
	journal = {J. Res. Natl. Bur. Stand.},
	volume = {49},
	number = {6},
	pages = {409--436},
	year = {1952},
	doi = {10.6028/jres.049.044}
}

@article{Penrose:MathProcCambridgePhilosSoc:1955,
	author = {R. Penrose},
	title = {A generalized inverse for matrices},
	journal = {Math. Proc. Cambridge Philos. Soc.},
	volume = {51},
	number = {3},
	pages = {406},
	year = {1955},
	doi = {10.1017/S0305004100030401}
}

@article{Fletcher.Reeves:ComputJ:1964,
	author = {R. Fletcher and C. M. Reeves},
	title = {Function Minimization by Conjugate Gradients},
	journal = {Comput. J.},
	volume = {7},
	number = {2},
	pages = {149},
	year = {1964},
	doi = {10.1093/comjnl/7.2.149}
}

@article{Armijo:PacificJMath:1966,
	author = {L. Armijo},
	title = {Minimization of functions having {L}ipschitz continuous first partial derivatives},
	journal = {Pacific J. Math.},
	volume = {16},
	pages = {1},
	year = {1966},
	doi = {10.2140/pjm.1966.16.1}
}

@article{Polak.Ribiere:RevFrInformRechOper:1969,
	author = {E. Polak and G. Ribi{\`e}re},
	title = {Note sur la convergence de m{\'e}thodes de directions conjugu{\'e}es},
	journal = {Rev. Fr. Inform. Rech. Op{\'e}r. S{\'e}r. Rouge},
	volume = {3},
	number = {R1},
	pages = {35},
	year = {1969},
	doi = {10.1051/m2an/196903R100351}
}

@article{Polyak:USSRComputMathMathPhys:1969,
	author = {B. T. Polyak},
	title = {The conjugate gradient method in extremal problems},
	journal = {USSR Comput. Math. Math. Phys.},
	volume = {9},
	number = {4},
	pages = {94},
	year = {1969},
	doi = {10.1016/0041-5553(69)90035-4}
}

@article{Wolfe:SIAMRev:1969,
	author = {P. Wolfe},
	title = {Convergence Conditions for Ascent Methods},
	journal = {SIAM Rev.},
	volume = {11},
	number = {2},
	pages = {226},
	year = {1969},
	doi = {10.1137/1011036}
}

@article{Broyden:IMAJApplMath:1970a,
	author = {C. G. Broyden},
	title = {The Convergence of a Class of Double-rank Minimization Algorithms: 1. General Considerations},
	journal = {IMA J. Appl. Math.},
	volume = {6},
	number = {1},
	pages = {76},
	year = {1970},
	doi = {10.1093/imamat/6.1.76}
}

@article{Broyden:IMAJApplMath:1970b,
	author = {C. G. Broyden},
	title = {The Convergence of a Class of Double-rank Minimization Algorithms: 2. The New Algorithm},
	journal = {IMA J. Appl. Math.},
	volume = {6},
	number = {3},
	pages = {222},
	year = {1970},
	doi = {10.1093/imamat/6.3.222}
}

@article{Fletcher:ComputJ:1970,
	author = {R. Fletcher},
	title = {A new approach to variable metric algorithms},
	journal = {Comput. J.},
	volume = {13},
	number = {3},
	pages = {317},
	year = {1970},
	doi = {10.1093/comjnl/13.3.317}
}

@article{Goldfarb:MathComput:1970,
	author = {D. Goldfarb},
	title = {A family of variable-metric methods derived by variational means},
	journal = {Math. Comput.},
	volume = {24},
	number = {109},
	pages = {23},
	year = {1970},
	doi = {10.1090/S0025-5718-1970-0258249-6}
}

@article{Shanno:MathComput:1970,
	author = {D. F. Shanno},
	title = {Conditioning of quasi-Newton methods for function minimization},
	journal = {Math. Comput.},
	volume = {24},
	number = {111},
	pages = {647},
	year = {1970},
	doi = {10.1090/S0025-5718-1970-0274029-X}
}

@article{Wolfe:SIAMRev:1971,
	author = {P. Wolfe},
	title = {Convergence Conditions for Ascent Methods. {II}: Some Corrections},
	journal = {SIAM Rev.},
	volume = {13},
	number = {2},
	pages = {185},
	year = {1971},
	doi = {10.1137/1013035}
}

@article{Bertsekas:IEEETransAutomControl:1976,
	author = {D. P. Bertsekas},
	title = {On the {G}oldstein-{L}evitin-{P}olyak gradient projection method},
	journal = {IEEE Trans. Autom. Control},
	volume = {21},
	pages = {174},
	year = {1976},
	doi = {10.1109/TAC.1976.1101194}
}

@article{Prugovecki:IntJTheorPhys:1977,
	author = {E. Prugove{\v{c}}ki},
	title = {Information-theoretical aspects of quantum measurement},
	journal = {Int. J. Theor. Phys.},
	volume = {16},
	pages = {321},
	year = {1977},
	doi = {10.1007/BF01807146}
}

@article{Nocedal:MathComput:1980,
	author = {J. Nocedal},
	title = {Updating Quasi-{Newton} Matrices with Limited Storage},
	journal = {Math. Comput.},
	volume = {35},
	number = {151},
	pages = {773},
	year = {1980},
	doi = {10.1090/S0025-5718-1980-0572855-7}
}

@incollection{Toint:SparseMatricesUses:1981,
	author = {Ph. L. Toint},
	title = {Towards an Efficient Sparsity Exploiting {Newton} Method for Minimization},
	booktitle = {Sparse Matrices and Their Uses},
	editor = {I. S. Duff},
	pages = {57--88},
	publisher = {Academic Press},
	address = {London},
	year = {1981}
}

@article{Steihaug:SIAMJNumerAnal:1983,
	author = {T. Steihaug},
	title = {The Conjugate Gradient Method and Trust Regions in Large Scale Optimization},
	journal = {SIAM J. Numer. Anal.},
	volume = {20},
	number = {3},
	pages = {626},
	year = {1983},
	doi = {10.1137/0720042}
}

@incollection{Powell:NumericalAnalysis:1984,
	author = {M. J. D. Powell},
	title = {Nonconvex minimization calculations and the conjugate gradient method},
	booktitle = {Numerical Analysis},
	editor = {D. F. Griffiths},
	series = {Lecture Notes in Math.},
	volume = {1066},
	pages = {122--141},
	publisher = {Springer},
	address = {Berlin, Heidelberg},
	year = {1984},
	doi = {10.1007/BFb0099521}
}

@article{Powell:SIAMRev:1986,
	author = {M. J. D. Powell},
	title = {Convergence Properties of Algorithms for Nonlinear Optimization},
	journal = {SIAM Rev.},
	volume = {28},
	pages = {487},
	year = {1986},
	doi = {10.1137/1028154}
}

@article{Wootters.Fields:AnnPhys:1989,
	author = {W. K. Wootters and B. D. Fields},
	title = {Optimal state-determination by mutually unbiased measurements},
	journal = {Ann. Phys.},
	volume = {191},
	pages = {363},
	year = {1989},
	doi = {10.1016/0003-4916(89)90322-9}
}

@article{Gilbert.Lemarechal:MathProgram:1989,
	author = {J. C. Gilbert and C. Lemar{\'e}chal},
	title = {Some Numerical Experiments with Variable-Storage Quasi-{Newton} Algorithms},
	journal = {Math. Program.},
	volume = {45},
	pages = {407},
	year = {1989},
	doi = {10.1007/BF01589113}
}

@article{Liu.Nocedal:MathProgram:1989,
	author = {D. C. Liu and J. Nocedal},
	title = {On the Limited Memory {BFGS} Method for Large Scale Optimization},
	journal = {Math. Program.},
	volume = {45},
	pages = {503},
	year = {1989},
	doi = {10.1007/BF01589116}
}

@article{Busch:IntJTheorPhys:1991,
	author = {P. Busch},
	title = {Informationally complete sets of physical quantities},
	journal = {Int. J. Theor. Phys.},
	volume = {30},
	pages = {1217},
	year = {1991},
	doi = {10.1007/BF00671008}
}

@article{Gilbert.Nocedal:SIAMJOptim:1992,
	author = {J. C. Gilbert and J. Nocedal},
	title = {Global Convergence Properties of Conjugate Gradient Methods for Optimization},
	journal = {SIAM J. Optim.},
	volume = {2},
	number = {1},
	pages = {21},
	year = {1992},
	doi = {10.1137/0802003}
}

@article{Byrd.Nocedal.Schnabel:MathProgram:1994,
	author = {R. H. Byrd and J. Nocedal and R. B. Schnabel},
	title = {Representations of Quasi-{Newton} Matrices and Their Use in Limited Memory Methods},
	journal = {Math. Program.},
	volume = {63},
	pages = {129},
	year = {1994},
	doi = {10.1007/BF01582063}
}

@article{More.Thuente:ACMTransMathSoftw:1994,
	author = {J. J. Mor{\'e} and D. J. Thuente},
	title = {Line search algorithms with guaranteed sufficient decrease},
	journal = {ACM Trans. Math. Softw.},
	volume = {20},
	number = {3},
	pages = {286},
	year = {1994},
	doi = {10.1145/192115.192132}
}

@article{Hradil:PhysRevA:1997,
	author = {Z. Hradil},
	title = {Quantum-state estimation},
	journal = {Phys. Rev. A},
	volume = {55},
	pages = {R1561},
	year = {1997},
	doi = {10.1103/PhysRevA.55.R1561},
	archivePrefix = {arXiv},
	eprint = {quant-ph/9609012},
	primaryClass = {quant-ph}
}

@article{Banaszek.etal:PhysRevA:2000,
	author = {K. Banaszek and G. M. D'Ariano and M. G. A. Paris and M. F. Sacchi},
	title = {Maximum-likelihood estimation of the density matrix},
	journal = {Phys. Rev. A},
	volume = {61},
	pages = {010304},
	year = {2000},
	doi = {10.1103/PhysRevA.61.010304},
	archivePrefix = {arXiv},
	eprint = {quant-ph/9909052},
	primaryClass = {quant-ph}
}

@article{James.etal:PhysRevA:2001,
	author = {D. F. V. James and P. G. Kwiat and W. J. Munro and A. G. White},
	title = {Measurement of qubits},
	journal = {Phys. Rev. A},
	volume = {64},
	pages = {052312},
	year = {2001},
	doi = {10.1103/PhysRevA.64.052312},
	archivePrefix = {arXiv},
	eprint = {quant-ph/0103121},
	primaryClass = {quant-ph}
}

@article{Dolan.More:MathProgram:2002,
	author = {E. D. Dolan and J. J. Mor{\'e}},
	title = {Benchmarking optimization software with performance profiles},
	journal = {Math. Program.},
	volume = {91},
	pages = {201},
	year = {2002},
	doi = {10.1007/s101070100263},
	archivePrefix = {arXiv},
	eprint = {cs/0102001},
	primaryClass = {cs.MS}
}

@article{DAriano.Perinotti.Sacchi:JOptB:2004,
	author = {G. M. D'Ariano and P. Perinotti and M. F. Sacchi},
	title = {Informationally complete measurements and group representation},
	journal = {J. Opt. B: Quantum Semiclass. Opt.},
	volume = {6},
	number = {6},
	pages = {S487},
	year = {2004},
	doi = {10.1088/1464-4266/6/6/005},
	archivePrefix = {arXiv},
	eprint = {quant-ph/0310013},
	primaryClass = {quant-ph}
}

@article{Renes.etal:JMathPhys:2004,
	author = {J. M. Renes and R. Blume-Kohout and A. J. Scott and C. M. Caves},
	title = {Symmetric informationally complete quantum measurements},
	journal = {J. Math. Phys.},
	volume = {45},
	number = {6},
	pages = {2171},
	year = {2004},
	doi = {10.1063/1.1737053},
	archivePrefix = {arXiv},
	eprint = {quant-ph/0310075},
	primaryClass = {quant-ph}
}

@article{Absil.Baker.Gallivan:FoundComputMath:2007,
    author = {P.-A. Absil and C. G. Baker and K. A. Gallivan},
    title = {Trust-Region Methods on {Riemannian} Manifolds},
    journal = {Found. Comput. Math.},
    volume = {7},
    number = {3},
    pages = {303},
    year = {2007},
    doi = {10.1007/s10208-005-0179-9}
}

@article{Rehacek.etal:PhysRevA:2007,
	author = {J. {\v{R}}eh{\'a}{\v{c}}ek and Z. Hradil and E. Knill and A. I. Lvovsky},
	title = {Diluted maximum-likelihood algorithm for quantum tomography},
	journal = {Phys. Rev. A},
	volume = {75},
	pages = {042108},
	year = {2007},
	doi = {10.1103/PhysRevA.75.042108},
	archivePrefix = {arXiv},
	eprint = {quant-ph/0611244},
	primaryClass = {quant-ph}
}

@article{Jafarizadeh.Mirzaee.Rezaee:IntJTheorPhys:2007,
	author = {M. A. Jafarizadeh and M. Mirzaee and M. Rezaee},
	title = {Finite Quantum Tomography via Semidefinite Programming},
	journal = {Int. J. Theor. Phys.},
	volume = {46},
	number = {6},
	pages = {1471},
	year = {2007},
	doi = {10.1007/s10773-006-9287-9},
	archivePrefix = {arXiv},
	eprint = {0707.3868},
	primaryClass = {quant-ph}
}

@article{Gross.etal:PhysRevLett:2010,
	author = {D. Gross and Y.-K. Liu and S. T. Flammia and S. Becker and J. Eisert},
	title = {Quantum State Tomography via Compressed Sensing},
	journal = {Phys. Rev. Lett.},
	volume = {105},
	pages = {150401},
	year = {2010},
	doi = {10.1103/PhysRevLett.105.150401},
	archivePrefix = {arXiv},
	eprint = {0909.3304},
	primaryClass = {quant-ph}
}

@article{Cramer.etal:NatCommun:2010,
    author = {M. Cramer and M. B. Plenio and S. T. Flammia and R. Somma and D. Gross and S. D. Bartlett and O. Landon-Cardinal and D. Poulin and Y.-K. Liu},
    title = {Efficient quantum state tomography},
    journal = {Nat. Commun.},
    volume = {1},
    pages = {149},
    year = {2010},
    doi = {10.1038/ncomms1147},
    archivePrefix = {arXiv},
    eprint = {1101.4366},
    primaryClass = {quant-ph}
}

@article{Journee.etal:SIAMJOptim:2010,
	author = {M. Journ{\'e}e and F. Bach and P.-A. Absil and R. Sepulchre},
	title = {Low-Rank Optimization on the Cone of Positive Semidefinite Matrices},
	journal = {SIAM J. Optim.},
	volume = {20},
	number = {5},
	pages = {2327},
	@comment = {pages={2327--2351}},
	year = {2010},
	doi = {10.1137/080731359},
	archivePrefix = {arXiv},
	eprint = {0807.4423},
	primaryClass = {math.OC}
}

@article{Teo.etal:PhysRevLett:2011,
	author = {Y. S. Teo and H. Zhu and B.-G. Englert and J. {\v{R}}eh{\'a}{\v{c}}ek and Z. Hradil},
	title = {Quantum-State Reconstruction by Maximizing Likelihood and Entropy},
	journal = {Phys. Rev. Lett.},
	volume = {107},
	pages = {020404},
	year = {2011},
	doi = {10.1103/PhysRevLett.107.020404},
	archivePrefix = {arXiv},
	eprint = {1102.2662},
	primaryClass = {quant-ph}
}

@article{Christandl.Renner:PhysRevLett:2012,
    author = {M. Christandl and R. Renner},
    title = {Reliable Quantum State Tomography},
    journal = {Phys. Rev. Lett.},
    volume = {109},
    pages = {120403},
    year = {2012},
    doi = {10.1103/PhysRevLett.109.120403},
    archivePrefix = {arXiv},
    eprint = {1108.5329},
    primaryClass = {quant-ph}
}

@article{Smolin.Gambetta.Smith:PhysRevLett:2012,
	author = {J. A. Smolin and J. M. Gambetta and G. Smith},
	title = {Efficient Method for Computing the Maximum-Likelihood Quantum State from Measurements with Additive {Gaussian} Noise},
	journal = {Phys. Rev. Lett.},
	volume = {108},
	pages = {070502},
	year = {2012},
	doi = {10.1103/PhysRevLett.108.070502},
	archivePrefix = {arXiv},
	eprint = {1106.5458},
	primaryClass = {quant-ph}
}

@article{Teo.etal:PhysRevA:2012,
	author = {Y. S. Teo and B. Stoklasa and B.-G. Englert and J. {\v{R}}eh{\'a}{\v{c}}ek and Z. Hradil},
	title = {Incomplete quantum state estimation: A comprehensive study},
	journal = {Phys. Rev. A},
	volume = {85},
	pages = {042317},
	year = {2012},
	doi = {10.1103/PhysRevA.85.042317},
	archivePrefix = {arXiv},
	eprint = {1202.1713},
	primaryClass = {quant-ph}
}

@article{Qi.etal:SciRep:2013,
	author = {B. Qi and Z. Hou and L. Li and D. Dong and G. Xiang and G. Guo},
	title = {Quantum State Tomography via Linear Regression Estimation},
	journal = {Sci. Rep.},
	volume = {3},
	pages = {3496},
	year = {2013},
	doi = {10.1038/srep03496},
	archivePrefix = {arXiv},
	eprint = {1304.6827},
	primaryClass = {quant-ph}
}

@article{Teo.Rehacek.Hradil:QuantumMeasQuantumMetrol:2013,
	author = {Y. S. Teo and J. {\v{R}}eh{\'a}{\v{c}}ek and Z. Hradil},
	title = {Informationally incomplete quantum tomography},
	journal = {Quantum Meas. Quantum Metrol.},
	volume = {1},
	number = {1},
	pages = {57},
	@comment = {pages={57--83}},
	year = {2013},
	doi = {10.2478/qmetro-2013-0006},
	archivePrefix = {arXiv},
	eprint = {1309.2906},
	primaryClass = {quant-ph}
}

@article{Huang.Gallivan.Absil:SIAMJOptim:2015,
	author = {W. Huang and K. A. Gallivan and P.-A. Absil},
	title = {A {Broyden} Class of Quasi-{Newton} Methods for {Riemannian} Optimization},
	journal = {SIAM J. Optim.},
	volume = {25},
	number = {3},
	pages = {1660},
	@comment = {pages={1660--1685}},
	year = {2015},
	doi = {10.1137/140955483}
}

@article{Goncalves.GomesRuggiero.Lavor:OptimMethodsSoftw:2016,
	author = {D. S. Gon{\c{c}}alves and M. A. Gomes-Ruggiero and C. Lavor},
	title = {A projected gradient method for optimization over density matrices},
	journal = {Optim. Methods Softw.},
	volume = {31},
	pages = {328},
	@comment = {pages={328--341}},
	year = {2016},
	doi = {10.1080/10556788.2015.1082105}
}

@article{Yuan.etal:ProcediaComputSci:2016,
	author = {X. Yuan and W. Huang and P.-A. Absil and K. A. Gallivan},
	title = {A {Riemannian} Limited-Memory {BFGS} Algorithm for Computing the Matrix Geometric Mean},
	journal = {Procedia Comput. Sci.},
	volume = {80},
	pages = {2147},
	@comment = {pages={2147--2157}},
	year = {2016},
	doi = {10.1016/j.procs.2016.05.534}
}

@inproceedings{Adhikari.etal:WaveletsSparsityXVII:2017,
	author = {L. Adhikari and O. DeGuchy and J. B. Erway and S. Lockhart and R. F. Marcia},
	title = {Limited-Memory Trust-Region Methods for Sparse Relaxation},
	booktitle = {Wavelets and Sparsity {XVII}},
	editor = {Y. M. Lu and M. Papadakis and D. {Van De Ville}},
	series = {Proc. SPIE},
	volume = {10394},
	pages = {103940J},
	publisher = {SPIE},
	address = {Bellingham, WA},
	year = {2017},
	doi = {10.1117/12.2271369}
}

@article{Bolduc.Knee.Gauger.Leach:npjQI:2017,
	author = {E. Bolduc and G. C. Knee and E. M. Gauger and J. Leach},
	title = {Projected gradient descent algorithms for quantum state tomography},
	journal = {npj Quantum Inf.},
	volume = {3},
	pages = {44},
	year = {2017},
	doi = {10.1038/s41534-017-0043-1},
	archivePrefix = {arXiv},
	eprint = {1612.09531},
	primaryClass = {quant-ph}
}

@article{Shang.Zhang.Ng:PhysRevA:2017,
	author = {J. Shang and Z. Zhang and H. K. Ng},
	title = {Superfast Maximum Likelihood Reconstruction for Quantum Tomography},
	journal = {Phys. Rev. A},
	volume = {95},
	pages = {062336},
	year = {2017},
	doi = {10.1103/PhysRevA.95.062336},
	archivePrefix = {arXiv},
	eprint = {1609.07881},
	primaryClass = {quant-ph}
}

@article{Huang.Absil.Gallivan:SIAMJOptim:2018,
	author = {W. Huang and P.-A. Absil and K. A. Gallivan},
	title = {A {Riemannian} {BFGS} Method Without Differentiated Retraction for Nonconvex Optimization Problems},
	journal = {SIAM J. Optim.},
	volume = {28},
	number = {1},
	pages = {470},
	@comment = {pages={470--495}},
	year = {2018},
	doi = {10.1137/17M1127582}
}

@article{Scholten.BlumeKohout:NewJPhys:2018,
    author = {T. L. Scholten and R. Blume-Kohout},
    title = {Behavior of the maximum likelihood in quantum state tomography},
    journal = {New J. Phys.},
    volume = {20},
    pages = {023050},
    year = {2018},
    doi = {10.1088/1367-2630/aaa7e2},
    archivePrefix = {arXiv},
    eprint = {1609.04385},
    primaryClass = {quant-ph}
}

@article{Torlai.etal:NatPhys:2018,
    author = {G. Torlai and G. Mazzola and J. Carrasquilla and M. Troyer and R. Melko and G. Carleo},
    title = {Neural-network quantum state tomography},
    journal = {Nat. Phys.},
    volume = {14},
    pages = {447},
    @comment = {pages={447--450}},
    year = {2018},
    doi = {10.1038/s41567-018-0048-5},
    archivePrefix = {arXiv},
    eprint = {1703.05334},
    primaryClass = {cond-mat.dis-nn}
}

@article{Youssry.Ferrie.Tomamichel:NewJPhys:2019,
	author = {A. Youssry and C. Ferrie and M. Tomamichel},
	title = {Efficient Online Quantum State Estimation Using a Matrix-Exponentiated Gradient Method},
	journal = {New J. Phys.},
	volume = {21},
	pages = {033006},
	year = {2019},
	doi = {10.1088/1367-2630/ab0438},
	archivePrefix = {arXiv},
	eprint = {1807.01852},
	primaryClass = {quant-ph}
}

@article{Li.Cevher:JOptimTheoryAppl:2019,
	author = {Y.-H. Li and V. Cevher},
	title = {Convergence of the Exponentiated Gradient Method with {Armijo} Line Search},
	journal = {J. Optim. Theory Appl.},
	volume = {181},
	number = {2},
	pages = {588},
	@comment = {pages={588--607}},
	year = {2019},
	doi = {10.1007/s10957-018-1428-9}
}

@article{Guta.etal:JPhysA:2020,
	author = {M. Gu{\c{t}}{\u{a}} and J. Kahn and R. Kueng and J. A. Tropp},
	title = {Fast State Tomography with Optimal Error Bounds},
	journal = {J. Phys. A: Math. Theor.},
	volume = {53},
	pages = {204001},
	year = {2020},
	doi = {10.1088/1751-8121/ab8111},
	archivePrefix = {arXiv},
	eprint = {1809.11162},
	primaryClass = {quant-ph}
}

@article{Massart.Absil:SIAMJMatrixAnalAppl:2020,
	author = {E. Massart and P.-A. Absil},
	title = {Quotient Geometry with Simple Geodesics for the Manifold of Fixed-Rank Positive-Semidefinite Matrices},
	journal = {SIAM J. Matrix Anal. Appl.},
	volume = {41},
	number = {1},
	pages = {171},
	@comment = {pages={171--198}},
	year = {2020},
	doi = {10.1137/18M1231389}
}

@article{Mu.etal:Automatica:2020,
	author = {B. Mu and H. Qi and I. R. Petersen and G. Shi},
	title = {Quantum Tomography by Regularized Linear Regressions},
	journal = {Automatica},
	volume = {114},
	pages = {108837},
	year = {2020},
	doi = {10.1016/j.automatica.2020.108837},
	archivePrefix = {arXiv},
	eprint = {1904.11839},
	primaryClass = {quant-ph}
}

@article{Huang.Kueng.Preskill:NatPhys:2020,
    author = {H.-Y. Huang and R. Kueng and J. Preskill},
    title = {Predicting many properties of a quantum system from very few measurements},
    journal = {Nat. Phys.},
    volume = {16},
    pages = {1050},
    @comment = {pages={1050--1057}},
    year = {2020},
    doi = {10.1038/s41567-020-0932-7},
    archivePrefix = {arXiv},
    eprint = {2002.08953},
    primaryClass = {quant-ph}
}

@article{Luchnikov.etal:SciPostPhys:2021,
    author = {I. A. Luchnikov and A. Ryzhov and S. N. Filippov and H. Ouerdane},
    title = {{QGOpt}: {Riemannian} optimization for quantum technologies},
    journal = {SciPost Phys.},
    volume = {10},
    pages = {079},
    year = {2021},
    doi = {10.21468/SciPostPhys.10.3.079},
    archivePrefix = {arXiv},
    eprint = {2011.01894},
    primaryClass = {quant-ph}
}

@inproceedings{Alimisis.etal:NeurIPS:2021,
	author = {F. Alimisis and P. Davies and B. Vandereycken and D. Alistarh},
	title = {Distributed Principal Component Analysis with Limited Communication},
	booktitle = {Advances in Neural Information Processing Systems},
	volume = {34},
	pages = {2823},
	@comment = {pages={2823--2834}},
	publisher = {Curran Associates, Inc.},
	address = {Red Hook, NY},
	year = {2021},
	url = {https://proceedings.neurips.cc/paper_files/paper/2021/file/1680e9fa7b4dd5d62ece800239bb53bd-Paper.pdf},
	archivePrefix = {arXiv},
	eprint = {2110.14391},
	primaryClass = {math.OC}
}

@article{Strandberg:PhysRevAppl:2022,
	author = {I. Strandberg},
	title = {Simple, Reliable and Noise-Resilient Continuous-Variable Quantum State Tomography with Convex Optimization},
	journal = {Phys. Rev. Appl.},
	volume = {18},
	pages = {044041},
	year = {2022},
	doi = {10.1103/PhysRevApplied.18.044041},
	archivePrefix = {arXiv},
	eprint = {2202.11584},
	primaryClass = {quant-ph}
}

@article{Stricker.etal:PRXQuantum:2022,
    author = {R. Stricker and M. Meth and L. Postler and C. Edmunds and C. Ferrie and R. Blatt and P. Schindler and T. Monz and R. Kueng and M. Ringbauer},
    title = {Experimental Single-Setting Quantum State Tomography},
    journal = {PRX Quantum},
    volume = {3},
    pages = {040310},
    year = {2022},
    doi = {10.1103/PRXQuantum.3.040310},
    archivePrefix = {arXiv},
    eprint = {2206.00019},
    primaryClass = {quant-ph}
}

@article{Cattaneo.etal:PhysRevRes:2023,
	author = {M. Cattaneo and M. A. C. Rossi and K. Korhonen and E.-M. Borrelli and G. Garc{\'\i}a-P{\'e}rez and Z. Zimbor{\'a}s and D. Cavalcanti},
	title = {Self-Consistent Quantum Measurement Tomography Based on Semidefinite Programming},
	journal = {Phys. Rev. Res.},
	volume = {5},
	pages = {033154},
	year = {2023},
	doi = {10.1103/PhysRevResearch.5.033154},
	archivePrefix = {arXiv},
	eprint = {2212.10262},
	primaryClass = {quant-ph}
}

@article{Hsu.etal:PhysRevLett:2024,
    author = {M.-C. Hsu and E.-J. Kuo and W.-H. Yu and J.-F. Cai and M.-H. Hsieh},
    title = {Quantum State Tomography via Nonconvex {Riemannian} Gradient Descent},
    journal = {Phys. Rev. Lett.},
    volume = {132},
    pages = {240804},
    year = {2024},
    doi = {10.1103/PhysRevLett.132.240804},
    archivePrefix = {arXiv},
    eprint = {2210.04717},
    primaryClass = {quant-ph}
}

@inproceedings{Tsai.Cheng.Li:AISTATS:2024,
    author = {C.-E. Tsai and H.-C. Cheng and Y.-H. Li},
    title = {Fast Minimization of Expected Logarithmic Loss via Stochastic Dual Averaging},
    booktitle = {Proceedings of the 27th International Conference on Artificial Intelligence and Statistics},
    editor = {S. Dasgupta and S. Mandt and Y. Li},
    series = {Proceedings of Machine Learning Research},
    volume = {238},
    pages = {2908},
    publisher = {PMLR},
    year = {2024},
    url = {https://proceedings.mlr.press/v238/tsai24a.html},
    archivePrefix = {arXiv},
    eprint = {2311.02557},
    primaryClass = {math.OC}
}

@article{Gaikwad.etal:QuantumSciTechnol:2025,
    author = {A. Gaikwad and M. S. Torres and S. Ahmed and A. F. Kockum},
    title = {Gradient-descent methods for fast quantum state tomography},
    journal = {Quantum Sci. Technol.},
    volume = {10},
    pages = {045055},
    year = {2025},
    doi = {10.1088/2058-9565/ae0baa},
    archivePrefix = {arXiv},
    eprint = {2503.04526},
    primaryClass = {quant-ph}
}

@article{Aditi.Becker:PhysRevA:2025,
	author = {K. Aditi and S. Becker},
	title = {Rigorous maximum-likelihood estimation for quantum states},
	journal = {Phys. Rev. A},
	volume = {112},
	pages = {052436},
	year = {2025},
	doi = {10.1103/j5gh-hmtw},
	archivePrefix = {arXiv},
	eprint = {2506.16646},
	primaryClass = {quant-ph}
}

@article{Sunada.etal:PRXQuantum:2026,
    author = {Y. Sunada and S. Kono and J. Ilves and T. Sugiyama and Y. Suzuki and T. Okubo and S. Tamate and Y. Tabuchi and Y. Nakamura},
    title = {Efficient Tomography of Microwave Photonic Cluster States},
    journal = {PRX Quantum},
    volume = {7},
    pages = {010323},
    year = {2026},
    doi = {10.1103/3vnw-yjd5},
    archivePrefix = {arXiv},
    eprint = {2410.03345},
    primaryClass = {quant-ph}
}

@book{Bishop.Fienberg.Holland:Book:1975,
	author = {Y. M. M. Bishop and S. E. Fienberg and P. W. Holland},
	title = {Discrete Multivariate Analysis: Theory and Practice},
	publisher = {MIT Press},
	address = {Cambridge, MA},
	year = {1975}
}

@book{Fiacco:Book:1983,
	author = {A. V. Fiacco},
	title = {Introduction to Sensitivity and Stability Analysis in Nonlinear Programming},
	series = {Mathematics in Science and Engineering},
	volume = {165},
	publisher = {Academic Press},
	address = {New York},
	year = {1983}
}

@book{vanderVaart:Book:1998,
	author = {A. W. {van der Vaart}},
	title = {Asymptotic Statistics},
	series = {Cambridge Series in Statistical and Probabilistic Mathematics},
	volume = {3},
	publisher = {Cambridge University Press},
	address = {Cambridge},
	year = {1998},
	doi = {10.1017/CBO9780511802256}
}

@book{Bonnans.Shapiro:Book:2000,
	author = {J. F. Bonnans and A. Shapiro},
	title = {Perturbation Analysis of Optimization Problems},
	series = {Springer Series in Operations Research},
	publisher = {Springer},
	address = {New York},
	year = {2000},
	doi = {10.1007/978-1-4612-1394-9}
}

@book{BenIsrael.Greville:Book:2003,
	author = {A. Ben-Israel and T. N. E. Greville},
	title = {Generalized Inverses: Theory and Applications},
	series = {CMS Books in Mathematics},
	edition = {2},
	publisher = {Springer},
	address = {New York},
	year = {2003},
	doi = {10.1007/b97366}
}

@book{Paris.Rehacek:Book:2004,
	editor = {M. Paris and J. {\v{R}}eh{\'a}{\v{c}}ek},
	title = {Quantum State Estimation},
	series = {Lecture Notes in Physics},
	volume = {649},
	publisher = {Springer},
	address = {Berlin},
	year = {2004},
	doi = {10.1007/b98673}
}

@book{Cover.Thomas:Book:2006,
    author = {T. M. Cover and J. A. Thomas},
    title = {Elements of Information Theory},
    edition = {2},
    publisher = {Wiley},
    address = {Hoboken, NJ},
    year = {2006},
    doi = {10.1002/047174882X}
}

@book{Nocedal.Wright:Book:2006,
	author = {J. Nocedal and S. J. Wright},
	title = {Numerical Optimization},
	series = {Springer Series in Operations Research and Financial Engineering},
	edition = {2},
	publisher = {Springer},
	address = {New York},
	year = {2006},
	doi = {10.1007/978-0-387-40065-5}
}

@book{Higham:Book:2008,
	author = {N. J. Higham},
	title = {Functions of Matrices: Theory and Computation},
	publisher = {Society for Industrial and Applied Mathematics},
	address = {Philadelphia, PA},
	year = {2008},
	doi = {10.1137/1.9780898717778}
}

@book{Nielsen.Chuang:Book:2010,
	author = {M. A. Nielsen and I. L. Chuang},
	title = {Quantum Computation and Quantum Information},
	edition = {10th Anniversary},
	publisher = {Cambridge University Press},
	address = {Cambridge},
	year = {2010},
	doi = {10.1017/CBO9780511976667}
}

@book{Agresti:Book:2013,
	author = {A. Agresti},
	title = {Categorical Data Analysis},
	edition = {3},
	publisher = {Wiley},
	address = {Hoboken, NJ},
	year = {2013}
}

@book{Lee:Book:2013,
	author = {J. M. Lee},
	title = {Introduction to Smooth Manifolds},
	edition = {2nd},
	series = {Graduate Texts in Mathematics},
	volume = {218},
	publisher = {Springer},
	address = {New York},
	year = {2013},
	doi = {10.1007/978-1-4419-9982-5}
}

@book{Skrzypczyk.Cavalcanti:Book:2023,
	author = {P. Skrzypczyk and D. Cavalcanti},
	title = {Semidefinite Programming in Quantum Information Science},
	series = {IOP Series in Quantum Technology},
	publisher = {IOP Publishing},
	address = {Bristol},
	year = {2023},
	doi = {10.1088/978-0-7503-3343-6}
}

@article{Kyrillidis.etal:npjQI:2018,
  author  = {Kyrillidis, Anastasios and Kalev, Amir and Park, Dohyung
             and Bhojanapalli, Srinadh and Caramanis, Constantine
             and Sanghavi, Sujay},
  title   = {Provable compressed sensing quantum state tomography via non-convex methods},
  journal = {npj Quantum Information},
  volume  = {4},
  pages   = {36},
  year    = {2018},
  doi     = {10.1038/s41534-018-0080-4}
}

@article{Faist.Renner:PhysRevLett:2016,
  author  = {Faist, Philippe and Renner, Renato},
  title   = {Practical and Reliable Error Bars in Quantum Tomography},
  journal = {Phys. Rev. Lett.},
  volume  = {117},
  pages   = {010404},
  year    = {2016},
  doi     = {10.1103/PhysRevLett.117.010404}
}

@article{Wang.Scholz.Renner:PhysRevLett:2019,
  author  = {Wang, Jinzhao and Scholz, Volkher B. and Renner, Renato},
  title   = {Confidence Polytopes in Quantum State Tomography},
  journal = {Phys. Rev. Lett.},
  volume  = {122},
  pages   = {190401},
  year    = {2019},
  doi     = {10.1103/PhysRevLett.122.190401}
}

@article{deGois.Kleinmann:PhysRevA:2024,
  author  = {de Gois, Carlos and Kleinmann, Matthias},
  title   = {User-friendly confidence regions for quantum state tomography},
  journal = {Phys. Rev. A},
  volume  = {109},
  pages   = {062417},
  year    = {2024},
  doi     = {10.1103/PhysRevA.109.062417}
}

@article{BlumeKohout:PhysRevLett:2010,
  author  = {Blume-Kohout, Robin},
  title   = {Hedged Maximum Likelihood Quantum State Estimation},
  journal = {Phys. Rev. Lett.},
  volume  = {105},
  pages   = {200504},
  year    = {2010},
  doi     = {10.1103/PhysRevLett.105.200504}
}

@article{Banaszek.etal:PhysRevA:1999,
	author = {K. Banaszek and G. M. D'Ariano and M. G. A. Paris and M. F. Sacchi},
	title = {Maximum-likelihood estimation of the density matrix},
	journal = {Phys. Rev. A},
	volume = {61},
	pages = {010304},
	year = {1999},
	doi = {10.1103/PhysRevA.61.010304},
	archivePrefix = {arXiv},
	eprint = {quant-ph/9909052},
	primaryClass = {quant-ph}
}

@article{Usami.etal:PhysRevA:2003,
	author = {K. Usami and Y. Nambu and Y. Tsuda and K. Matsumoto and K. Nakamura},
	title = {Accuracy of quantum-state estimation utilizing {Akaike's} information criterion},
	journal = {Phys. Rev. A},
	volume = {68},
	pages = {022314},
	year = {2003},
	doi = {10.1103/PhysRevA.68.022314},
	archivePrefix = {arXiv},
	eprint = {quant-ph/0306083},
	primaryClass = {quant-ph}
}

@article{Hradil.Mogilevtsev.Rehacek:PhysRevLett:2006,
	author = {Z. Hradil and D. Mogilevtsev and J. {\v{R}}eh{\'a}{\v{c}}ek},
	title = {Biased Tomography Schemes: An Objective Approach},
	journal = {Phys. Rev. Lett.},
	volume = {96},
	pages = {230401},
	year = {2006},
	doi = {10.1103/PhysRevLett.96.230401},
	archivePrefix = {arXiv},
	eprint = {quant-ph/0606042},
	primaryClass = {quant-ph}
}

@article{deBurgh.etal:PhysRevA:2008,
	author = {M. D. de Burgh and N. K. Langford and A. C. Doherty and A. Gilchrist},
	title = {Choice of measurement sets in qubit tomography},
	journal = {Phys. Rev. A},
	volume = {78},
	pages = {052122},
	year = {2008},
	doi = {10.1103/PhysRevA.78.052122},
	archivePrefix = {arXiv},
	eprint = {0706.3756},
	primaryClass = {quant-ph}
}

@article{Rehacek.Mogilevtsev.Hradil:NewJPhys:2008,
	author = {J. {\v{R}}eh{\'a}{\v{c}}ek and D. Mogilevtsev and Z. Hradil},
	title = {Tomography for quantum diagnostics},
	journal = {New J. Phys.},
	volume = {10},
	pages = {043022},
	year = {2008},
	doi = {10.1088/1367-2630/10/4/043022}
}

@article{Sugiyama.Turner.Murao:PhysRevA:2011,
	author = {T. Sugiyama and P. S. Turner and M. Murao},
	title = {Error probability analysis in quantum tomography: A tool for evaluating experiments},
	journal = {Phys. Rev. A},
	volume = {83},
	pages = {012105},
	year = {2011},
	doi = {10.1103/PhysRevA.83.012105},
	archivePrefix = {arXiv},
	eprint = {1009.2164},
	primaryClass = {quant-ph}
}

@article{Rehacek.Teo.Hradil:PhysRevA:2015,
	author = {J. {\v{R}}eh{\'a}{\v{c}}ek and Y. S. Teo and Z. Hradil},
	title = {Determining which quantum measurement performs better for state estimation},
	journal = {Phys. Rev. A},
	volume = {92},
	pages = {012108},
	year = {2015},
	doi = {10.1103/PhysRevA.92.012108},
	archivePrefix = {arXiv},
	eprint = {1410.4004},
	primaryClass = {quant-ph}
}

@book{Teo:Book:2015,
	author = {Y. S. Teo},
	title = {Introduction to Quantum-State Estimation},
	publisher = {World Scientific},
	address = {Singapore},
	year = {2015},
	isbn = {978-981-4678-83-4}
}

@article{BlumeKohout:arXiv:2012,
	author = {R. Blume-Kohout},
	title = {Robust error bars for quantum tomography},
    journal = {},
	volume = {},
	pages = {},
	year = {2012},
	archivePrefix = {arXiv},
	eprint = {1202.5270},
	primaryClass = {quant-ph}
}

@article{Keith.etal:PhysRevA:2018,
	author = {A. C. Keith and C. H. Baldwin and S. Glancy and E. Knill},
	title = {Joint quantum-state and measurement tomography with incomplete measurements},
	journal = {Phys. Rev. A},
	volume = {98},
	number = {4},
	pages = {042318},
	year = {2018},
	doi = {10.1103/PhysRevA.98.042318},
	archivePrefix = {arXiv},
	eprint = {1803.08245},
	primaryClass = {quant-ph}
}

@article{Lanyon.etal:NatPhys:2017,
  author = {Lanyon, B.~P. and Maier, C. and Holz{\"a}pfel, M. and
            Baumgratz, T. and Hempel, C. and Jurcevic, P. and
            Dhand, I. and Buyskikh, A.~S. and Daley, A.~J. and
            Cramer, M. and Plenio, M.~B. and Blatt, R. and Roos, C.~F.},
  title = {Efficient tomography of a quantum many-body system},
  journal = {Nature Physics},
  year = {2017},
  volume = {13},
  number = {12},
  pages = {1158--1162},
  doi = {10.1038/nphys4244},
  archivePrefix = {arXiv},
  eprint = {1612.08000},
  primaryClass = {quant-ph},
  adsurl = {https://scixplorer.org/abs/2017NatPh..13.1158L}
}

@article{Zhang.etal:SciAdv:2022,
  author = {Zhang, Hui and Wan, Lingxiao and Haug, Tobias and
            Mok, Wai-Keong and Paesani, Stefano and Shi, Yuzhi and
            Cai, Hong and Chin, Lip Ket and Karim, Muhammad Faeyz and
            Xiao, Limin and Luo, Xianshu and Gao, Feng and Dong, Bin and
            Assad, Syed and Kim, M.~S. and Laing, Anthony and
            Kwek, Leong Chuan and Liu, Ai Qun},
  title = {Resource-efficient high-dimensional subspace teleportation
           with a quantum autoencoder},
  journal = {Science Advances},
  year = {2022},
  volume = {8},
  number = {40},
  pages = {eabn9783},
  doi = {10.1126/sciadv.abn9783},
  adsurl = {https://scixplorer.org/abs/2022SciA....8N9783Z}
}

@article{Durt.etal:PhysRevA:2008,
  author = {Durt, Thomas and Kurtsiefer, Christian and
            Lamas-Linares, Antia and Ling, Alexander},
  title = {Wigner tomography of two-qubit states and quantum cryptography},
  journal = {Physical Review A},
  year = {2008},
  volume = {78},
  number = {4},
  pages = {042338},
  doi = {10.1103/PhysRevA.78.042338},
  archivePrefix = {arXiv},
  eprint = {0806.0272},
  primaryClass = {quant-ph},
  adsurl = {https://scixplorer.org/abs/2008PhRvA..78d2338D}
}

@misc{OpenAI2026MatrixMultiplicationLowerBound,
  author       = {{OpenAI}},
  title        = {The matrix multiplication exponent is nine fourths},
  year         = {2026},
  month        = nov,
  howpublished = {OpenAI Math Release preprint},
  url          = {https://github.com/openai/math/blob/main/preprints/The-matrix-multiplication-exponent-is-nine-fourths-November-24-2026/paper.pdf}
}

@misc{OpenAI2026MatrixMultiplicationUpperBound,
  author       = {{OpenAI}},
  title        = {An Upper Bound of {$9/4$} for the Matrix Multiplication Exponent},
  year         = {2026},
  month        = oct,
  howpublished = {OpenAI Math Release preprint},
  url          = {https://github.com/openai/math/blob/main/preprints/Matrix-Multiplication-Nine-Fourths-October-2-2026/paper.pdf}
}

@misc{AmanovVanDenBergZuiddam2026,
  author        = {Amanov, Alimzhan and van den Berg, Maxim and Zuiddam, Jeroen},
  title         = {Multiplying matrices via polynomials: exposition and barriers},
  year          = {2026},
  month         = oct,
  eprint        = {2610.30054},
  archivePrefix = {arXiv},
  primaryClass  = {cs.CC},
  doi           = {10.48550/arXiv.2610.30054},
  url           = {https://arxiv.org/abs/2610.30054}
}

@techreport{Shpilka2026MatrixMultiplication,
  author      = {Shpilka, Amir},
  title       = {Exposition of {OpenAI}'s Matrix Multiplication in Exponent
                 {$9/4$} (and an explicit algorithm)},
  institution = {Electronic Colloquium on Computational Complexity},
  number      = {TR26-281},
  year        = {2026},
  month       = oct,
  url         = {https://eccc.weizmann.ac.il/report/2026/281/}
}

@article{Lowe.Nayak:ACMTOCT:2025,
  author        = {Lowe, Angus and Nayak, Ashwin},
  title         = {Lower Bounds for Learning Quantum States with
                   Single-Copy Measurements},
  journal       = {ACM Transactions on Computation Theory},
  year          = {2025},
  volume        = {17},
  number        = {1},
  articleno     = {7},
  pages         = {1--42},
  doi           = {10.1145/3717450},
  eprint        = {2207.14438},
  archivePrefix = {arXiv},
  primaryClass  = {quant-ph}
}

	\appendix
	\renewcommand{\thesubsection}{\thesection.\arabic{subsection}}
	
	\section{Supplementary Material} \label{app:supplementary.material}

	\vspace*{-3mm}

	\begin{table*}[!t]
        \centering
        \begin{tabular}{llcccccc}
            \toprule
            Symbol & Description
            & $\mathrm{TR}_\mathrm{E}^\parallel$
            & $\mathrm{TR}_\mathrm{M}^\parallel$
            & $\mathrm{LS}_\mathrm{L}^{\approx\parallel}$
            & $\mathrm{TR}_\mathrm{L}^{\approx\parallel}$
            & $\mathrm{TR}_{\mathrm{E}}^\mathrm{P}$
            & $\mathrm{LS}_\mathrm{L}$\\
            \midrule
            \multicolumn{8}{l}{\emph{Trust-region size control}}\\
            $\Delta_0$ & initial trust-region radius
            & $0.25|(0.05)$ & $0.1|(0.025)$ & --- & $0.5$ $(0.05)$ & $d/4$ & --- \\[2pt]
            $\Delta_\mathrm{min}$ & minimum trust-region radius
            & $5\cdot10^{-10}$ & $5\cdot10^{-10}$
            & --- & $5\cdot10^{-10}$ & $5\cdot10^{-10}$ & --- \\[2pt]
            $\Delta_\mathrm{max}$ & maximum trust-region radius
            & $3.1$ & $0.5$ & --- & $1.5$ & $d$ & --- \\[2pt]
            $\gamma_1$ & shrinking factor, $\rho_k < \kappa_1$
            & $0.25$ & $0.25$ & --- & $0.25$ & $0.25$ & --- \\[2pt]
            $\gamma_2$ & growth factor, $\rho_k \geq \kappa_2$
            & $2$ & $2$ & --- & $2$ & $2$ & --- \\[2pt]
            $\kappa_1$ & threshold for shrinking the radius
            & $0.25$ & $0.25$ & --- & $0.25$ & $0.25$ & --- \\[2pt]
            $\kappa_2$ & threshold for increasing the radius
            & $0.75$ & $0.75$ & --- & $0.75$ & $0.75$ & --- \\
            \midrule
            \multicolumn{8}{l}{\emph{Step acceptance}}\\
            $\kappa_3$ & acceptance threshold for the step
            & $0.1$$^\ast$ & $0.1$$^\ast$ & --- & $0.1$ & $0.1$ & --- \\[2pt]
            $\kappa_4$ & threshold for the history update
            & --- & --- & --- & $0.1$ & --- & --- \\
            \midrule
            \multicolumn{8}{l}{\emph{Quasi-Newton model}}\\
            & Hessian
            & exact & exact & L-BFGS & L-BFGS & exact & L-BFGS \\[2pt]
            $m$ & maximum L-BFGS history length
            & --- & --- & $10$ & $10$ ($15$) & --- & $2$ \\[2pt]
            $n_\mathrm{reset}$ & non-optimal steps triggering a reset
            & --- & --- & --- & $5$ ($7$) & --- & --- \\
            --- & line search
            & --- & --- & MT, $\alpha_0=1$ & --- & --- & MT, $\alpha_0=1$ \\
            \midrule
            \multicolumn{8}{l}{\emph{Inner CG and safeguards}}\\
            $\kappa$ & tCG tolerance factor
            & $0.1$ & $0.1$ & --- & --- & $0.1$ & --- \\[2pt]
            $\theta$ & tCG tolerance exponent
            & $0.5|0.25$ & $0.5$ & --- & --- & $1$ & --- \\[2pt]
            $J$ & maximum tCG iterations
            & $25|200$ & $15|200$ & --- & --- & $\min(100,d^2)$ & --- \\[2pt]
            $\zeta$, $c_\mathrm{min}$ & warm-start cap, angle threshold
            & $0.9$, $0.1$ & $0.9$, $0.1$ & --- & --- & --- & --- \\[2pt]
            --- & max.\ consecutive rejections
            & $5$ & $5$ & --- & --- & $3$ & --- \\
            \bottomrule
        \end{tabular}
        \caption{Parameters of the trust-region and line-search methods. Subscript E denotes the exact Hessian, L an L-BFGS approximation, and M the mixed model; superscript P denotes the projective retraction, $\parallel$ the exact retraction and parallel transport, and $\approx\parallel$ their approximations. The reset length is $n_\mathrm{reset} = \max(3,\lfloor m/2 \rfloor)$. Entries $a|b$ refer to P2$|$(PL and \SIC{}). Values in parentheses apply to the second stage of the corresponding hybrid method. MT denotes the Mor\'e--Thuente line search \cite{More.Thuente:ACMTransMathSoftw:1994}. All methods use $k_\mathrm{max}=10^4$ in the benchmark. $^\ast$: The step is also accepted if the decrease ratio satisfies $\rho_k \leq 0$ and the gradient norm decreases, i.e., $\norm{\nabla_\mathrm{R}\L(\Exp_{C_k}(S_k))} < \norm{\nabla_\mathrm{R}\L(C_k)}$. This guards against rejecting steps when $\rho_k$ is dominated by floating-point noise near convergence.}
        \label{tab:tr-parameters}
    \end{table*}

	\appendixtoc
	\appendixtocentriestrue

	\subsection{Algorithm Parameters used in the Benchmark} \label{app:alg.parameter}
    The algorithm parameters used in the benchmark [see Sec.~\ref{sec:Bench.QST.Alg}] are summarized in Tab.~\ref{tab:tr-parameters}.

	\subsection{Random Quantum States} \label{app:qstate.sampling}
	The quantum states used in the simulations are generated for $n = 1, \dots, 13$ qubits, i.e.\ Hilbert-space dimensions $d = 2^{n}$. Mixed states are created by sampling the eigenvalues $p$ from a symmetric Dirichlet distribution
	\[
		p \sim \mathrm{Dirichlet}(\alpha, \dots, \alpha),
	\]
	and rotating the diagonal matrix of eigenvalues with a Haar random unitary $U$, $\rho = U \,\mathrm{diag}(p)\, U^\dagger$. For each state, the concentration parameter $\alpha$ is drawn uniformly at random from a discrete set of values constructed from a grid of target purities.

	We construct this set of $\alpha$ values from the definition of purity,
	\[
		P(p) = \sum_{i = 1}^{d} p_i^2.
	\]
	The purity expectation value under the symmetric Dirichlet distribution with parameter $\alpha$ is
	\[
		\mathbb{E}[P(p)] = \frac{\alpha + 1}{d \alpha + 1}.
	\]
	Inverting this equation,
	\[
		\alpha = \frac{1 - P}{d P - 1},
	\]
	we obtain an expression for $\alpha$ in terms of the expected purity $P$. This formula maps each target purity value to the parameter of the corresponding symmetric Dirichlet distribution. When $P$ is close to its minimum $1/d$, $\alpha$ is large and the samples are concentrated around the uniform vector $(1/d,\ldots,1/d)$. When $P$ approaches $1$, $\alpha$ becomes small and the sampled probability vectors become increasingly sparse, with most of their mass concentrated in a small number of components.

	In the simulations, we construct a grid of $200$ target purity values $P$, evenly spaced between $1/d+\varepsilon$ and $1-\varepsilon$ with $\varepsilon = 10^{-5}$. The offset $\varepsilon$ prevents evaluation in the limiting cases $P=1/d$ and $P=1$, where the corresponding Dirichlet parameter would diverge or approach zero. In addition, the resulting $\alpha$ values are capped at $\alpha \le 5$. Since very small values of $\alpha$ cause the gamma variates underlying the Dirichlet sampler to underflow, the eigenvalues are sampled in the log domain, using the identity $X = Y\, U^{1/\alpha} \sim \mathrm{Gamma}(\alpha, 1)$ for independent $Y \sim \mathrm{Gamma}(\alpha+1, 1)$ and $U \sim \mathrm{Uniform}(0,1)$ when $\alpha < 1$.

\begin{figure}
        \centering
        \includegraphics[width=\linewidth]{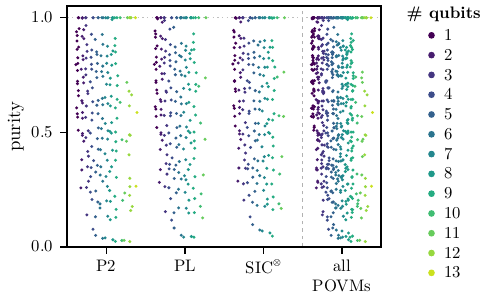}
        \caption{Purity distribution for each POVM family in the benchmark on the set of presampled states.}
        \label{fig:Purity.Dist.POVM.Bench}
    \end{figure}

	Because a uniform mixture over $\alpha$ does not by itself produce a controlled distribution of purities, the final set of states is obtained by post-selection. The physical purity range $[1/d, 1]$ is divided into ten bins of equal width $(1 - 1/d)/10$, and a target number of states is assigned to each bin. For qubit numbers up to nine qubits we use $(3, 4, 5, 6, 6, 6, 6, 7, 8, 9)$ from the lowest to the highest purity bin with in total $60$ states. In higer dimensions, we use in total $15$ states with the distribution $(3, 3, 3, 3, 3)$ in five bins. Three of the states in the highest-purity bin are Haar random pure states, obtained by normalizing a vector of independent complex Gaussian entries. The remaining states are generated by repeatedly sampling Dirichlet states as described above and accepting a sample only if its purity falls into a bin that has not yet reached its target count. Once all bins for a given qubit count are filled, we order the accepted states by increasing purity and assign successive states to the POVM families in cyclic order. The resulting sample for each POVM family is representative of the full purity range because it includes states from every purity bin (Fig.~\ref{fig:Purity.Dist.POVM.Bench}).

	\subsection{Robustness of Algorithms} \label{app:robustness}
	In the runtime benchmark, we only considered the maximally mixed state as the initial point for the iterative algorithms. However, the Cholesky parameterization breaks the convexity. We therefore test how random initialization affects convergence to the MLE.

\begin{figure}
        \centering
        \includegraphics[width=\linewidth]{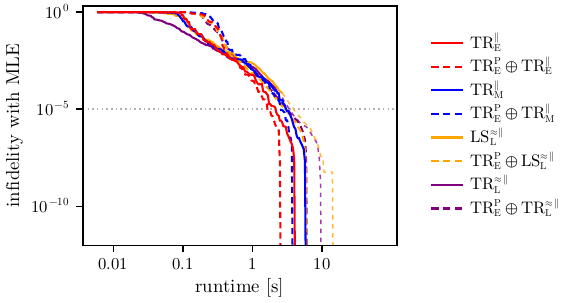}
        \caption{Infidelity trace with the MLE of the proposed algorithms for random initial state $\S_0$ on sampled frequencies for $n = 8$ qubits. The MLE is obtained as in the benchmark with the maximally mixed initial state. As all algorithms converge to the MLE, the algorithms are robust to initialization.}
        \label{fig:Random.Initial.State}
    \end{figure}

	Fig.~\ref{fig:Random.Initial.State} shows the infidelity trace of the proposed methods with the MLE obtained by \TRPE{} (configured as in the benchmark) on sampled data. For randomized initial states, all eight methods reach an infidelity at machine precision with respect to the MLE. Thus, they are robust against variation of the initial state of the algorithm. 
    
	\subsection{Quantum Measurement Transformation} \label{app:qmt}
	We use the quantum measurement transformation (QMT) to implement the action of the POVM elements. Here, we illustrate the procedure with the explicit example of the two-qubit state
    \[
    	\R
    	=
    	\frac{1}{16}
    	\begin{bmatrix}
    		7 & 0 & 0 & 6 \\
    		0 & 1 & 0 & 0 \\
    		0 & 0 & 1 & 0 \\
    		6 & 0 & 0 & 7
    	\end{bmatrix}.
    \]
    Our aim is to obtain the outcome probabilities of a local POVM. To this end, we first express the state in the Pauli basis,
    \[
    	\R = \sum_i x_i W_i,
    \]
    i.e.\ we find the representation in which each coefficient $x_i$ is the prefactor of a Pauli string $W_i = \sigma_{i_1} \otimes \cdots \otimes \sigma_{i_n}$. This change of basis is performed by the QMT.

    The QMT exploits the structure of the Kronecker product, which we write with abstract labels as
    \begin{align}
    	\begin{bmatrix}
    		1 & 3 \\ 2 & 4
    	\end{bmatrix}_\text{labels}
    	\otimes
    	\begin{bmatrix}
    		1 & 3 \\ 2 & 4
    	\end{bmatrix}_\text{labels}
		&=
    	\begin{bmatrix}
    		1 \otimes \begin{bmatrix} 1 & 3 \\ 2 & 4 \end{bmatrix} &
			3 \otimes \begin{bmatrix} 1 & 3 \\ 2 & 4 \end{bmatrix}\\[12pt]
    		2 \otimes \begin{bmatrix} 1 & 3 \\ 2 & 4 \end{bmatrix} &
			4 \otimes \begin{bmatrix} 1 & 3 \\ 2 & 4 \end{bmatrix}\\
    	\end{bmatrix}_\text{labels} \nonumber \\
		&=
    	\begin{bmatrix}
    		11 & 13 & 31 & 33 \\
    		12 & 14 & 32 & 34 \\
    		21 & 23 & 41 & 43 \\
    		22 & 24 & 42 & 44
    	\end{bmatrix}_\text{labels},
    \end{align}
    where the first digit is the label of the first qubit and the second digit that of the second qubit. We reshape this matrix such that each column corresponds to one label of the first qubit and contains the vectorized (column-major) entries of the second qubit,
    \[
    	M
    	=
    	\begin{bmatrix}
    		11 & 21 & 31 & 41 \\
    		12 & 22 & 32 & 42 \\
    		13 & 23 & 33 & 43 \\
    		14 & 24 & 34 & 44
    	\end{bmatrix}_\text{labels}
    	=
    	\frac{1}{16}
    	\begin{bmatrix}
    		7 & 0 & 0 & 1 \\
    		0 & 6 & 0 & 0 \\
    		0 & 0 & 6 & 0 \\
    		1 & 0 & 0 & 7
    	\end{bmatrix}.
    \]
    This is a pure reindexing operation and therefore computationally cheap. Next, we consider the single-qubit expectation values of the Pauli operators. For a density matrix
    \[
    	\R_S
    	=
    	\begin{bmatrix}
    		1 & 3 \\ 2 & 4
    	\end{bmatrix}_\text{labels}
    \]
    with the abstract labels above, the Born rule $\langle \bullet \rangle = \Tr{\R_S \bullet}$ gives
    \begin{align}
    	& (\langle I \rangle, \langle \S_x \rangle, \langle \S_y \rangle, \langle \S_z \rangle) \nonumber \\
        & \qquad \equiv (\tilde{1}, \tilde{2}, \tilde{3}, \tilde{4})_\text{labels} \nonumber \\ 
    	& \qquad = (1 + 4,\; 2 + 3,\; i(3 - 2),\; 1 - 4)_\text{labels}.
    	\label{eq:SQ.Pauli.Expectation}
    \end{align}
    This is a linear transformation of the vectorized single-qubit density matrix. Applying it column-wise to $M$ transforms the second qubit into the Pauli basis,
	\begin{align}
    	\overset{\scriptscriptstyle\phantom{\sim}\sim}{M}
		&=
    	\begin{bmatrix}
    		1\tilde{1} & 2\tilde{1} & 3\tilde{1} & 4\tilde{1} \\
    		1\tilde{2} & 2\tilde{2} & 3\tilde{2} & 4\tilde{2} \\
    		1\tilde{3} & 2\tilde{3} & 3\tilde{3} & 4\tilde{3} \\
    		1\tilde{4} & 2\tilde{4} & 3\tilde{4} & 4\tilde{4}
    	\end{bmatrix}_\text{labels} \nonumber \\
		&=
    	\begin{bmatrix}
    		1(1+4) & 2(1+4) & 3(1+4) & 4(1+4) \\
    		1(2+3) & 2(2+3) & 3(2+3) & 4(2+3) \\
    		1(i(3-2)) & 2(i(3-2)) & 3(i(3-2)) & 4(i(3-2)) \\
    		1(1-4) & 2(1-4) & 3(1-4) & 4(1-4)
    	\end{bmatrix}_\text{labels} \nonumber \\
		&=
    	\frac{1}{16}
    	\begin{bmatrix}
    		8 & 0 & 0 & 8 \\
    		0 & 6 & 6 & 0 \\
    		0 & -6i & 6i & 0 \\
    		6 & 0 & 0 & -6
    	\end{bmatrix}.
	\end{align}
    Here, a tilde label such as $\tilde{1}$ denotes the Pauli basis into which the second qubit has been transformed, while the first qubit is still in the original basis. By reindexing, we sort the matrix such that each column corresponds to one Pauli label of the second qubit,
    \[
    	\overset{\scriptscriptstyle\phantom{\sim}\sim}{M}{}^{T}
    	=
    	\begin{bmatrix}
    		1\tilde{1} & 1\tilde{2} & 1\tilde{3} & 1\tilde{4} \\
    		2\tilde{1} & 2\tilde{2} & 2\tilde{3} & 2\tilde{4} \\
    		3\tilde{1} & 3\tilde{2} & 3\tilde{3} & 3\tilde{4} \\
    		4\tilde{1} & 4\tilde{2} & 4\tilde{3} & 4\tilde{4}
    	\end{bmatrix}_\text{labels}
    	=
    	\frac{1}{16}
    	\begin{bmatrix}
    		8 & 0 & 0 & 6 \\
    		0 & 6 & -6i & 0 \\
    		0 & 6 & 6i & 0 \\
    		8 & 0 & 0 & -6
    	\end{bmatrix}.
    \]
    Applying the same linear transformation to each column now also transforms the first qubit into the Pauli basis, and we finally obtain
    \[
    	\overset{\scriptscriptstyle\sim\sim}{M}
    	=
    	\begin{bmatrix}
    		\tilde{1}\tilde{1} & \tilde{1}\tilde{2} & \tilde{1}\tilde{3} & \tilde{1}\tilde{4} \\
    		\tilde{2}\tilde{1} & \tilde{2}\tilde{2} & \tilde{2}\tilde{3} & \tilde{2}\tilde{4} \\
    		\tilde{3}\tilde{1} & \tilde{3}\tilde{2} & \tilde{3}\tilde{3} & \tilde{3}\tilde{4} \\
    		\tilde{4}\tilde{1} & \tilde{4}\tilde{2} & \tilde{4}\tilde{3} & \tilde{4}\tilde{4}
    	\end{bmatrix}_\text{labels}
    	=
    	\frac{1}{16}
    	\begin{bmatrix}
    		16 & 0 & 0 & 0 \\
    		0 & 12 & 0 & 0 \\
    		0 & 0 & -12 & 0 \\
    		0 & 0 & 0 & 12
    	\end{bmatrix}.
    \]
    The entries of $\overset{\scriptscriptstyle\sim\sim}{M}$ are the expectation values of all Pauli strings. The non-zero ones are
    \[
    	\begin{bmatrix}
    		\langle I \otimes I \rangle \\
    		\langle \S_x \otimes \S_x \rangle \\
    		\langle \S_y \otimes \S_y \rangle \\
    		\langle \S_z \otimes \S_z \rangle
    	\end{bmatrix}
    	=
    	\begin{bmatrix}
    		\tilde{1}\tilde{1} \\
    		\tilde{2}\tilde{2} \\
    		\tilde{3}\tilde{3} \\
    		\tilde{4}\tilde{4}
    	\end{bmatrix}_\text{labels}
    	=
    	\begin{bmatrix}
    		\phantom{-}1 \\
			\phantom{-}3/4 \\
    		-3/4 \\
    		\phantom{-}3/4
    	\end{bmatrix},
    \]
    where the assignment to the Pauli strings follows directly from~\eqref{eq:SQ.Pauli.Expectation}. Inserting these expectation values into the correctly normalized expansion
    \[
    	\R
    	=
    	\frac{1}{2^2} \sum_i \langle W_i \rangle W_i
    	=
    	\frac{1}{16}
    	\begin{bmatrix}
    		7 & 0 & 0 & 6 \\
    		0 & 1 & 0 & 0 \\
    		0 & 0 & 1 & 0 \\
    		6 & 0 & 0 & 7
    	\end{bmatrix}
    \]
    recovers the original state, i.e.\ $x_i = \langle W_i \rangle / 2^2$. The normalization $1/2^2$ follows from the orthogonality relation $\Tr{W_i W_j} = 2^2 \delta_{ij}$.

    For more than two qubits, we repeat this procedure, each time reindexing such that every column contains the entries that share the same labels on all qubits except the one being transformed, and then apply the basis transformation. Repeating this until all qubits are in the new basis yields the expectation values of all Pauli strings.

    Any other local POVM element can now be expressed in terms of single-qubit Pauli operators, and hence its outcome probabilities in terms of the Pauli expectation values obtained above. In general, this is again a linear transformation in the Pauli basis. For example, the projectors $(I \pm \S_k)/2$, $k \in \{x, y, z\}$, of the local Pauli measurements require all single-qubit Pauli expectation values,
    \begin{align}
    	&\tfrac{1}{2}\bigl(\langle I + \S_x \rangle, \langle I - \S_x \rangle, \langle I + \S_y \rangle, \langle I - \S_y \rangle, \langle I + \S_z \rangle, \langle I - \S_z \rangle \bigr) \nonumber \\
        & \qquad \equiv (\bar{1}, \bar{2}, \bar{3}, \bar{4}, \bar{5}, \bar{6}) \nonumber \\
    	& \qquad = \tfrac{1}{2}\bigl(\tilde{1} + \tilde{2},\; \tilde{1} - \tilde{2},\; \tilde{1} + \tilde{3},\; \tilde{1} - \tilde{3},\; \tilde{1} + \tilde{4},\; \tilde{1} - \tilde{4}\bigr)_\text{labels}.
    \end{align}
    Applying this transformation to $\overset{\scriptscriptstyle\sim\sim}{M}$ in the same way as the Pauli basis change yields all outcome probabilities of the corresponding product measurement. After reindexing such that each column corresponds to one Pauli label of the first qubit, transforming the second qubit yields
	\begin{align}
    	\overset{\scriptscriptstyle\sim-}{M}
		&=
    	\begin{bmatrix}
    		\tilde{1}\bar{1} & \tilde{2}\bar{1} & \tilde{3}\bar{1} & \tilde{4}\bar{1} \\
    		\tilde{1}\bar{2} & \tilde{2}\bar{2} & \tilde{3}\bar{2} & \tilde{4}\bar{2} \\
    		\tilde{1}\bar{3} & \tilde{2}\bar{3} & \tilde{3}\bar{3} & \tilde{4}\bar{3} \\
    		\tilde{1}\bar{4} & \tilde{2}\bar{4} & \tilde{3}\bar{4} & \tilde{4}\bar{4} \\
    		\tilde{1}\bar{5} & \tilde{2}\bar{5} & \tilde{3}\bar{5} & \tilde{4}\bar{5} \\
    		\tilde{1}\bar{6} & \tilde{2}\bar{6} & \tilde{3}\bar{6} & \tilde{4}\bar{6}
    	\end{bmatrix}_\text{labels} \nonumber \\
		&=
		\frac{1}{2}
    	\begin{bmatrix}
    		\tilde{1}(\tilde{1}+\tilde{2}) & \tilde{2}(\tilde{1}+\tilde{2}) & \tilde{3}(\tilde{1}+\tilde{2}) & \tilde{4}(\tilde{1}+\tilde{2}) \\
    		\tilde{1}(\tilde{1}-\tilde{2}) & \tilde{2}(\tilde{1}-\tilde{2}) & \tilde{3}(\tilde{1}-\tilde{2}) & \tilde{4}(\tilde{1}-\tilde{2}) \\
    		\tilde{1}(\tilde{1}+\tilde{3}) & \tilde{2}(\tilde{1}+\tilde{3}) & \tilde{3}(\tilde{1}+\tilde{3}) & \tilde{4}(\tilde{1}+\tilde{3}) \\
    		\tilde{1}(\tilde{1}-\tilde{3}) & \tilde{2}(\tilde{1}-\tilde{3}) & \tilde{3}(\tilde{1}-\tilde{3}) & \tilde{4}(\tilde{1}-\tilde{3}) \\
    		\tilde{1}(\tilde{1}+\tilde{4}) & \tilde{2}(\tilde{1}+\tilde{4}) & \tilde{3}(\tilde{1}+\tilde{4}) & \tilde{4}(\tilde{1}+\tilde{4}) \\
    		\tilde{1}(\tilde{1}-\tilde{4}) & \tilde{2}(\tilde{1}-\tilde{4}) & \tilde{3}(\tilde{1}-\tilde{4}) & \tilde{4}(\tilde{1}-\tilde{4})
    	\end{bmatrix}_\text{labels} \nonumber \\
		&=
    	\frac{1}{32}
    	\begin{bmatrix}
    		16 & 12 & 0 & 0 \\
    		16 & -12 & 0 & 0 \\
    		16 & 0 & -12 & 0 \\
    		16 & 0 & 12 & 0 \\
    		16 & 0 & 0 & 12 \\
    		16 & 0 & 0 & -12
    	\end{bmatrix},
	\end{align}
	and, after reindexing again, transforming the first qubit gives the final result
    \begin{align}
        \overset{\scriptscriptstyle--}{M}
    	&=
    	\begin{bmatrix}
    		\bar{1}\bar{1} & \bar{1}\bar{2} & \bar{1}\bar{3} & \bar{1}\bar{4} & \bar{1}\bar{5} & \bar{1}\bar{6} \\
    		\bar{2}\bar{1} & \bar{2}\bar{2} & \bar{2}\bar{3} & \bar{2}\bar{4} & \bar{2}\bar{5} & \bar{2}\bar{6} \\
    		\bar{3}\bar{1} & \bar{3}\bar{2} & \bar{3}\bar{3} & \bar{3}\bar{4} & \bar{3}\bar{5} & \bar{3}\bar{6} \\
    		\bar{4}\bar{1} & \bar{4}\bar{2} & \bar{4}\bar{3} & \bar{4}\bar{4} & \bar{4}\bar{5} & \bar{4}\bar{6} \\
    		\bar{5}\bar{1} & \bar{5}\bar{2} & \bar{5}\bar{3} & \bar{5}\bar{4} & \bar{5}\bar{5} & \bar{5}\bar{6} \\
    		\bar{6}\bar{1} & \bar{6}\bar{2} & \bar{6}\bar{3} & \bar{6}\bar{4} & \bar{6}\bar{5} & \bar{6}\bar{6}
    	\end{bmatrix}_\text{labels} \nonumber \\
    	&=
    	\frac{1}{64}
    	\begin{bmatrix}
    		28 & 4 & 16 & 16 & 16 & 16 \\
    		4 & 28 & 16 & 16 & 16 & 16 \\
    		16 & 16 & 4 & 28 & 16 & 16 \\
    		16 & 16 & 28 & 4 & 16 & 16 \\
    		16 & 16 & 16 & 16 & 28 & 4 \\
    		16 & 16 & 16 & 16 & 4 & 28
    	\end{bmatrix},
    \end{align}
    which contains the outcome probabilities of all local Pauli measurements. Each $2 \times 2$ block corresponds to one choice of measurement bases and sums to one. The joint probabilities for two qubits measured using the six-outcome local Pauli POVM with elements $(I \pm \S_k)/6$ follow by multiplying each qubit's contribution by $1/3$, i.e., $\overset{\scriptscriptstyle--}{M}/9$.

	\subsection{Derivation: Error in the observed degrees of freedom}\label{app:Obs.Error}
    We now derive how the MLE $\S^\ast$ responds to a small perturbation $d\boldsymbol{f}$ of the measured frequencies. Since the MLE may be rank deficient, $r=\rank\S^\ast\le d$, we write it in factorized form $\S^\ast=C^\ast C^{\ast\dag}$ with $C^\ast\in\mathbb{C}^{d\times r}$ of full column rank and $\Tr{C^{\ast\dag}C^\ast} = 1$, i.e.\ $C^\ast$ lies on the unit sphere $\mathcal{S}$. The Cholesky parametrization $C^\ast$ is determined only up to a right multiplication $C^\ast\mapsto C^\ast U$ with a unitary matrix $U \in\mathrm{U}(r)$ of dimension $r$, which leaves $\S^\ast$ unchanged. We refer to this as the gauge freedom of the Cholesky parametrization.

	The differential of the map $C\mapsto CC^\dag$ at $C^\ast$ is the push-forward $\mathcal{J}\colon T_{C^\ast}\mathcal{S}\to\mathscr{S}$,
	\[
  		\mathcal{J}V = VC^{\ast\dag}+C^\ast V^\dag ,
	\]
	which maps a tangent vector $V=dC^\ast$ to the induced change $d\S^\ast$ of the state. Because $\operatorname{Tr}\mathcal{J}V = 2\,\mathrm{Re}\operatorname{Tr}[C^{\ast\dag}V]=0$ for every tangent vector $V\in T_{C^\ast}\mathcal{S}$, the image of $\mathcal{J}$ consists of traceless operators, as required by normalization, $\Tr{\S^\ast} = 1$. With respect to the real scalar product~\eqref{eq:cholesky.sc.prod} on $T_{C^\ast}\mathcal{S}$ and the Hilbert--Schmidt scalar product on $\mathscr{S}$, the adjoint of $\mathcal{J}$ is
	\[
  		\mathcal{J}^\dag X 
		= 
		2\,P_{C^\ast}(XC^\ast)
  		= 
		2\bigl(XC^\ast-\operatorname{Tr}[\S^\ast X]\,C^\ast\bigr),
	\]
	where $P_{C^\ast}$ denotes the orthogonal projection onto $T_{C^\ast}\mathcal{S}$ and $X \in \mathscr{S}$ is a self-adjoint operator. Since $C^\ast$ has full column rank, the kernel of $\mathcal{J}$ consists exactly of the gauge directions introduced below~\cite{Journee.etal:SIAMJOptim:2010,Massart.Absil:SIAMJMatrixAnalAppl:2020}. In what follows we suppress the argument $C^\ast$. We do not assume that the MLE reproduces the measured frequencies, i.e.\ in general $\operatorname{Tr}[\Pi_i\S^\ast] \neq f_i$.
    
	On the unit sphere, the MLE $C^\ast$ obeys the stationarity condition
	\[
		\mathcal{F}(\boldsymbol{f},C^\ast)\equiv\nabla_\mathrm{R}\L(C^\ast)=0 ,
	\]
	where $\nabla_\mathrm{R}$ denotes the Riemannian gradient on the unit sphere $\mathcal{S}$, so that $\mathcal{F}$ is a tangent vector field on $\mathcal{S}$. To preserve the normalization of the frequencies, $\sum_i f_i = 1$, we consider only perturbations with $\sum_i df_i=0$. If a fitted probability $p^i_j$ vanishes, we restrict the frequency perturbations to those that keep $f^i_j=0$.\footnote{We then omit that outcome from the likelihood derivative sums and set the corresponding column of the vectorized source $G$ to zero.}\ If the Riemannian Hessian $\mathcal{H}_\mathrm{R}=\nabla_{C}\mathcal{F}$ were invertible, the implicit function theorem~\cite{Lee:Book:2013} would yield a unique smooth map $\boldsymbol{f}\mapsto C^\ast(\boldsymbol{f})$ near the MLE, as in the classical sensitivity analysis of optimal solutions with respect to parameters~\cite{Fiacco:Book:1983,Bonnans.Shapiro:Book:2000}. However, $\mathcal{H}_\mathrm{R}$ is singular due to the invariance of the negative log-likelihood under right multiplication by a unitary matrix. Hence, the implicit function theorem can be applied only after its kernel has been removed.

	The Riemannian Hessian $\mathcal{H}_\mathrm{R}$ of~\eqref{eq:S.Exact.Hessian} is a singular real linear map on the tangent space at the MLE Cholesky decomposition, $T_{C^\ast}\mathcal{S}$, that is self-adjoint with respect to the real scalar product~\eqref{eq:cholesky.sc.prod}. The gauge directions lie in $\ker\mathcal{H}_\mathrm{R}$. Assume all fitted probabilities $p^i_j$ are positive, and let $R \defeq \sum_{i,j}(f^i_j/p^i_j)\Pi^i_j$. Then, for any tangent vector $V$,
	\[
		V\in\ker\mathcal{H}_\mathrm{R}
		\,\Longleftrightarrow\,
		\begin{cases}
			\Tr{\Pi^i_j\,\mathcal{J}V}=0 & \text{whenever } f^i_j>0,\\
			RV=V. &
		\end{cases}
	\]
	The gauge space $\mathcal{U}$ is the tangent space at $C^\ast$ of the orbit $\{C^\ast Q \mid Q \in U(r)\}$. It is the image of the Lie algebra $\mathfrak{u}(r)$ of anti-Hermitian matrices,
	\[
    	\mathcal{U} = \{C^\ast K \mid K^\dag = -K\}.
	\]
	These directions are tangent to $\mathcal{S}$. Since the MLE $C^\ast$ has full column rank, $\mathcal{U}$ has real dimension $r^2$, and $\mathcal{U} = \ker\mathcal{J}$. Its orthogonal complement in $T_{C^\ast}\mathcal{S}$, with respect to the real scalar product~\eqref{eq:cholesky.sc.prod}, is the horizontal space of the quotient geometry~\cite{Journee.etal:SIAMJOptim:2010,Massart.Absil:SIAMJMatrixAnalAppl:2020},
	\[
    	\operatorname{hor}(C^\ast) = \{V \in T_{C^\ast}\mathcal{S} \mid C^{\ast\dag} V \text{ is Hermitian}\}.
	\]
    The horizontal directions invisible to first order form the subspace
	\[
		\mathcal{T}_{\!\mathcal{M}_\perp} = \{V \in \operatorname{hor}(C^\ast) \mid \mathcal{J}V \in \mathcal{M}_\perp\},
	\]
	i.e., the horizontal tangent vectors at $C^\ast$ that map under the push-forward $\mathcal{J}$ into the span of the unobserved directions $\mathcal{M}_\perp$.

	Along a differentiable branch of fixed-rank MLEs, differentiating the stationarity condition gives $\mathcal{H}_\mathrm{R}\,dC^\ast=G\,d\mathbf{f}$. The solution orthogonal to $\ker\mathcal{H}_\mathrm{R}$ is
	\begin{align}
		dC^\ast &= \mathcal{H}_\mathrm{R}^{+}\,G\,d\mathbf{f},\nonumber \\
		G\,d\mathbf{f} &= 2\,\sum_{i,j}\frac{df^i_j}{\Tr{\Pi^i_j\S^\ast}}\,\Pi^i_j\,C^\ast,
	\end{align}
	where $\mathcal{H}_\mathrm{R}^{+}$ denotes its Moore--Penrose pseudo-inverse in the tangent space $T_{C^\ast}\mathcal{S}$~\cite{Penrose:MathProcCambridgePhilosSoc:1955,BenIsrael.Greville:Book:2003}, i.e.\ the inverse of $\mathcal{H}_\mathrm{R}$ on $(\ker\mathcal{H}_\mathrm{R})^\perp$ extended by zero on $\ker\mathcal{H}_\mathrm{R}$. This is the standard sensitivity result for optimal solutions~\cite{Fiacco:Book:1983}, adapted to the manifold setting.

	The response of a gauge-invariant quantity follows from the chain rule. In particular, the response of the state is $\mathcal{J}\,dC^\ast$. The space of self-adjoint operators decomposes orthogonally as $\mathscr{S}=\mathcal{M}\oplus\mathcal{M}_\perp$, where $\mathcal{M}=\operatorname{span}\{\Pi^i_j\}$ is the measured subspace and $\mathcal{M}_\perp$ contains all directions to which the outcome probabilities are insensitive. Any two solutions of the linearized stationarity equation differ by a vector $V\in\ker\mathcal{H}_\mathrm{R}$, so their state responses differ by $\mathcal{J}V$. The measured component is therefore unique precisely when $\mathcal{J}(\ker\mathcal{H}_\mathrm{R})\subseteq\mathcal{M}_\perp$. By the kernel criterion above, this holds if the effects $\Pi^i_j$ with $f^i_j>0$ span $\mathcal{M}$. The measured component alone determines the response of all measured probabilities, $d\,\Tr{\Pi^i_j\S^\ast}=\Tr{\Pi^i_j\,P_{\!\mathcal{M}}\,d\S^\ast}$. Under this uniqueness condition, the data-determined response of the MLE is given by
	\[
		d\S^\ast_{\mathcal{M}}
		= 
		P_{\!\mathcal{M}}\,\mathcal{J}\,dC^\ast
		= P_{\!\mathcal{M}}\,\mathcal{J}\,\mathcal{H}_\mathrm{R}^{+}\,G\,d\boldsymbol{f},
  		\label{eq:dS_M}
	\]
   	where $P_{\!\mathcal{M}}$ is the orthogonal projector onto $\mathcal{M}$ with respect to the Hilbert--Schmidt scalar product. In terms of the measurement operators, $P_{\!\mathcal{M}}X=\sum_{k,l}(\Gamma^{+})_{kl}\,\Tr{\Pi_l X}\,\Pi_k$, where $k,l$ run over all pairs $(i,j)$ and $\Gamma_{kl}=\Tr{\Pi_k\Pi_l}$ is the Gram matrix; the pseudo-inverse accounts for linear dependencies among the measurement operators. For an informationally complete measurement, $\mathcal{M} = \mathscr{S}(\mathscr{H})$ and the projector is the identity. If the effects with $f^i_j>0$ also span $\mathcal{M}$, then $\ker\mathcal{H}_\mathrm{R} = \mathcal{U}$, and~\eqref{eq:dS_M} gives the unique full response $d\S^\ast$.

	For independent settings, the counts $n^i_j$ of setting $i$ are multinomially distributed with $N_i$ trials. The frequencies $\tilde{f}^i_j=n^i_j/N_i$ are therefore unbiased estimates of the probabilities $\tilde{p}^i_j=\Tr{\tilde{\Pi}^i_j\R}$ of the true state $\R$. Since different settings are measured independently, cross-covariances vanish and the covariance matrix $\Sigma_{\tilde{\boldsymbol{f}}}$ of the fluctuations $d\tilde{\boldsymbol{f}} = \tilde{\boldsymbol{f}} - \tilde{\boldsymbol{p}}$ is block diagonal, each block being the multinomial~\cite{Bishop.Fienberg.Holland:Book:1975,Agresti:Book:2013}
 	\[
		\Sigma_{\tilde{\boldsymbol{f}}}
		\equiv
		\mathbb{E}\,d\tilde{\boldsymbol{f}}\,d\tilde{\boldsymbol{f}}^{T}
		=
		\bigoplus_i\frac{1}{N_i}
		\Bigl(\operatorname{diag}\tilde{\boldsymbol{p}}^i-\tilde{\boldsymbol{p}}^i\tilde{\boldsymbol{p}}^{iT}\Bigr).
	\]
	In practice, $\tilde{\boldsymbol{p}}^i$ is replaced by its plug-in estimate $\tilde{\boldsymbol{f}}^i$ or $(\Tr{\tilde{\Pi}^i_j\S^\ast})_j$. Each block annihilates $(1,\dots,1)^T$, so the fluctuations satisfy $\sum_j df^i_j=0$ for every setting. They are therefore admissible perturbations. The covariance matrix of the weighted frequencies $\boldsymbol{f}$ follows directly from $d\boldsymbol{f}^i = w_i d\tilde{\boldsymbol{f}}^i$ as
	\[
		\Sigma_{\boldsymbol{f}}
		= 
		\bigoplus_i\frac{w_i^2}{N_i}
		\Bigl(\operatorname{diag}\tilde{\boldsymbol{p}}^i-\tilde{\boldsymbol{p}}^i\tilde{\boldsymbol{p}}^{iT}\Bigr).
		\label{eq:cov.f}
	\]

    To leading order, the MLE responds linearly in the measured subspace $\mathcal{M}$ to these fluctuations, $d\S^\ast_{\mathcal{M}} = P_{\!\mathcal{M}} \mathcal{J} \mathcal{H}_\mathrm{R}^+ G d\boldsymbol{f}$ [see~\eqref{eq:dS_M}]. Its covariance follows from the delta method~\cite{vanderVaart:Book:1998}. We define it as the superoperator $\Sigma_{\S}$ on $\mathscr{S}$ with
	\[
		\mathbb{E}\,
		\langle X,d\S^\ast_{\mathcal{M}}\rangle_\mathrm{HS}\,
  		\langle Y,d\S^\ast_{\mathcal{M}}\rangle_\mathrm{HS}
		=
		\langle X,\Sigma_{\S}\,Y\rangle_\mathrm{HS},
	\]
	for all self-adjoint $X,Y\in\mathscr{S}(\mathscr{H})$. Here, the covariance superoperator is
	\[
    	\Sigma_\S = P_{\!\mathcal{M}} \, \mathcal{J} \, \mathcal{H}_\mathrm{R}^{+} \, G \, \Sigma_{\boldsymbol{f}} \, G^\dag \,\mathcal{H}_\mathrm{R}^{+} \, \mathcal{J}^\dag \, P_{\!\mathcal{M}},
    \]
	as $\mathcal{H}_\mathrm{R}^+$ is self-adjoint. The expression should be read as a superoperator applied on a matrix $X \in \mathscr{S}(\mathscr{H})$, $\Sigma_\S[X]=P_{\!\mathcal{M}}[\mathcal{J}[\dots[\mathcal{J}^\dag[ P_{\!\mathcal{M}}[X]\dots]]]]$. If expressed using real vectorization, this turns into a standard matrix product with the same form where the superoperators are replaced by matrices [see~\eqref{eq:Cov.Mat}]. From the covariance matrix follows directly the mean square error as
    \[
        \mathbb{E}\bigl\|P_{\!\mathcal{M}}(\S^\ast-\R)\bigr\|_\mathrm{HS}^2 \simeq \operatorname{tr} \Sigma_\S,
    \]
	where $\operatorname{tr}$ is the trace over the self-adjoint operator space $\mathscr{S}$.

    \subsection{Vectorization: Error in the observed degrees of freedom} \label{app:Vec.Obs.Error}
	\paragraph{Real coordinates.}
	For a complex matrix $V\in\mathbb{C}^{d\times r}$ of any shape, the real vectorization in column major order is
	\begin{align}
        \operatorname{vec} V
        &=
        \begin{pmatrix}
            V_{11} & \cdots & V_{d1} & \cdots & V_{1r} & \cdots & V_{dr}
        \end{pmatrix}^T, \nonumber\\
        \Vec{V}
        &=
        \begin{pmatrix}
            \operatorname{vec}\operatorname{Re}V\\
            \operatorname{vec}\operatorname{Im}V
        \end{pmatrix}
        \in\mathbb{R}^{2dr}, \nonumber\\
        \langle V,W\rangle
        &=
        \operatorname{Re}\Tr{V^\dag W}
        =
        \Vec{V}^T\,\Vec{W}.
    \end{align}
	We use it both for factors and their perturbations $V\in\mathbb{C}^{d\times r}$, with image $\mathbb{R}^{2dr}$, and for Hermitian operators $X\in\mathscr{S}(\mathscr{H})$, with image in the symmetric part of $\mathbb{R}^{2d^2}$. On Hermitian operators it is an isometry for the Hilbert--Schmidt product,
	\[
  	\Tr{XY}=\Vec{X}^T\,\Vec{Y}.
	\]
	Its image is then the $d^2$-dimensional subspace of vectors whose real part is symmetric and whose imaginary part is antisymmetric. The inverse map reshapes the two halves of a vector $\Vec{V}$ into matrices $V_\mathrm{re}$ and $V_\mathrm{im}$ of the original shape, and returns $V(\Vec{V}) = V_\mathrm{re} + iV_\mathrm{im}$.

	We need three elementary real representations.
	\begin{itemize}
  	\item \emph{Left multiplication.} For $X\in\mathbb{C}^{d\times d}$ acting on   $\mathbb{C}^{d\times r}$, $\Vec{XV}=L_r(X)\,\Vec{V}$ with
  	\[
    	L_r(X)=\begin{pmatrix}
      	I_r\otimes\operatorname{Re}X & -I_r\otimes\operatorname{Im}X\\
      	I_r\otimes\operatorname{Im}X & \phantom{-}I_r\otimes\operatorname{Re}X
    	\end{pmatrix}.
  	\]
  	Similarly, for $C\in\mathbb{C}^{d\times r}$ acting on $W \in \mathbb{C}^{r\times d}$, $\Vec{CW}=L_d(C)\,\Vec{W}$, where $L_d(C)$ is   obtained from the formula above with $I_r$ replaced by $I_d$.
  	\item \emph{Right multiplication by $C^\dag$.} Similar as for left multiplication, we have $\Vec{VC^\dag}=R(C)\,\Vec{V}$ with
  	\[
    	R(C)=\begin{pmatrix}
      	\phantom{-}\operatorname{Re}C\otimes I_d & \operatorname{Im}C\otimes I_d\\
      	-\operatorname{Im}C\otimes I_d & \operatorname{Re}C\otimes I_d
    	\end{pmatrix}.
  	\]
  	\item \emph{Conjugate transpose.} $\Vec{V^\dag}=T\,\Vec{V}$ with $T=\operatorname{diag}(K_{d,r},-K_{d,r})$. Here $K_{d,r}$ is the $dr\times dr$ commutation matrix, defined by $\operatorname{vec}(V^T)=K_{d,r}\operatorname{vec}V$.
	\end{itemize}

	\paragraph{Matrices of the maps.}
	Write $x=\Vec{C^\ast}$ with $\norm{x} = 1$, $p^i_j=\Tr{\Pi^i_j\S^\ast} = x^TM^i_jx$ with $M^i_j=L_r(\Pi^i_j)$.
	\begin{enumerate}
  	\item \emph{Jacobian.} In real coordinates, the Jacobian of $C\mapsto CC^\dag$ at $C^\ast$ is the $2d^2\times2dr$ matrix
  	\[
		\mathcal{J}=R(C^\ast)+L_d(C^\ast)\,T .
  	\]
  	For Hermitian $X$, the adjoint on the tangent space satisfies
  	\[
		\Vec{\mathcal{J}^\dag X}=P_T\mathcal{J}^T\Vec{X},
  	\]
  	where $P_T=I_{2dr}-xx^T$ projects onto the tangent space at $C^\ast$. Equivalently, the columns of $\mathcal{J}$ can be built one at a time as $\Vec{V_a C^{\ast\dag}+C^\ast V_a^\dag}$ for the unit vectors $\Vec{V_a}=e_a$. This is also a convenient check of the Kronecker formula.

  	\item \emph{Projector onto $\mathcal{M}$.} Collect the vectors $\Vec{\Pi^i_j}$ as the columns of $\Phi$. Take an SVD of $\Phi$ and keep the left singular vectors whose singular values exceed a relative threshold $\tau$. They form the columns of $Q_\mathcal{M}$, an orthonormal basis of $\Vec{\mathcal{M}}$. The projector is $P_\mathcal{M}=Q_\mathcal{M}Q_\mathcal{M}^T$.
  	
	\item \emph{Source.} $G$ is the $2dr\times\sum_im_i$ matrix with columns $2(w_i/p^i_j)\,M^i_jx$, one column per outcome $(i,j)$. Here, 
    \[
        M^i_j = L_{r}(\Pi^i_j),
    \]
    are the left multiplication operators of the POVM elements $\Pi^i_j$.
    
	\item \emph{Tangent space.} The tangent projector is $P_T = I_{2dr} - xx^T$. Let the $2dr\times(2dr-1)$ matrix $U_T$ contain an orthonormal basis of its range. Such a basis can be obtained from a Householder reflection. With $v = x + \operatorname{sign}(x_1)\,\|x\|\,e_1$ (taking $\operatorname{sign}(0)=1$), the reflector
    \[
    	H_v = I_{2dr} - \frac{2\,vv^T}{v^Tv}
    \]
    is symmetric and orthogonal and satisfies $H_v x = -\operatorname{sign}(x_1)\|x\|\,e_1$. Its first column is therefore $\pm x$, and its remaining $2dr-1$ columns form an orthonormal basis of $x^\perp$:
    \[
    	U_T = H_v[:,\,2{:}2dr], \qquad U_T U_T^T = P_T .
    \]
  	
	\item \emph{Hessian.} The Riemannian Hessian of~\eqref{eq:S.Exact.Hessian} is
  	\[
    	B=U_T^T\bigl(H-(x^T\nabla\L)\,I_{2dr}\bigr)U_T ,
  	\]
  	where $\nabla\L$ and $H$ are the Euclidean gradient and Hessian in the coordinates $x$. For $\L=-\sum_{i,j}f^i_j\log p^i_j$ they read
  	\begin{align*}
    	\nabla\L &= -2\sum_{i,j}\frac{f^i_j}{p^i_j}\,M^i_jx,\\
    	H &= 4\sum_{i,j}\frac{f^i_j}{(p^i_j)^2}\,M^i_jx\,x^TM^i_j\\
      &\quad -2\sum_{i,j}\frac{f^i_j}{p^i_j}\,M^i_j .
  	\end{align*}
  	
	\item \emph{Pseudo-inverse.} Diagonalize $B=Q\operatorname{diag}(\beta_k)Q^T$ and set
  	\[
    	B^+=Q\operatorname{diag}(\beta_k^+)\,Q^T,
  	\]
  	where $\beta_k^+=\beta_k^{-1}$ if $|\beta_k|>\tau\beta_{\max}$ and $\beta_k^+=0$ otherwise. If the cutoff separates zero from positive eigenvalues, the number of discarded eigenvalues should agree with $\dim\ker B$ as determined by the kernel criterion in App.~\ref{app:Obs.Error}. The $r^2$ gauge directions always contribute to the predicted kernel dimension. Agreement with the number of discarded eigenvalues provides a consistency check. All retained eigenvalues are positive at a nondegenerate minimum.
    
  	\item \emph{Response and covariance.} The map~\eqref{eq:dS_M}, expressed in terms of the unweighted frequency perturbations $d\tilde{\boldsymbol{f}}$, is represented by the $2d^2\times\sum_im_i$ matrix
  	\[
		J=P_{\!\mathcal{M}}\,\mathcal{J}\,U_T\,B^+\,U_T^T\,G ,
  	\]
  	and the covariance by
  	\begin{align}
    	\tilde\Sigma_\S &= J\,\Sigma_{\tilde{\boldsymbol{f}}}\,J^T,\\
    	\Sigma_{\tilde{\boldsymbol{f}}} &= \bigoplus_i\frac{\operatorname{diag}\tilde{\boldsymbol{f}}^i -\tilde{\boldsymbol{f}}^i\tilde{\boldsymbol{f}}^{iT}}{N_i}.
  	\end{align}
  	Since $\Vec{\bullet}$ is an isometry, $\operatorname{tr}\Sigma_\S=\operatorname{Tr}\tilde\Sigma_\S$ and
  	\[
    	\langle X,\Sigma_\S Y\rangle
    	=\Vec{X}^T\,\tilde\Sigma_\S\,\Vec{Y}.
  	\]
	\end{enumerate}

	\paragraph{Collapse of the sandwich.}
	Suppose $f^i_j=p^i_j>0$ for every outcome and $w_i=N_i/N$. Then, on $(\ker B)^\perp$,
	\begin{align}
  		U_T^TG\,\Sigma_{\tilde{\boldsymbol{f}}}\,G^TU_T &= B/N,\\
  		B^+U_T^TG\,\Sigma_{\tilde{\boldsymbol{f}}}\,G^TU_TB^+ &= B^+/N .
	\end{align}
	Two facts enter here. First, the rank-one terms $\tilde{\boldsymbol{f}}^i\tilde{\boldsymbol{f}}^{iT}$ map to multiples of $x$, which $U_T^T$ removes. Second, since $\sum_j \tilde{\Pi}^i_j=I$, the curvature shift $-(x^T\nabla\L)I = 2I$ cancels the second term of $H$. If these conditions fail, the full sandwich is generally required.

	\paragraph{Principal axes.}
	Diagonalize $\tilde\Sigma_\S=\sum_k\lambda_k\mathbf{u}_k\mathbf{u}_k^T$ and keep the $m$ eigenvalues with $\lambda_k>\tau\lambda_{\max}$. The axes are the operators $E_k=V(\mathbf{u}_k)$. They are Hermitian, traceless, lie in $\mathcal{M}$, and are Hilbert--Schmidt orthonormal; checking these properties numerically is a useful test. The pseudo-inverse is
	\[
  	\tilde\Sigma_\S^+=\sum_{k=1}^m\lambda_k^{-1}\mathbf{u}_k\mathbf{u}_k^T ,
	\]
	and the ellipsoid~\eqref{eq:ellipsoid} can be parametrized as 
	\begin{equation}
  	 \mathcal{E}_\S(c)=\Bigl\{\S^\ast+c\sum_{k=1}^m\sqrt{\lambda_k}\,t_kE_k:\
  	\|\mathbf{t}\|\le1\Bigr\}.
	\end{equation}
	Its boundary is traced by unit vectors $\mathbf{t}$. To test whether a state $\S'$ lies in the ellipsoid, compute
	\[
  	t_k=\frac{\Tr{E_k(\S'-\S^\ast)}}{c\sqrt{\lambda_k}}
	\]
	and check $\|\mathbf{t}\|\le1$, together with $\S'-\S^\ast\in\operatorname{span}\{E_k\}$. For coverage in the measured subspace, as in Fig.~\hyperref[fig:confidence_ellipse]{\ref*{fig:confidence_ellipse}(a--c)}, the same test is applied to the point $\S^\ast+P_{\!\mathcal{M}}(\S'-\S^\ast)$.

	\paragraph{Choice of $c$.}
	For the full ellipsoid, $c^2=\chi^2_m(1-\alpha)$. At $95\%$, this gives $c=1.960,\,2.448,\,2.796,\,3.938,\,5.000$ for $m=1,2,3,8,15$. The values $m=3,8,15$ correspond to informationally complete measurements of a qubit, a qutrit and two qubits. For a two-dimensional section, take orthonormal traceless $A,B\in\mathcal{M}$ and the marginal covariance
	\[
  	\Sigma_{AB}=\begin{pmatrix}
    	\langle A,\Sigma_\S A\rangle & \langle A,\Sigma_\S B\rangle\\
    	\langle B,\Sigma_\S A\rangle & \langle B,\Sigma_\S B\rangle
  	\end{pmatrix}.
	\]
	With $c^2=\chi^2_2(1-\alpha)$, this gives the confidence ellipse of $(\Tr{A\hat\S},\Tr{B\hat\S})$. Note that this marginal ellipse differs from the shadow of the full $m$-dimensional ellipsoid: the shadow uses the larger constant $c_m$ and is therefore conservative. For a single observable $O\in\mathcal{M}$, the interval is
	\[
  	\Tr{O\S^\ast}\pm z_{1-\alpha/2}\,\langle O,\Sigma_\S O\rangle^{1/2}.
	\]

    \subsection{Example: Error in the observed degrees of freedom} \label{app:Ex w.Obs.Error}
    Let us consider a real example that illustrates the procedure for the error calculation at a single qubit. We choose the true state
    \begin{align}
        \rho &= \frac{1}{2} \begin{pmatrix}
            1 + \frac{\sqrt{13}}{9} & \frac{8 - 2i}{9} \\
            \frac{8 + 2i}{9} & 1 - \frac{\sqrt{13}}{9}
        \end{pmatrix},
    \end{align}
	which is a pure state with Bloch vector $(8/9, 2/9, \sqrt{13}/9)$, and the non-informationally complete POVM family
    \begin{align}
        \tilde{\Pi}^1
        &= 
        \left(
        \frac{I + X}{2},\frac{I - X}{2}
        \right) 
        = 
        \left(
        \frac{1}{2}\begin{bmatrix} 1 & 1\\ 1 & 1\end{bmatrix},\frac{1}{2}\begin{bmatrix} \phantom{-}1 & -1\\ -1 & \phantom{-}1\end{bmatrix}\right), \nonumber \\
        \tilde{\Pi}^2
        &= 
        \left(
        \frac{I + Y}{2},\frac{I - Y}{2}
        \right) 
        = 
        \left(
        \frac{1}{2}\begin{bmatrix} 1 & -i\\ i & \phantom{-}1\end{bmatrix},\frac{1}{2}\begin{bmatrix}\phantom{-} 1 & i\\ -i & 1\end{bmatrix}
        \right), \nonumber \\
        \tilde{\Pi} &= \left( \tilde{\Pi}^1, \tilde{\Pi}^2 \right)
    \end{align}
    This POVM family has the corresponding probability distribution
    \[
        \tilde{\boldsymbol{p}}
        = 
        \left( \frac{17}{18}, \frac{1}{18}, \frac{11}{18}, \frac{7}{18} \right)^T.
    \]
    We consider now that the $X$ POVM is measured $N_X = 450$ and the $Y$ POVM $N_Y = 144$ times and obtain
    \[
        \Vec{n} = \left( 425, 25, 88, 56 \right)^T,
    \]
    counts for each POVM element and thus the frequencies
    \[
        \tilde{\boldsymbol{f}} = \left( \frac{17}{18}, \frac{1}{18}, \frac{11}{18}, \frac{7}{18} \right)^T.
    \]
    For the quantum state reconstruction, we require the correctly normalized POVM and frequencies. These are obtained by multiplying the POVMs and frequencies with the weight $N_{x/y}/N$,
    \begin{align}
        \Pi
        &= 
        \left(
        \frac{450}{594}\frac{I + X}{2},\frac{450}{594}\frac{I - X}{2},\frac{144}{594}\frac{I + Y}{2},\frac{144}{594}\frac{I - Y}{2}
        \right), \nonumber \\
        \Vec{f} 
        &= 
        \left( \frac{450}{594}\frac{425}{450}, \frac{450}{594}\frac{25}{450}, \frac{144}{594}\frac{88}{144}, \frac{144}{594}\frac{56}{144} \right)^T \nonumber \\
        &= 
        \left( \frac{425}{594}, \frac{25}{594}, \frac{88}{594}, \frac{56}{594} \right)^T,
    \end{align}
	and the weighted probabilities equal the weighted frequencies $\Vec{p} = \Vec{f}$, because $\tilde{\boldsymbol{f}} = \tilde{\boldsymbol{p}}$. Using this normalized POVM and the corresponding normalized frequencies, we obtain the MLE with $\mathrm{TR}^\parallel_\mathrm{E}$,
    \[
        \S^\ast 
        = 
        \frac{1}{2}
        \begin{bmatrix}
            1 & \frac{8 - 2i}{9} \\ 
            \frac{8 + 2i}{9} & 1
        \end{bmatrix},
    \]
    which has a Cholesky decomposition of 
    \begin{align}
        C^\ast &= \begin{bmatrix}
            a_{11} + i b_{11} & a_{12} + i b_{12} \\ a_{21} + i b_{21} & a_{22} + i b_{22}
        \end{bmatrix} \nonumber \\
        &=\frac{1}{18} \begin{pmatrix}
            10 - 7i & 3 - 2i \\ 
            9 - 4i & 8- i 
        \end{pmatrix}.
    \end{align}
    Using this Cholesky parametrization of the MLE, we now follow the steps in the previous appendix section and derive the covariance matrix.

    \begin{enumerate}
        \setcounter{enumi}{-1}
        \begin{widetext}
            \item \emph{Real Coordinates.} For the error estimation we use the real vectorization. This is for the MLE $C^\ast$ in Cholesky parameterization
            \[
                \Vec{C^\ast} 
                =
                \begin{bmatrix}
                    \operatorname{vec}\operatorname{Re}C^\ast\\
                    \operatorname{vec}\operatorname{Im}C^\ast
                \end{bmatrix}
                = 
                \left(a_{11}, a_{21}, a_{12}, a_{22}, b_{11}, b_{21}, b_{12}, b_{22} \right)^T
                = 
                \frac{1}{18}\left(10, 9, 3, 8, -7, -4, -2, -1  \right)^T,
            \]
            in column major order of the matrix vectorization.
            
            \item \emph{Jacobian.} We construct the Jacobian matrix for the MLE $\S$ at the Cholesky MLE $C^\ast$ of the sum of right multiplication $R(C^\ast)$ and left multiplication $L_2(C^\ast)$, where $d,r = 2$ as our MLE in Cholesky parameterization is a $2\times2$ matrix,
            \begin{align}
                R(C^\ast) &= \begin{bmatrix}
                    \phantom{-}\operatorname{Re}C^\ast\otimes I_2 & \operatorname{Im}C^\ast\otimes I_2\\
                    -\operatorname{Im}C^\ast\otimes I_2 & \operatorname{Re}C^\ast\otimes I_2
                \end{bmatrix} = \begin{bmatrix}
                    \phantom{-}\begin{bmatrix} a_{11} & a_{12} \\ a_{21} & a_{22} \end{bmatrix} \otimes I_2 & \begin{bmatrix} b_{11} & b_{12} \\ b_{21} & b_{22} \end{bmatrix}\otimes I_2\\[12pt]
                    -\begin{bmatrix} b_{11} & b_{12} \\ b_{21} & b_{22} \end{bmatrix}\otimes I_2 & \begin{bmatrix} a_{11} & a_{12} \\ a_{21} & a_{22} \end{bmatrix}\otimes I_2
                \end{bmatrix} \nonumber \\
                &= 
                \begin{bmatrix}
                    a_{11} & 0 & a_{12} & 0 & b_{11} & 0 & b_{12} & 0 \\
                    0 & a_{11} & 0 & a_{12} & 0 & b_{11} & 0 & b_{12} \\
                    a_{21} & 0 & a_{22} & 0 & b_{21} & 0 & b_{22} & 0 \\
                    0 & a_{21} & 0 & a_{22} & 0 & b_{21} & 0 & b_{22} \\ 
                    -b_{11} & 0 & -b_{12} & 0 & a_{11} & 0 & a_{12} & 0 \\
                    0 & -b_{11} & 0 & -b_{12} & 0 & a_{11} & 0 & a_{12} \\ 
                    -b_{21} & 0 & -b_{22} & 0 & a_{21} & 0 & a_{22} & 0 \\
                    0 & -b_{21} & 0 & -b_{22} & 0 & a_{21} & 0 & a_{22} \\
                \end{bmatrix}
                =
                \frac{1}{18}
                \begin{bmatrix}
                    10 & 0 & 3 & 0 & -7 & 0 & -2 & 0 \\
                    0 & 10 & 0 & 3 & 0 & -7 & 0 & -2 \\
                    9 & 0 & 8 & 0 & -4 & 0 & -1 & 0 \\
                    0 & 9 & 0 & 8 & 0 & -4 & 0 & -1 \\ 
                    7 & 0 & 2 & 0 & 10 & 0 & 3 & 0 \\
                    0 & 7 & 0 & 2 & 0 & 10 & 0 & 3 \\ 
                    4 & 0 & 1 & 0 & 9 & 0 & 8 & 0 \\
                    0 & 4 & 0 & 1 & 0 & 9 & 0 & 8 \\
                \end{bmatrix} \\
                L_2(C^\ast) &= \begin{bmatrix}
                    I_2\otimes\operatorname{Re}C^\ast & -I_2\otimes\operatorname{Im}C^\ast\\
      	             I_2\otimes\operatorname{Im}C^\ast & \phantom{-}I_2\otimes\operatorname{Re}C^\ast
                \end{bmatrix} = \begin{bmatrix}
                    I_2\otimes\begin{bmatrix} a_{11} & a_{12} \\ a_{21} & a_{22} \end{bmatrix} & -I_2\otimes\begin{bmatrix} b_{11} & b_{12} \\ b_{21} & b_{22} \end{bmatrix}\\[12pt]
                    I_2\otimes\begin{bmatrix} b_{11} & b_{12} \\ b_{21} & b_{22} \end{bmatrix} & \phantom{-}I_2\otimes\begin{bmatrix} a_{11} & a_{12} \\ a_{21} & a_{22} \end{bmatrix}
                \end{bmatrix} \nonumber \\
                &= 
                \begin{bmatrix}
                    a_{11} & a_{12} & 0 & 0 & -b_{11} & -b_{12} & 0 & 0 \\
                    a_{21} & a_{22} & 0 & 0 & -b_{21} & -b_{22} & 0 & 0 \\
                    0 & 0 & a_{11} & a_{12} & 0 & 0 & -b_{11} & -b_{12} \\
                    0 & 0 & a_{21} & a_{22} & 0 & 0 & -b_{21} & -b_{22} \\
                    b_{11} & b_{12} & 0 & 0 & a_{11} & a_{12} & 0 & 0 \\
                    b_{21} & b_{22} & 0 & 0 & a_{21} & a_{22} & 0 & 0 \\
                    0 & 0 & b_{11} & b_{12} & 0 & 0 & a_{11} & a_{12} \\
                    0 & 0 & b_{21} & b_{22} & 0 & 0 & a_{21} & a_{22} \\
                \end{bmatrix}
                =
                \frac{1}{18}
                \begin{bmatrix}
                    10 & 3 & 0 & 0 & 7 & 2 & 0 & 0 \\
                    9 & 8 & 0 & 0 & 4 & 1 & 0 & 0 \\
                    0 & 0 & 10 & 3 & 0 & 0 & 7 & 2 \\
                    0 & 0 & 9 & 8 & 0 & 0 & 4 & 1 \\
                    -7 & -2 & 0 & 0 & 10 & 3 & 0 & 0 \\
                    -4 & -1 & 0 & 0 & 9 & 8 & 0 & 0 \\
                    0 & 0 & -7 & -2 & 0 & 0 & 10 & 3 \\
                    0 & 0 & -4 & -1 & 0 & 0 & 9 & 8 \\
                \end{bmatrix}
            \end{align}
            
            The matrix representing the adjoint operator follows directly by comparing the vectorized 
            \[
                \Vec{C^\ast} = \left(a_{11}, a_{21}, a_{12}, a_{22}, b_{11}, b_{21}, b_{12}, b_{22} \right)^T
            \]
            with 
            \[
                \overrightarrow{{C^\ast}^\dag} 
                = 
                \overrightarrow{\begin{bmatrix}
                    a_{11} - i b_{11} & a_{21} - i b_{21} \\ a_{12} - i b_{12} & a_{22} - i b_{22}
                \end{bmatrix}} 
                =
                \left(a_{11}, a_{12}, a_{21}, a_{22}, -b_{11}, -b_{12}, -b_{21}, -b_{22} \right)^T.
            \]
            Thus, we obtain by comparing the two vectors the adjoint operation matrix as
            \[
                T = \begin{bmatrix}
                    1 & 0 & 0 & 0 & 0 & 0 & 0 & 0 \\
                    0 & 0 & 1 & 0 & 0 & 0 & 0 & 0 \\
                    0 & 1 & 0 & 0 & 0 & 0 & 0 & 0 \\
                    0 & 0 & 0 & 1 & 0 & 0 & 0 & 0 \\
                    0 & 0 & 0 & 0 & -1 & 0 & 0 & 0 \\
                    0 & 0 & 0 & 0 & 0 & 0 & -1 & 0 \\
                    0 & 0 & 0 & 0 & 0 & -1 & 0 & 0 \\
                    0 & 0 & 0 & 0 & 0 & 0 & 0 & -1
                \end{bmatrix}.
            \]
            By combining the above matrices the resulting Jacobian matrix is
            \begin{align}
                 J 
                 &= 
                 R(C^\ast) + L_2(C^\ast) T \nonumber \\
                &= 
                 \begin{bmatrix}
                    2a_{11} & 0 & 2a_{12} & 0 & 2b_{11} & 0 & 2b_{12} & 0 \\
                    a_{21} & a_{11} & a_{22} & a_{12} & b_{21} & b_{11} & b_{22} & b_{12} \\
                    a_{21} & a_{11} & a_{22} & a_{12} & b_{21} & b_{11} & b_{22} & b_{12} \\
                    0 & 2a_{21} & 0 & 2a_{22} & 0 & 2b_{21} & 0 & 2b_{22} \\
                    0 & 0 & 0 & 0 & 0 & 0 & 0 & 0 \\
                    b_{21} & -b_{11} & b_{22} & -b_{12} & -a_{21} & a_{11} & -a_{22} & a_{12} \\ 
                    -b_{21} & b_{11} & -b_{22} & b_{12} & a_{21} & -a_{11} & a_{22} & -a_{12} \\
                    0 & 0 & 0 & 0 & 0 & 0 & 0 & 0 \\
                \end{bmatrix} 
                =
                \frac{1}{18}
                \begin{bmatrix}
                    20 & 0 & 6 & 0 & -14 & 0 & -4 & 0 \\
                    9 & 10 & 8 & 3 & -4 & -7 & -1 & -2 \\
                    9 & 10 & 8 & 3 & -4 & -7 & -1 & -2 \\
                    0 & 18 & 0 & 16 & 0 & -8 & 0 & -2 \\
                    0 & 0 & 0 & 0 & 0 & 0 & 0 & 0 \\
                    -4 & 7 & -1 & 2 & -9 & 10 & -8 & 3 \\ 
                    4 & -7 & 1 & -2 & 9 & -10 & 8 & -3 \\
                    0 & 0 & 0 & 0 & 0 & 0 & 0 & 0 \\
                \end{bmatrix}.
            \end{align}
 
            \item \emph{Projector onto $\mathcal{M}$.} The matrix $\Phi$ with the vectorized POVM elements is given below. Calculating the SVD $U S V$ of $\Phi$ and keeping the left singular vectors (the columns of $U$) with nonzero singular value yields the orthonormal basis $Q_{\mathcal{M}}$: 
            \[
                \Phi = \frac{1}{594}\begin{bmatrix}
                    225 & 225 & 72 & 72 \\
                    225 & -225 & 0 & 0 \\
                    225 & -225 & 0 & 0 \\
                    225 & 225 & 72 & 72 \\
                    0 & 0 & 0 & 0 \\
                    0 & 0 & 72 & -72 \\
                    0 & 0 & -72 & 72 \\
                    0 & 0 & 0 & 0
                \end{bmatrix},
                \qquad
                Q_{\!\mathcal{M}} 
                = 
                \frac{1}{\sqrt{2}} 
                \begin{bmatrix}
                    -1 & 0 & 0 \\
                    0 & 1 & 0 \\
                    0 & 1 & 0 \\
                    -1 & 0 & 0 \\
                    0 & 0 & 0 \\
                    0 & 0 & 1 \\
                    0 & 0 & -1 \\
                    0 & 0 & 0 
                \end{bmatrix}
            \]

			\item \emph{Sources.} The sources matrix $G$ follow directly from the left multiplication operators of the POVM elements. We obtain inserting the POVM elements into $L_2(\bullet)$ the matrices $M^i_j$, which are collected into one vector:
            \begin{align}
                M 
                &=
                \left( 
                L_2\left(\frac{225}{594} \begin{bmatrix} 1 & 1\\ 1 & 1\end{bmatrix}\right), 
                L_2\left(\frac{225}{594} \begin{bmatrix} 1 & -1\\ -1 & 1\end{bmatrix}\right),
                L_2\left(\frac{72}{594} \begin{bmatrix} 1 & -i\\ i & 1\end{bmatrix}\right),
                L_2\left(\frac{72}{594} \begin{bmatrix} 1 & i\\ -i & 1\end{bmatrix}\right)
                \right) \nonumber \\
                &=
                \left( 
                \frac{225}{594}
                \begin{bmatrix}
                    1 & 1 & 0 & 0 & 0 & 0 & 0 & 0 \\
                    1 & 1 & 0 & 0 & 0 & 0 & 0 & 0 \\
                    0 & 0 & 1 & 1 & 0 & 0 & 0 & 0 \\
                    0 & 0 & 1 & 1 & 0 & 0 & 0 & 0 \\
                    0 & 0 & 0 & 0 & 1 & 1 & 0 & 0 \\
                    0 & 0 & 0 & 0 & 1 & 1 & 0 & 0 \\
                    0 & 0 & 0 & 0 & 0 & 0 & 1 & 1 \\
                    0 & 0 & 0 & 0 & 0 & 0 & 1 & 1
                \end{bmatrix}, 
                \frac{225}{594}
                \begin{bmatrix}
                    1 & -1 & 0 & 0 & 0 & 0 & 0 & 0 \\
                    -1 & 1 & 0 & 0 & 0 & 0 & 0 & 0 \\
                    0 & 0 & 1 & -1 & 0 & 0 & 0 & 0 \\
                    0 & 0 & -1 & 1 & 0 & 0 & 0 & 0 \\
                    0 & 0 & 0 & 0 & 1 & -1 & 0 & 0 \\
                    0 & 0 & 0 & 0 & -1 & 1 & 0 & 0 \\
                    0 & 0 & 0 & 0 & 0 & 0 & 1 & -1 \\
                    0 & 0 & 0 & 0 & 0 & 0 & -1 & 1
                \end{bmatrix}, \right. \nonumber \\
                &\qquad\qquad\left.
                \frac{72}{594}
                \begin{bmatrix}
                    1 & 0 & 0 & 0 & 0 & 1 & 0 & 0 \\
                    0 & 1 & 0 & 0 & -1 & 0 & 0 & 0 \\
                    0 & 0 & 1 & 0 & 0 & 0 & 0 & 1 \\
                    0 & 0 & 0 & 1 & 0 & 0 & -1 & 0 \\
                    0 & -1 & 0 & 0 & 1 & 0 & 0 & 0 \\
                    1 & 0 & 0 & 0 & 0& 1 & 0 & 0 \\
                    0 & 0 & 0 & -1 & 0 & 0 & 1 & 0 \\
                    0 & 0 & 1 & 0 & 0 & 0 & 0 & 1
                \end{bmatrix}, 
                \frac{72}{594}
                \begin{bmatrix}
                    1 & 0 & 0 & 0 & 0 & -1 & 0 & 0 \\
                    0 & 1 & 0 & 0 & 1 & 0 & 0 & 0 \\
                    0 & 0 & 1 & 0 & 0 & 0 & 0 & -1 \\
                    0 & 0 & 0 & 1 & 0 & 0 & 1 & 0 \\
                    0 & 1 & 0 & 0 & 1 & 0 & 0 & 0 \\
                    -1 & 0 & 0 & 0 & 0& 1 & 0 & 0 \\
                    0 & 0 & 0 & 1 & 0 & 0 & 1 & 0 \\
                    0 & 0 & -1 & 0 & 0 & 0 & 0 & 1
                \end{bmatrix}
                \right)
            \end{align}
            The resulting source matrix $G$ is
            \[
                G^T 
                =
                \operatorname{diag}\!\left(\tfrac{1}{561},\ \tfrac{1}{33},\ \tfrac{1}{363},\ \tfrac{1}{231}\right)
                \begin{bmatrix}
                    475 & 475 & 275 & 275 & -275 & -275 & -75 & -75 \\
                    25 & -25 & -125 & 125 & -75 & 75 & -25 & 25 \\
                    48 & 128 & 16 & 80 & -128 & 48 & -80 & 16 \\
                    112 & 16 & 32 & 48 & 16 & -112 & 48 & -32 \\
                \end{bmatrix},
            \]
        \end{widetext}

        \item \emph{Tangent space.} Calculate the Householder reflection and keep the correct columns for the orthonormal matrix $U_T$ and the corresponding projection operator $P_T = U_T U_T^T$.
        
        \item \emph{Hessian.} Follows directly by multiplying and summing the previously defined matrices.

        \item \emph{Pseudo-inverse.} Follow the description in the previous section.

        \item \emph{Response and covariance.} Now, we can combine all operators to get the Covariance matrix. For the frequencies, we have the covariance matrix
        \[
            \Sigma_{\tilde{\boldsymbol{f}}}
            =
            \begin{bmatrix}
                \frac{17}{145800} & \frac{-17}{145800} & 0 & 0 \\
                \frac{-17}{145800} & \frac{17}{145800} & 0 & 0 \\
                0 & 0 & \frac{77}{46656} & \frac{-77}{46656} \\
                0 & 0 & \frac{-77}{46656} & \frac{77}{46656} \\
            \end{bmatrix},
        \]
        in the block diagonal form. Building now the sandwich results in the covariance matrix of the MLE,
        \[
            \Sigma_\S 
            =
            \begin{bmatrix}
                0 & 0 & 0 & 0 & 0 & 0 & 0 & 0 \\
                0 & \frac{17}{145800} & \frac{17}{145800} & 0 & 0 & 0 & 0 & 0 \\
                0 & \frac{17}{145800} & \frac{17}{145800} & 0 & 0 & 0 & 0 & 0 \\
                0 & 0 & 0 & 0 & 0 & 0 & 0 & 0 \\
                0 & 0 & 0 & 0 & 0 & 0 & 0 & 0 \\
                0 & 0 & 0 & 0 & 0 & \frac{77}{46656} & \frac{-77}{46656} & 0 \\
                0 & 0 & 0 & 0 & 0 & \frac{-77}{46656} & \frac{77}{46656} & 0 \\
                0 & 0 & 0 & 0 & 0 & 0 & 0 & 0 \\
            \end{bmatrix}.
        \]
        This matrix shows the covariance matrix for the vectorized density matrix $\Vec{\S^\ast}$. As expected only the entries for the off-diagonal elements have a covariance as they are part of the measured subspace, while all others are $0$. However, this covariance matrix contains double the information as $\S^\ast$ is Hermitian. We can choose a different coordinates like the Bloch vector. For any quantum state the Bloch vector is obtained by
        \[
            \boldsymbol{B}(\S) = \left( \Tr{X \S}, \Tr{Y \S}, \Tr{Z \S} \right),
        \]
        the projection of a state $\S$ onto the Pauli basis. This function is written in vectorized form as
        \[
            \boldsymbol{B}(\Vec{S})
            =
            \underbrace{
            \begin{bmatrix}
                0 & 1 & 1 & 0 & 0 & 0 & 0 & 0 \\
                0 & 0 & 0 & 0 & 0 & 1 & -1 & 0 \\
                1 & 0 & 0 & -1 & 0 & 0 & 0 & 0 \\
            \end{bmatrix}
            }_{\equiv J_P}
            \Vec{S},
        \]
        where $J_P$ is the Jacobian of $\boldsymbol{B}(\Vec{S})$ with respect to $\Vec{\S}$ in the real vectorized form. Thus, we have that a response $d\S^\ast$ in the vectorized version yields a response $d\boldsymbol{B} = J_P d\S^\ast$ in the Pauli basis representation. The resulting covariance matrix of the Bloch vector representation directly becomes
        \[
            \Sigma_{\boldsymbol{B}} 
            = 
            J_P \Sigma_\S J_P^T
            =
            \begin{bmatrix}
                \frac{17}{36450} & 0 & 0 \\
                0 & \frac{77}{11664} & 0 \\
                0 & 0 & 0 \\
            \end{bmatrix},
        \]
        where the measured $x$ and $y$ component have a variance due to the measurement and the $z$ component is $0$ due to the projection into the measured subspace. Since the MLE reproduces the data in the interior of the state space, these variances equal those of the empirical Bloch components, $\mathrm{Var}(2\tilde{f}_{+}-1)=4\tilde{p}_{+}(1-\tilde{p}_{+})/N_i$, i.e., $4\cdot\frac{17}{18}\cdot\frac{1}{18}/450=\frac{17}{36450}$ and $4\cdot\frac{11}{18}\cdot\frac{7}{18}/144=\frac{77}{11664}$.
    \end{enumerate}
    
\end{document}